\pdfoutput=1

\documentclass{mureka}

\usepackage{tikz}
\usetikzlibrary{arrows.meta, calc, positioning, fit, backgrounds,
  decorations.pathreplacing, shapes.geometric}
\usepackage{xspace}
\usepackage{pifont}
\usepackage{array}
\newcolumntype{L}[1]{>{\raggedright\arraybackslash}p{#1}} 
\theoremstyle{plain}
\newtheorem{theorem}{Theorem}[section]
\newtheorem{proposition}[theorem]{Proposition}

\theoremstyle{definition}

\theoremstyle{remark}
\newtheorem{remark}[theorem]{Remark}

\AddToHook{env/proposition/begin}{\crefalias{theorem}{proposition}}
\AddToHook{env/lemma/begin}{\crefalias{theorem}{lemma}}
\AddToHook{env/corollary/begin}{\crefalias{theorem}{corollary}}
\AddToHook{env/definition/begin}{\crefalias{theorem}{definition}}
\AddToHook{env/remark/begin}{\crefalias{theorem}{remark}}
\crefname{proposition}{Proposition}{Propositions}
\Crefname{proposition}{Proposition}{Propositions}
\crefname{lemma}{Lemma}{Lemmas}
\Crefname{lemma}{Lemma}{Lemmas}
\crefname{corollary}{Corollary}{Corollaries}
\Crefname{corollary}{Corollary}{Corollaries}
\crefname{definition}{Definition}{Definitions}
\Crefname{definition}{Definition}{Definitions}
\crefname{remark}{Remark}{Remarks}
\Crefname{remark}{Remark}{Remarks}

\DeclareMathOperator*{\argmax}{arg\,max}

\newcommand{\method}{Mureka-Synth\xspace}
\newcommand{\distilled}{Mureka-Synth (Distilled)\xspace}
\newcommand{\best}[1]{\textbf{#1}}

\newcommand{\cmark}{\ding{51}}
\newcommand{\xmark}{\ding{55}}
\newcommand{\na}{--} 

\definecolor{placeholder}{HTML}{C2410C}

\newlength{\placeholdertextwidth}

\title{Mureka-Synth: Unified Zero-Shot Synthesis of\\ Singing Voices and Instruments}
\shorttitle{Mureka-Synth Technical Report}  

\author[\ddagger]{Yijin Xing}
\author[\ddagger]{Jianyi Chen}
\author[\ddagger]{Changhao Jiang}
\author[\ddagger]{Heyang Xue}
\author{Fuqiang Jiang}
\author{Hangyu Liu}
\author{Yi Peng}
\author{Bo Zhu}
\author{Jiuxin Lin}
\author{Weiya You}
\author{Tianfan Xu}
\author{Yixiao Zhang}
\author{Haolin Chen}
\author{Dehu Li}
\author{Yu Han}
\author{Weilin Zhou}
\author{Jing Dai}
\author{Yu-Hua Chen}
\author{Hanyu Chen}
\author{Tong Feng}
\author{Xi Cheng}
\author{Qi Cui}
\author{Yinliang Qiu}
\author{Jianyu Chen}
\author{Jiahao Liu}
\author{Chao Yang}
\author{Zhenyuan Guo}
\author{Liuwei Wei}
\author{Shuai Yuan}
\author{Chien-Hung Liu}
\author[\dagger]{Max W. Y. Lam}
\author{Guibin Chen}
\author{Yahui Zhou}
\makeatletter
\preto\mureka@authors{\begingroup\let\mureka@semibold\relax\fontsize{11}{16}\selectfont}
\appto\mureka@authors{\par\endgroup}
\makeatother

\affiliation{\parbox{\linewidth}{\centering \textbf{Mureka AI}\\ \url{https://mureka.ai/}}}

\contribution[\ddagger]{Equal contribution}
\contribution[\dagger]{Corresponding author}

\abstract{Score-driven neural synthesizers for singing voices and solo instruments have evolved as separate, single-domain pipelines. Unifying both domains in one zero-shot model requires exact score adherence alongside expressive timbre cloning from short, multi-register references. We present \method, a 1B-parameter Diffusion Transformer (DiT) trained with conditional flow matching over continuous variational autoencoder (VAE) latents in two switchable pitch modes, discrete MIDI notes and continuous fundamental frequency (F0) contours. Sharing one acoustic latent space and F0 interface across singing, speech, and instruments enables an all-in-one studio workflow: musicians can play a keyboard or solo instrument directly into expressive singing without manual MIDI authoring, hum a melody into a solo instrument track, or perform speech-to-singing and voice conversion. Three methodological advances drive its fidelity and speed: SingerDINO preserves cross-register vocal identity via unordered multi-slot self-distillation, Joint Latent Fine-Tuning (JLFT) co-adapts the VAE and DiT on curated post-training data with equal weighting of acoustic flow-matching and posterior entropy gradient terms, and projected distribution matching orthogonal to the sample-wise prediction residual with dual latent-waveform critics distills 20-step sampling into two-step \distilled. \method achieves state-of-the-art performance across both domains in blind human listening. On 92 full-length bilingual zero-shot songs (24 listeners), it reaches 4.05 timbre similarity, 4.21 audio quality, and 4.14 overall listening mean opinion score (MOS) against SoulX-Singer (3.17, 3.54, and 3.45) and commercial non-zero-shot ACE Studio (4.02 audio quality and 3.97 overall), with 5.51\% English word error rate and 1.74\% Mandarin syllable error rate. On 60 unseen monophonic instrument clips (13 listeners), it achieves 4.39, 4.35, and 4.29 MOS against TokenSynth (3.23, 3.52, and 3.47), with 100.0\% timbre consistency. In two-step mode, \distilled cuts single-GPU real-time factor by $11.9\times$ (to 0.0282, and 0.0097 on 30~s clips) while raising predicted singing MOS (SingMOS) from 4.2431 to 4.3152. Human panels cover Mandarin and English singing and monophonic instruments, whereas Japanese singing, speech-to-singing, two-pass controls, and \distilled are evaluated objectively.
}

\metadata[Demo Page]{\url{https://mureka-synth.github.io}}
\correspondence{Max W. Y. Lam at \email{maxwy.lam@kunlun-inc.com}}

\begin{document}

\maketitle

\section{Introduction}
\label{sec:intro}

Neural music generators can compose full songs from text descriptions or lyrics
\citep{ma2024foundation}. Systems such as MeLoDy~\citep{lam2023efficient},
SongCreator~\citep{lei2024songcreator}, and WanSong~\citep{chen2026wansong}
render vocals and accompaniment directly from high-level prompts, while
planning-oriented generators including MusiCoT~\citep{lam2025analyzable},
Qwen-Music~\citep{xu2026qwenmusic}, YuE2~\citep{yuan2026yue2},
StepAudio~3 Music~\citep{feng2026stepmusic}, and hierarchical autoregressive
planners~\citep{dai2026fullsong} predict musical structure, melody, or symbolic
notation before rendering audio. Music production, however, requires track-level
score control that prompt-driven song generators do not provide. Producers need
sung and instrumental tracks that obey an exact symbolic score while matching
the timbre and expressive phrasing of a chosen performer. Beyond score
rendering, studio ideation rarely proceeds strictly through manual piano-roll
Musical Instrument Digital Interface (MIDI) entry inside a digital audio
workstation (DAW). A unified vocal-and-instrument synthesizer lets a musician
play a monophonic melody on a solo instrument directly into expressive singing,
hum a melodic sketch into a solo instrument track, or perform speech-to-singing
and voice conversion within one model.

Existing score-driven synthesizers split these capabilities across incompatible,
single-domain architectures (\cref{tab:capabilities}). Closed-speaker singing
voice synthesizers such as DiffSinger~\citep{liu2022diffsinger},
VISinger~\citep{zhang2022visinger}, and VISinger2~\citep{zhang2023visinger2}
render scores only for voices seen during training, while
MIDI-DDSP~\citep{wu2022mididdsp} covers a fixed set of instruments. Recent
zero-shot systems clone unseen identities from short references, yet remain
confined to one domain: Everyone-Can-Sing~\citep{dai2025everyonecansing},
SoulX-Singer~\citep{soulxsinger2026}, YingMusic-Singer~\citep{zheng2025yingmusicsinger},
and UniVoice~\citep{univoice2026} model vocals or speech without instruments,
whereas TokenSynth~\citep{tokensynth2025}, AnySynth~\citep{anysynth2026}, and
LiveSynth~\citep{livesynth2026} synthesize instruments without singing.
Commercial software such as ACE Studio~\citep{acestudio2026docs} delivers high
production quality, yet requires 30 to 100 minutes of dedicated recordings per
singer and recommends separate voicebanks for tenor and bass registers of the
same vocalist. Early attempts to bridge both domains confirm that pooling
datasets alone fails: when T5-All~\citep{t5all2026} mixed instrumental
recordings into a voice-conversion diffusion model, vocal naturalness degraded
relative to a vocal-only baseline.

\begin{table}[!t]
  \centering
  \caption{Capabilities of \method and related neural synthesizers according to
    cited papers, released code, and official documentation. \cmark{} supported,
    \xmark{} not supported, \na{} not applicable or not reported. Melody from
    audio denotes conditioning on an extracted continuous fundamental frequency
    (F0) contour. Separate style ref.\ denotes transferring phrasing from one
    singer onto a new score rendered in another singer's timbre. Cross-domain
    denotes bidirectional audio-driven conversion between singing or humming and
    solo instruments within one model.}
  \label{tab:capabilities}
  \small
  \setlength{\tabcolsep}{3.5pt}
  \begin{tabular}{@{}lccccccc@{}}
    \toprule
    & & & & \textbf{Melody} & \textbf{Separate} & \textbf{Cross-} & \textbf{Sampling} \\
    \textbf{System} & \textbf{Singing} & \textbf{Inst.}
      & \textbf{Zero-shot} & \textbf{from audio} & \textbf{style ref.}
      & \textbf{domain} & \textbf{steps} \\
    \midrule
    ACE Studio~\citep{acestudio2026docs}\textsuperscript{a} & \cmark & \na & \xmark & \na & \na & \xmark & \na \\
    Everyone-Can-Sing~\citep{dai2025everyonecansing} & \cmark & \xmark & \cmark & \cmark\textsuperscript{b} & \xmark & \xmark & \na \\
    SoulX-Singer~\citep{soulxsinger2026} & \cmark & \xmark & \cmark & \cmark & \xmark & \xmark & 32\textsuperscript{c} \\
    YingMusic-Singer~\citep{zheng2025yingmusicsinger} & \cmark & \xmark & \cmark & \cmark & \xmark & \xmark & 32 \\
    UniVoice~\citep{univoice2026} & \cmark & \xmark & \cmark & \xmark & \xmark & \xmark & 32 \\
    TokenSynth~\citep{tokensynth2025} & \xmark & \cmark & \cmark & \na & \na & \xmark & autoregressive \\
    AnySynth~\citep{anysynth2026} & \xmark & \cmark & \cmark & \na & \na & \xmark & \na \\
    LiveSynth~\citep{livesynth2026} & \xmark & \cmark & \cmark & \na & \na & \xmark & 1, streaming \\
    T5-All~\citep{t5all2026} & \cmark\textsuperscript{d} & \cmark\textsuperscript{e} & \xmark & \cmark\textsuperscript{d} & \xmark & \xmark & \na \\
    \midrule
    \textbf{\method} & \cmark & \cmark & \cmark & \cmark & \cmark\textsuperscript{f} & \cmark & 20 (2\textsuperscript{g}) \\
    \bottomrule
  \end{tabular}

  \smallskip
  {\footnotesize\raggedright \textsuperscript{a}Commercial voicebank training
  requiring 30--100 minutes of uploaded singing per voice. \textsuperscript{b}Singing
  voice conversion copying source F0. \textsuperscript{c}From released
  configuration. \textsuperscript{d}Voice conversion of a source recording, not
  score synthesis. \textsuperscript{e}Part of the framework, unevaluated.
  \textsuperscript{f}Two-pass decoding transfers phrasing to a score the
  performance reference need not sing. \textsuperscript{g}20 Euler steps for
  \method and 2 steps for \distilled.\par}
\end{table}

Surpassing domain specialists in both singing voices and instruments within one
zero-shot generator requires solving four coupled modeling challenges. First,
singing and instruments share pitch and timing structure yet differ in phonetic
articulation, so one shared backbone must render both without cross-domain
interference while decoupling how a vocal phrase is sung from whose voice sings
it. Second, a singer's spectral envelope shifts markedly across vocal
registers~\citep{henrich2006registers,svec2008registers} and phonation
modes~\citep{thalen2001styles,sundberg2010twang}. Compressing a variable-length
reference into a single pooled speaker vector averages across registers and
obscures identity when target notes leave the reference tessitura. Third,
standard latent-diffusion pipelines freeze a reconstruction-trained variational
autoencoder (VAE)~\citep{kingma2014vae} during pretraining and supervised
fine-tuning (SFT). Reconstruction-optimized latents retain high-curvature
directions that impede conditional flow matching~\citep{lipman2023flowmatching},
so tuning only the generator on curated post-training data over a frozen codec
over-specializes trajectories at the expense of pitch tracking, lyric
intelligibility, and instrumental fidelity. Fourth, 20- to 32-step sampling
with classifier-free guidance (CFG)~\citep{ho2022cfg} requires 40 to 64
backbone evaluations per track, whereas naive few-step score distillation
suffers from sample-wise residual drift and blurs high-frequency vocal
harmonics and instrumental transients.

We introduce \method, the first unified zero-shot music synthesizer to surpass
both open zero-shot specialists and commercial non-zero-shot voicebanks across
full-length bilingual singing voices and unseen monophonic instruments within
one 1B-parameter Diffusion Transformer (DiT)~\citep{peebles2023dit} and
complex short-time Fourier transform (STFT) VAE (\cref{fig:overview}). \method
addresses each of the four challenges directly:

\begin{figure}[!t]
  \centering
  \includegraphics[width=\linewidth]{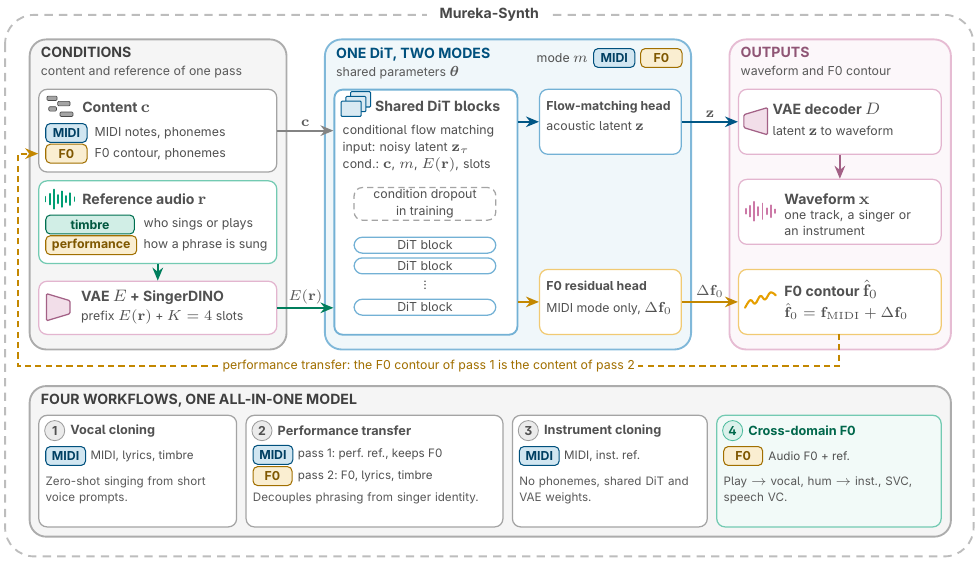}
  \caption{\method: one 1B DiT, two switchable pitch modes, and unified
    cross-domain synthesis workflows. Trained with conditional flow matching,
    the backbone generates 64-channel complex-STFT acoustic latents from either
    discrete MIDI notes with phonemes (MIDI mode) or continuous F0 contours with
    phonemes (F0 mode), conditioned on an in-context latent prefix
    $E_{\boldsymbol{\phi}}(\mathbf{r})$ of reference audio $\mathbf{r}$ and
    $K=4$ permutation-invariant SingerDINO vocal slots (masked inactive for
    instruments). In MIDI mode, an auxiliary head jointly predicts the continuous
    pitch residual $\Delta\mathbf{f}_0$ around nominal note pitch. Two-pass
    performance transfer runs Pass~1 in MIDI mode with a performance reference
    to predict pitch contour $\hat{\mathbf{f}}_0$, then renders Pass~2 in F0
    mode with $\hat{\mathbf{f}}_0$ and a separate timbre reference under the
    same weights. Sharing the F0 interface across domains enables audio-driven
    instrument-to-singing, singing/humming-to-instrument, instrument timbre
    conversion, speech-to-singing, singing-to-speech, and voice conversion
    (\cref{sec:dual-mode,app:samples}).}
  \label{fig:overview}
\end{figure}

\begin{itemize}
  \item Unified dual-mode synthesis, performance transfer, and cross-domain
    workflows.
    One parameter-shared DiT and complex-STFT VAE render singing voices and
    monophonic instruments and switch directly between discrete MIDI and
    continuous F0 control (\cref{sec:unified-model,sec:dual-mode}). Composing
    two passes transfers expressive phrasing from one singer onto an arbitrary
    score rendered in another singer's timbre, while pitch-quantized score
    transposition lowers cross-modal speech-to-singing Mandarin syllable error
    rate (SER) from 38.80\% to 4.81\% (\cref{sec:analysis-twopass}). Sharing
    the F0 interface further supports DAW-free instrument-to-singing,
    singing/humming-to-instrument, instrument timbre conversion,
    singing-to-speech, and speech voice conversion (194 curated demonstrations
    across 14 tasks in \cref{app:samples}).
  \item Singer-Anchored Multi-Slot Self-Distillation (SingerDINO).
    To represent multi-register vocal identity without single-vector collapse,
    SingerDINO maps variable-length vocal audio onto an unordered set of $K=4$
    unit vectors via competitive Slot Attention~\citep{locatello2020slot},
    Hungarian bipartite matching~\citep{kuhn1955hungarian}, and
    DINO-inspired~\citep{caron2021dino} self-distillation toward shared
    per-singer anchors (\cref{sec:multi-embedding}). On a proprietary
    multi-singer verification gallery (\cref{sec:analysis-register}), $K=4$ set
    matching lowers unseen-singer partial-clip equal error rate from 3.50\%
    (pooled) to 3.25\% and lifts Recall@1 from 58.25\% to 60.30\%, while
    downstream similarity varies by less than 0.0012 WavLM~\citep{chen2022wavlm}
    cosine across 7.7~s to 120~s prompts.
  \item Joint Latent Fine-Tuning (JLFT).
    Instead of tuning only the DiT over a frozen VAE, JLFT co-adapts the VAE
    and DiT on the same curated post-training data via a straight-through
    gradient multiplier $\gamma$ that leaves instantaneous direct DiT
    flow-matching gradients unscaled by $\gamma$ at fixed encoder parameters
    while preserving equal weighting of acoustic flow-matching and posterior
    entropy gradient terms on the encoder across both pitch modes
    (\cref{sec:latent,sec:analysis-jlft}). In blind human
    listening (\cref{sec:eval-svs,sec:eval-instrument}), \method achieves 4.05
    timbre similarity, 4.21 audio quality, and 4.14 overall listening mean
    opinion score (MOS) across 92 bilingual songs against SoulX-Singer
    (3.17/3.54/3.45), YingMusic-Singer (2.12/3.03/2.95), and commercial ACE
    Studio (4.02/3.97 on audio quality and overall listening), with 5.51\%
    English word error rate (WER) and 1.74\% Mandarin SER. On 60 unseen
    monophonic instrument clips, it reaches 4.39, 4.35, and 4.29 MOS against
    TokenSynth (3.23/3.52/3.47) and LiveSynth (2.99/3.23/3.29), with 100.0\%
    timbre consistency and 0.8569 CLAP~\citep{wu2023clap} target similarity on
    481 NSynth~\citep{engel2017nsynth} melodies.
  \item Two-step distribution distillation for \distilled.
    Combining projected distribution matching distillation
    (PDMD)~\citep{wang2026pdmd}, which projects the teacher-critic discrepancy
    orthogonal to the sample-wise prediction residual, with an online CFG
    velocity bridge and dual latent and complex-STFT waveform critics
    compresses 20-step synthesis (40 DiT calls) into two conditional
    evaluations (\cref{sec:distillation}). Across 2,065 vocal and 836 instrument
    clips (\cref{sec:eval-instrument,sec:analysis-distill}), \distilled cuts
    single-GPU pooled real-time factor (RTF) by $11.9\times$ (from 0.3344 to
    0.0282, and 0.0097 in isolated 30~s profiling) while exceeding the 20-step
    teacher on SingMOS-Pro (SingMOS)~\citep{tang2025singmospro} (4.3152 vs.\
    4.2431), continuous-F0 control mean absolute error (MAE, 23.86 vs.\
    29.28~cents), Japanese kana character error rate (CER, 13.65\% vs.\ 21.71\%), and
    Slakh2100~\citep{manilow2019slakh} stem onset $F_1$ (0.7713 vs.\ 0.7614).
\end{itemize}

\section{\method Architecture}
\label{sec:method}

\subsection{Problem Formulation}
\label{sec:formulation}

\method models the conditional waveform distribution of a single musical track,
\begin{equation}
  \mathbf{x} \sim p_{\boldsymbol{\theta},\boldsymbol{\psi}}(\mathbf{x} \mid \mathbf{s}, \mathbf{l}, \mathbf{r}),
  \label{eq:task}
\end{equation}
where $\mathbf{x} \in \mathbb{R}^{L_{\mathrm{wav}}}$ is a 44.1~kHz monophonic
target waveform of $L_{\mathrm{wav}}$ samples, $\mathbf{s}$ specifies musical
pitch and timing either as discrete MIDI notes or as a continuous F0 contour,
$\mathbf{l}$ is an optional lyric phoneme sequence ($\mathbf{l}=\varnothing$ for
non-vocal instruments, with $\varnothing$ denoting an empty sequence),
$\mathbf{r} \in \mathbb{R}^{L_{\mathrm{ref}}}$ is a short acoustic reference
recording of $L_{\mathrm{ref}}$ samples specifying the target singer or
instrument identity, and $(\boldsymbol{\theta}, \boldsymbol{\psi})$ denote the
parameter vectors of the latent flow generator and waveform decoder. In
two-pass performance transfer, a second vocal reference specifies expressive
phrasing on a score that neither reference needs to sing (\cref{sec:dual-mode}).

We define synthesis as zero-shot when the identity in $\mathbf{r}$ never appears
in training and no model parameters are updated at inference. Following the
zero-shot convention of SoulX-Singer~\citep{soulxsinger2026}, test singers are
strictly absent from training. We enforce two stronger conditions. For singing,
both the test song and recording are unseen, and reference and target never come
from the same recording. For instruments, both the instrument instance and the
MIDI score are unseen (\cref{sec:eval-setup}).

Each component of \method resolves a concrete failure mode of \cref{eq:task}.
Setting $\mathbf{l}=\varnothing$ for instruments requires a single shared
backbone and acoustic latent space that prevent cross-domain interference
(\cref{sec:unified-model}). Decoupling vocal timbre from expressive phrasing
requires switchable MIDI and F0 conditioning over one set of weights
(\cref{sec:dual-mode}). Preserving vocal identity across chest, mixed, and head
registers requires replacing single-vector pooling with permutation-invariant
multi-slot conditioning (\cref{sec:reference,sec:multi-embedding}). Achieving
high waveform fidelity at interactive latency requires co-adapting the VAE
latent geometry with the generator (\cref{sec:latent}) and distilling the
rectified flow~\citep{liu2023rectifiedflow} into two conditional steps
(\cref{sec:distillation}).

\subsection{Unified Dual-Domain Backbone}
\label{sec:unified-model}

Singing voices and monophonic instruments share one DiT generator
$G_{\boldsymbol{\theta}}$, one complex-STFT VAE
$(E_{\boldsymbol{\phi}}, D_{\boldsymbol{\psi}})$ with encoder parameters
$\boldsymbol{\phi}$ and decoder parameters $\boldsymbol{\psi}$, and one
conditioning interface. At a 1,024-sample hop (43.07 frames per second at
44.1~kHz), let $T_{\mathrm{tgt}}$ and $T_{\mathrm{ref}}$ denote the target and
reference latent frame counts. Frame-aligned pitch and timing $\mathbf{s}$ and
phonemes $\mathbf{l}$ pass through a four-block convolutional frontend to form a
content tensor $\mathbf{c} = \mathbf{c}(\mathbf{s}, \mathbf{l}) \in
\mathbb{R}^{T_{\mathrm{tgt}}\times 384}$. Given $\mathbf{c}$, reference audio
$\mathbf{r}$, and discrete pitch-control mode $m \in \{\mathrm{MIDI},
\mathrm{F0}\}$, synthesis integrates the conditional velocity field from
standard Gaussian initial noise $\boldsymbol{\epsilon} =
[\boldsymbol{\epsilon}_z;\, \boldsymbol{\epsilon}_{\mathrm{pitch}}]$
(with independent $\boldsymbol{\epsilon}_z, \boldsymbol{\epsilon}_{\mathrm{pitch}}
\sim \mathcal{N}(\mathbf{0}, \mathbf{I})$ in $\mathbb{R}^{T_{\mathrm{tgt}}\times 64}$
and $[\cdot\,;\,\cdot]$ denoting channelwise concatenation) to produce a
64-channel acoustic latent $\mathbf{z} \in \mathbb{R}^{T_{\mathrm{tgt}}\times 64}$
and decodes it to a waveform,
\begin{equation}
  \mathbf{z} = G_{\boldsymbol{\theta}}(\mathbf{c}, \mathbf{r}, m),
  \qquad
  \mathbf{x} = D_{\boldsymbol{\psi}}(\mathbf{z}).
  \label{eq:generator}
\end{equation}
In MIDI mode, $\mathbf{c}$ encodes discrete note pitches, note-boundary timing,
and phonemes. In F0 mode, $\mathbf{c}$ replaces discrete note pitch with a
quantized continuous F0 contour while retaining phonemes and note boundaries.
For instruments, phoneme indices are zeroed and the vocal identity slots are
masked inactive.

During training, target and reference waveforms are encoded independently by
$E_{\boldsymbol{\phi}}$ into 64-channel continuous latents via diagonal Gaussian
posterior sampling: for mean tensor
$\boldsymbol{\mu}_{\boldsymbol{\phi}}(\mathbf{x}) \in \mathbb{R}^{T_{\mathrm{tgt}}\times 64}$
and unconstrained scale tensor
$\mathbf{s}_{\boldsymbol{\phi}}(\mathbf{x}) \in \mathbb{R}^{T_{\mathrm{tgt}}\times 64}$,
\[
  \mathbf{z} = \boldsymbol{\mu}_{\boldsymbol{\phi}}(\mathbf{x})
    + \boldsymbol{\sigma}_{\boldsymbol{\phi}}(\mathbf{x}) \odot \boldsymbol{\eta},
  \qquad
  \boldsymbol{\sigma}_{\boldsymbol{\phi}}(\mathbf{x})
    = \operatorname{softplus}\bigl(\mathbf{s}_{\boldsymbol{\phi}}(\mathbf{x})\bigr) + 10^{-4},
  \qquad
  \boldsymbol{\eta} \sim \mathcal{N}(\mathbf{0}, \mathbf{I}),
\]
where $\operatorname{softplus}(u) = \log(1 + e^u)$ acts elementwise and $\odot$
denotes the elementwise (Hadamard) product. Denoting an independent posterior
sample of the reference clip by
$E_{\boldsymbol{\phi}}(\mathbf{r}) \in \mathbb{R}^{T_{\mathrm{ref}}\times 64}$
and supplying it as a clean in-context prefix places reference and target inside
the same latent space, allowing self-attention to propagate fine timbral and
spectral detail directly. The 32-layer DiT backbone cross-attends to the
384-dimensional content stream $\mathbf{c}$ (\cref{app:architecture}), while
fixing the discrete recording-quality token to a neutral studio index ($q=4$) at
inference prevents archival prompt noise from degrading vocal naturalness
(\cref{app:stable-comparisons}). Overall, $G_{\boldsymbol{\theta}}$ has
approximately 1B trainable parameters (\cref{app:architecture}), paired with a
23.7M-parameter complex-STFT VAE co-adapted during Stage~2 (\cref{sec:latent}).

In MIDI mode, the same flow sampler jointly predicts a frame-level continuous
pitch residual $\Delta\mathbf{f}_0 \in \mathbb{R}^{T_{\mathrm{tgt}}}$ around the
60~ms-smoothed nominal score pitch
$\mathbf{f}_{\mathrm{MIDI}} \in \mathbb{R}^{T_{\mathrm{tgt}}}$ (both measured in
semitones),
\begin{equation}
  \Delta\mathbf{f}_0 = H_{\boldsymbol{\theta}}(\mathbf{c}, \mathbf{r}),
  \qquad
  \hat{\mathbf{f}}_0 = \mathbf{f}_{\mathrm{MIDI}} + \Delta\mathbf{f}_0,
  \label{eq:f0-head}
\end{equation}
where $H_{\boldsymbol{\theta}}$ denotes the auxiliary pitch readout of the
shared DiT trajectory. During MIDI-mode training, the ground-truth residual
$\mathbf{f}_0^{\mathrm{gt}} - \mathbf{f}_{\mathrm{MIDI}}$ is clipped to
$[-12, 12]$~semitones, divided by $8$, and replicated across 64 channels to form
the auxiliary pitch tensor
$\mathbf{y}_{\mathrm{pitch}} \in \mathbb{R}^{T_{\mathrm{tgt}}\times 64}$, which
is concatenated with $\mathbf{z}$ and denoised jointly under conditional flow
matching with relative velocity loss weight $\rho=0.5$. At inference, averaging
the 64 denoised pitch channels and multiplying by $8$ recovers
$\Delta\mathbf{f}_0$. In F0 mode, the pitch channels are set to
$\mathbf{y}_{\mathrm{pitch}}=\mathbf{0}$ and excluded from the loss ($\rho=0$).
Because $D_{\boldsymbol{\psi}}$ consumes only the 64 acoustic channels
$\mathbf{z}$, expressive F0 prediction emerges as an auxiliary output of the
generator rather than a separate acoustic front-end. During training, the
reference prefix, vocal slots, and content conditions are jointly dropped with
probability 0.15 to support classifier-free guidance.

\subsection{Dual-Mode Synthesis, Performance Transfer, and Cross-Domain Workflows}
\label{sec:dual-mode}

\paragraph{Direct synthesis.}
For a discrete MIDI score $\mathbf{s}_{\mathrm{MIDI}}$, phoneme sequence
$\mathbf{l}$ ($\mathbf{l}=\varnothing$ for instruments), and timbre reference
$\mathbf{r}_{\mathrm{timbre}}$, let
$\mathbf{c}_{\mathrm{MIDI}} = \mathbf{c}(\mathbf{s}_{\mathrm{MIDI}}, \mathbf{l})$
denote the MIDI-mode content tensor. A single MIDI-mode pass renders the score
in the timbre of $\mathbf{r}_{\mathrm{timbre}}$,
\begin{equation}
  \mathbf{x} = D_{\boldsymbol{\psi}}\bigl(G_{\boldsymbol{\theta}}(\mathbf{c}_{\mathrm{MIDI}}, \mathbf{r}_{\mathrm{timbre}}, \mathrm{MIDI})\bigr).
  \label{eq:direct}
\end{equation}
The score and lyrics govern what is performed, $\mathbf{r}_{\mathrm{timbre}}$
fixes who sings or plays, and the model infers natural vibrato, portamento, and
articulation from its multi-domain prior.

\paragraph{Decoupled two-pass performance transfer.}
Because MIDI mode outputs $\hat{\mathbf{f}}_0$ while F0 mode renders audio from
any continuous contour, composing two passes of the shared weights decouples
expressive phrasing from vocal timbre at inference. Given
a performance reference $\mathbf{r}_{\mathrm{perf}}$ and a separate timbre
reference $\mathbf{r}_{\mathrm{timbre}}$, Pass~1 runs in MIDI mode conditioned
on $\mathbf{r}_{\mathrm{perf}}$ and retains its predicted pitch contour,
\begin{equation}
  \hat{\mathbf{f}}_0 = \mathbf{f}_{\mathrm{MIDI}} + H_{\boldsymbol{\theta}}\bigl(\mathbf{c}_{\mathrm{MIDI}}, \mathbf{r}_{\mathrm{perf}}\bigr).
  \label{eq:pass1}
\end{equation}
Pass~2 forms the F0-mode content tensor $\mathbf{c}_{\mathrm{F0}}(\hat{\mathbf{f}}_0, \mathbf{l})$
(retaining note-boundary timing from $\mathbf{s}_{\mathrm{MIDI}}$) and renders
the waveform conditioned on $\mathbf{r}_{\mathrm{timbre}}$,
\begin{equation}
  \mathbf{x} = D_{\boldsymbol{\psi}}\Bigl(G_{\boldsymbol{\theta}}\bigl(\mathbf{c}_{\mathrm{F0}}(\hat{\mathbf{f}}_0, \mathbf{l}), \mathbf{r}_{\mathrm{timbre}}, \mathrm{F0}\bigr)\Bigr).
  \label{eq:pass2}
\end{equation}
Unlike singing voice conversion systems that copy F0 directly from a source
recording of the same melody, Pass~1 predicts how $\mathbf{r}_{\mathrm{perf}}$
would phrase an arbitrary target score. Sharing the 64-channel initial acoustic
Gaussian noise $\boldsymbol{\epsilon}_z$ across Pass~1 and Pass~2 keeps both
passes on a consistent generative trajectory and prevents the pitch and
intelligibility drift of independent Pass-2 noise (\cref{app:genfirst}). Because
$\hat{\mathbf{f}}_0$ carries pitch, vibrato, and note transitions rather than
phonation type or breathiness, Pass~2 synthesizes voice quality from
$\mathbf{r}_{\mathrm{timbre}}$ and $\mathbf{l}$.

\paragraph{Audio-driven cross-domain and all-in-one workflows.}
Because singing voices, spoken audio, and solo instruments share one acoustic
latent space and one continuous F0 interface in \cref{eq:generator}, varying
the source contour $\mathbf{f}_0 \in \mathbb{R}^{T_{\mathrm{tgt}}}$, the phoneme
sequence $\mathbf{l}$, and the reference clip $\mathbf{r}_{\mathrm{timbre}}$
supports direct, DAW-free workflows without retraining or extra modules. First, in instrument-to-singing synthesis, extracting the
continuous pitch contour $\mathbf{f}_0^{\mathrm{inst}}$ of a monophonic melody
played on a keyboard or solo instrument and rendering in F0 mode with target
lyrics $\mathbf{l}$ and a vocal reference $\mathbf{r}_{\mathrm{vocal}}$ produces
an expressive vocal track without manual piano-roll MIDI entry. Second, in
singing-to-instrument synthesis, humming or singing a phrase supplies
$\mathbf{f}_0^{\mathrm{vocal}}$, and setting $\mathbf{l}=\varnothing$, masking
the vocal slots inactive, and conditioning on an instrumental reference
$\mathbf{r}_{\mathrm{inst}}$ renders that vocal sketch as strings, guitar, or
any solo instrument. Third, under the same weights, pairing extracted F0
contours or MIDI scores with vocal, spoken, or instrumental references supports
instrument timbre conversion, MIDI- and F0-guided singing voice conversion,
cross-modal speech-to-singing synthesis, singing-to-speech synthesis, and speech
voice conversion (14 unified tasks across 194 curated demonstrations in
\cref{app:samples}).

\subsection{Dual-Path Reference Conditioning with SingerDINO}
\label{sec:reference}

Conditioning on a single pooled speaker vector averages over chest, mixed, and
head registers and washes out the harmonic cues that identify a singer across
pitch ranges. Conversely, relying only on a short acoustic prefix leaves
identity underdetermined when the target score leaves the reference tessitura.
\method combines two complementary reference pathways at inference (using native
short prompts or clips up to 120~s): the clean in-context VAE prefix
$E_{\boldsymbol{\phi}}(\mathbf{r}) \in \mathbb{R}^{T_{\mathrm{ref}}\times 64}$
supplies frame-level spectral texture, while $K=4$ unordered slot tokens from
the frozen SingerDINO encoder (\cref{sec:multi-embedding}) provide
register-invariant vocal identity.

To preserve exact permutation invariance of the $K=4$ SingerDINO slots inside
the DiT, rotary position embeddings (RoPE)~\citep{su2024roformer} assign
explicit integer coordinates across the token sequence. Because RoPE rotates
query and key vectors by position-proportional angles so self-attention inner
products depend strictly on relative coordinate differences, assigning rotary
coordinate $0$ to all $K=4$ projected slot tokens sets their pairwise relative
offsets to zero and makes every target-frame output invariant to slot ordering
across all 32 DiT layers. Global timestep and quality tokens occupy coordinates
$0$ and $1$, while the $T_{\mathrm{ref}}$ acoustic-prefix frames and
$T_{\mathrm{tgt}}$ target frames occupy sequential coordinates $2$ through
$T_{\mathrm{ref}} + T_{\mathrm{tgt}} + 1$. For instrumental tracks, a binary
slot mask deactivates all four vocal tokens so generation conditions solely on
the shared acoustic prefix $E_{\boldsymbol{\phi}}(\mathbf{r})$.

\section{Three-Stage Training Methodology}
\label{sec:training}

\begin{figure}[!t]
  \centering
  \includegraphics[width=\linewidth]{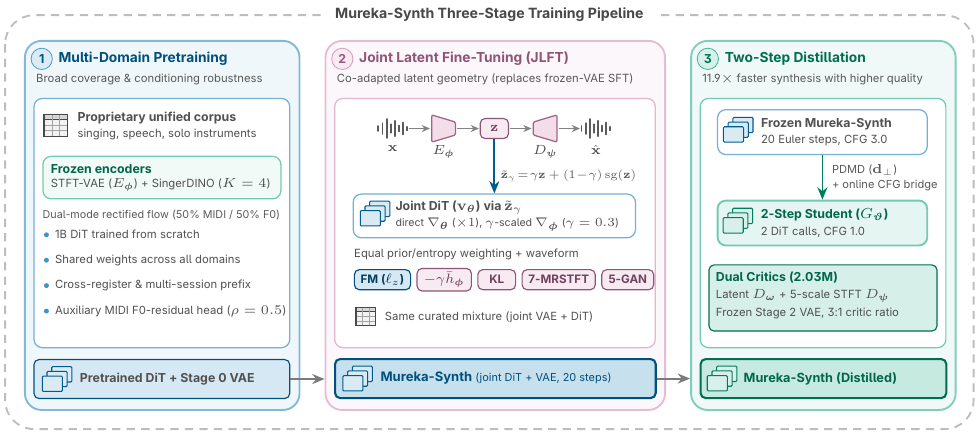}
  \caption{Three-stage training pipeline of \method. Stage~1 pretrains the
    1B dual-mode DiT on a proprietary multi-domain corpus covering singing
    voices, speech, and solo instruments over a frozen complex-STFT VAE and
    frozen SingerDINO ($K=4$) vocal slots.
    Stage~2 replaces frozen-VAE SFT on a curated proprietary post-training
    mixture with Joint Latent Fine-Tuning (JLFT), co-adapting the VAE and DiT
    via straight-through gradient scaling $\tilde{\mathbf{z}}_\gamma$
    ($\gamma=0.3$) with equal weighting of acoustic flow-matching and posterior
    entropy gradient terms to produce \method. Stage~3 distills the 20-step
    \method teacher (CFG~3.0) on the Stage~1 multi-domain corpus into a
    two-step student (2 DiT calls, CFG~1.0) via projected distribution
    matching distillation (PDMD)~\citep{wang2026pdmd}, an online CFG bridge, and
    dual latent and complex-STFT waveform critics to produce \distilled.}
  \label{fig:training}
\end{figure}

\method is trained through a three-stage pipeline (\cref{fig:training}) paired
with a separately trained vocal identity encoder. First, Stage~1 pretrains the
1B dual-mode DiT on a proprietary multi-domain corpus covering singing voices,
speech, and solo instruments over a frozen complex-STFT VAE and frozen
SingerDINO identity slots, establishing broad multi-domain coverage and
conditioning robustness (\cref{sec:pretraining,sec:multi-embedding}). Second,
instead of freezing the codec during post-training supervised fine-tuning (SFT),
Stage~2 performs Joint Latent Fine-Tuning (JLFT) on a curated proprietary
post-training mixture, co-adapting the VAE latent geometry with the DiT
generator to produce \method (\cref{sec:latent}). Third, Stage~3 distills the
20-step \method teacher on the Stage~1 multi-domain corpus into a two-step
student via projected distribution matching distillation and dual
latent-waveform critics to produce \distilled (\cref{sec:distillation}).
Frozen-VAE SFT on the identical curated post-training mixture and alternative
distillation families are evaluated as controlled ablations in
\cref{sec:analysis}.

\subsection{Stage 1: Multi-Domain Pretraining}
\label{sec:pretraining}

Pretraining establishes a single generative prior over singers, vocal registers,
recording acoustics, and solo instruments before latent co-adaptation. First, a
23,662,146-parameter complex-STFT VAE (44.1~kHz mono, 1,024-sample hop, 43.07
frames/s, 64 acoustic channels) is trained in Stage~0 with a seven-scale
perceptually A-weighted multi-resolution STFT loss (weighting frequencies by
human loudness sensitivity), diagonal Gaussian Kullback-Leibler (KL) divergence
regularization, and a five-scale complex-STFT least-squares GAN
(LSGAN)~\citep{mao2017lsgan} discriminator following
VAE-GAN~\citep{larsen2016vaegan}. Holding this VAE and the SingerDINO encoder
frozen, Stage~1 trains the 1B-parameter DiT from scratch on a proprietary
multi-domain corpus of singing voices, speech, and solo instruments
(\cref{app:data}).

Training alternates uniformly (50\%/50\%) between MIDI and continuous-F0 modes
for singing and instruments while conditioning speech in F0 mode. Intra-singer
reference sampling pairs each vocal target clip with a distinct recording of the
same singer drawn across registers, phonation styles, and sessions within a
120~s window, forcing the acoustic prefix $E_{\boldsymbol{\phi}}(\mathbf{r})$
and $K=4$ SingerDINO slots to separate invariant vocal identity from
phrase-specific pitch and articulation. Stage~1 minimizes the conditional
rectified-flow velocity objective (matching the linear-path target
$\boldsymbol{\epsilon}-\mathbf{y}$ defined in \cref{sec:latent} with $\gamma=1$
and frozen $E_{\boldsymbol{\phi}}$) under logit-normal timestep
sampling~\citep{esser2024sd3}, which maps a Gaussian variate through the
logistic sigmoid so $t\in(0,1)$ concentrates capacity at intermediate noise
levels. Optimization uses AdamW~\citep{loshchilov2019adamw} with an InverseLR
learning-rate schedule and exponential moving average (EMA) weights
(\cref{app:schedule}).

\subsection{SingerDINO: Singer-Anchored Multi-Slot Self-Distillation}
\label{sec:multi-embedding}

\begin{figure}[!tp]
  \centering
  \includegraphics[width=\linewidth]{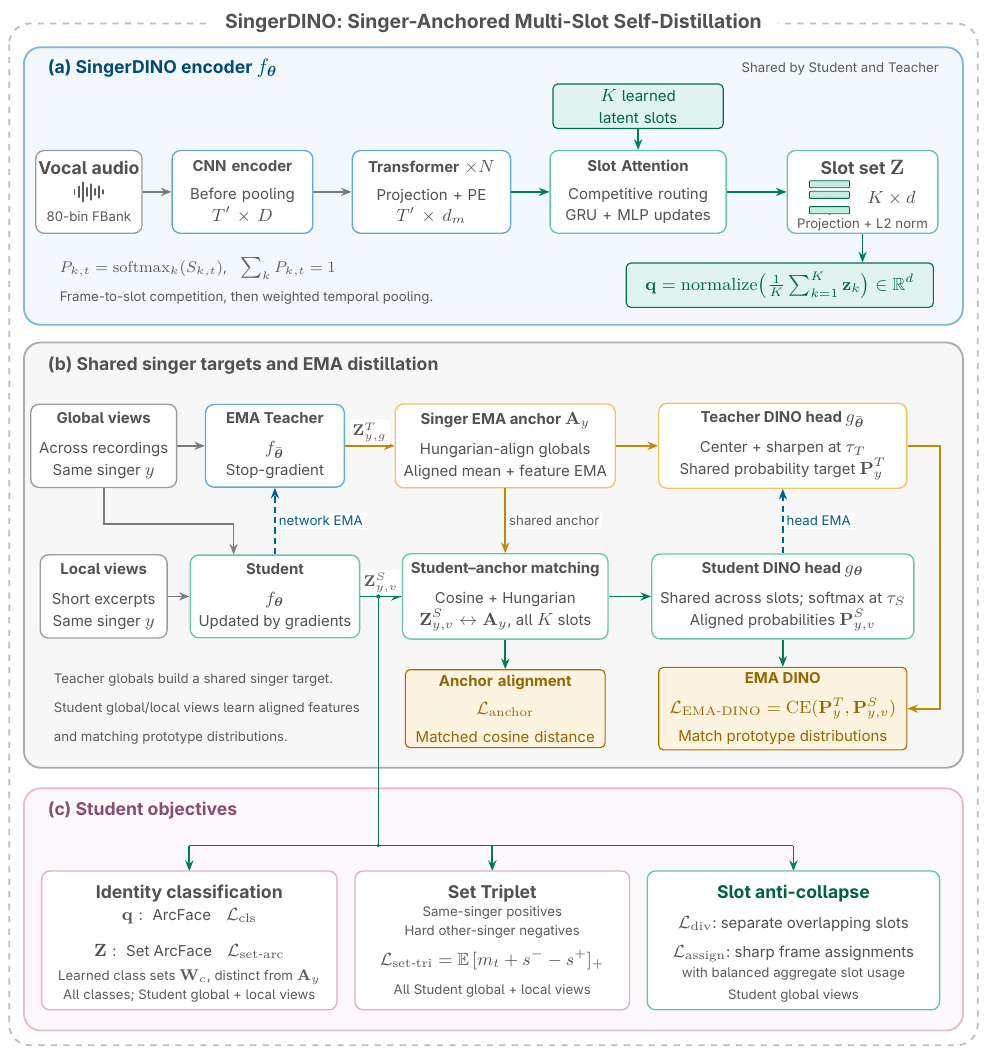}
  \caption{SingerDINO architecture and training objectives. (a) Shared encoder
    $f_{\boldsymbol{\theta}}$: 80-bin log-Mel filterbanks pass through a
    pre-pooling speaker convolutional neural network (CNN, $T'\times D$), linear
    projection with sinusoidal positional encoding (PE), an $N$-layer
    Transformer ($T'\times d_m$), and iterative competitive Slot Attention over
    $K$ learned slots to output the unit-vector slot matrix
    $\mathbf{Z} \in \mathbb{R}^{K\times d}$ and normalized mean
    $\mathbf{q} \in \mathbb{R}^d$. (b) Singer-anchored EMA distillation: a
    stop-gradient teacher $f_{\bar{\boldsymbol{\theta}}}$ encodes
    cross-recording global views of singer $y$ into slot sets
    $\mathbf{Z}^T_{y,g}$, matches them by Hungarian assignment to maintain a
    singer anchor $\mathbf{A}_y$, and generates centered, temperature-sharpened
    prototype distributions $\mathbf{P}^T_y$ through $g_{\bar{\boldsymbol{\theta}}}$.
    Student global and local views match $\mathbf{A}_y$ across all $K$ slots for
    $\mathcal{L}_{\mathrm{anchor}}$ and $\mathcal{L}_{\mathrm{EMA\text{-}DINO}}$.
    (c) Discriminative set ArcFace~\citep{deng2019arcface}
    ($\mathcal{L}_{\mathrm{set\text{-}arc}}$), pooled ArcFace
    ($\mathcal{L}_{\mathrm{cls}}$), hard-mined set triplet
    ($\mathcal{L}_{\mathrm{set\text{-}tri}}$), and slot anti-collapse
    regularizers ($\mathcal{L}_{\mathrm{div}}$, $\mathcal{L}_{\mathrm{assign}}$).}
  \label{fig:multi-embedding}
\end{figure}

Vocal timbre across chest, mixed, and head registers or across belting and
breathy phonation traces a multi-modal region rather than a single stationary
point. Pooling a variable-length reference into one vector collapses these modes
to their Euclidean average, whereas raw frame sequences vary in length and leak
phrase timing. We introduce \textbf{SingerDINO} (Singer-Anchored Multi-Slot
Self-Distillation), which maps any vocal recording to an unordered set of $K$
unit vectors on the hypersphere
$\mathbb{S}^{d-1} = \{\mathbf{u}\in\mathbb{R}^d : \|\mathbf{u}\|_2 = 1\}$,
stacked row-wise as $\mathbf{Z} = [\mathbf{z}_1,\ldots,\mathbf{z}_K]^\top \in
\mathbb{R}^{K\times d}$ ($\mathbf{z}_k \in \mathbb{S}^{d-1}$), together with
their $\ell_2$-normalized mean
$\mathbf{q} = \operatorname{normalize}\bigl(\frac{1}{K}\sum_{k=1}^K \mathbf{z}_k\bigr) \in \mathbb{S}^{d-1}$
where $\operatorname{normalize}(\mathbf{u}) = \mathbf{u}/\|\mathbf{u}\|_2$
(\cref{fig:multi-embedding}). Symbols in this subsection are local to the
standalone SingerDINO encoder: $\boldsymbol{\theta}$ and
$\bar{\boldsymbol{\theta}}$ denote student and EMA teacher parameter vectors,
$d=192$ is the slot dimension, and $y \in \{1,\ldots,C\}$ indexes the $C$
proprietary training singer identities.

\paragraph{Competitive slot routing and permutation-invariant set similarity.}
From 16~kHz vocal audio, a speaker CNN backbone (WeSpeaker
ResNet34~\citep{wang2022wespeaker}, CAM++~\citep{wang2023campplus}, or
ERes2NetV2~\citep{chen2024eres2netv2}) extracts $T'$ pre-pooling frame vectors
of width $D$, which are linearly projected to width $d_m=512$ with sinusoidal
positional encodings and processed by an $N=6$-layer Transformer. Iterative
competitive Slot Attention~\citep{locatello2020slot} across $H=8$ heads then
partitions the index set of valid (non-padded) acoustic frames
$\mathcal{T} \subseteq \{1,\ldots,T'\}$ softly among $K$ learned initial slot
vectors in $\mathbb{R}^{K\times d_m}$. At each iteration and head (suppressing
head and iteration indices), linear projections map slot states and frame
features to slot queries $\mathbf{q}_k^{\mathrm{attn}} \in \mathbb{R}^{d_h}$
and frame keys and values $\mathbf{k}_t, \mathbf{v}_t \in \mathbb{R}^{d_h}$ of
head dimension $d_h = d_m / H = 64$, computing
\[
  \begin{aligned}
    S_{k,t}&=\frac{(\mathbf{q}_k^{\mathrm{attn}})^\top \mathbf{k}_t}{\sqrt{d_h}},
    &\qquad
    P_{k,t}&=\operatorname{softmax}_k(S_{k,t})=\frac{\exp(S_{k,t})}{\sum_{j=1}^K \exp(S_{j,t})},\\[0.25em]
    \tilde{P}_{k,t}&=\frac{P_{k,t}+\varepsilon}{\sum_{t'\in\mathcal{T}}(P_{k,t'}+\varepsilon)},
    &\qquad
    \mathbf{u}_k&=\sum_{t\in\mathcal{T}}\tilde{P}_{k,t}\mathbf{v}_t,
  \end{aligned}
\]
with smoothing constant $\varepsilon=10^{-8}$. Normalizing the assignment matrix
$\mathbf{P}=(P_{k,t})\in(0,1)^{K\times |\mathcal{T}|}$ across slots
($\sum_{k=1}^K P_{k,t}=1$) forces slots to compete for distinct vocal facets at
each frame $t$, while temporal normalization $\tilde{P}_{k,t}$ makes each pooled
readout $\mathbf{u}_k$ invariant to clip duration. Concatenating all $H$ head
readouts and applying three iterations of gated recurrent unit (GRU) and
residual multilayer perceptron (MLP) updates, followed by linear projection and
row-wise $\ell_2$ normalization, yields $\mathbf{Z}$.

Because slots carry no fixed semantic index, two slot sets
$\mathbf{U}=[\mathbf{u}_1,\ldots,\mathbf{u}_K]^\top$ and
$\mathbf{V}=[\mathbf{v}_1,\ldots,\mathbf{v}_K]^\top$ with rows in
$\mathbb{S}^{d-1}$ are compared on the permutation quotient space
$(\mathbb{S}^{d-1})^K/\mathfrak{S}_K$ by maximizing bipartite inner-product
agreement over the symmetric group $\mathfrak{S}_K$ of all $K!$ permutations
$\pi:\{1,\ldots,K\}\to\{1,\ldots,K\}$ via the Hungarian
algorithm~\citep{kuhn1955hungarian}:
\begin{equation}
  \pi^*=\pi^*(\mathbf{U},\mathbf{V})=\argmax_{\pi\in\mathfrak{S}_K}\sum_{k=1}^K \mathbf{u}_k^\top \mathbf{v}_{\pi(k)},
  \qquad
  s(\mathbf{U},\mathbf{V})=\frac{1}{K}\sum_{k=1}^K \mathbf{u}_k^\top \mathbf{v}_{\pi^*(k)}.
  \label{eq:set-similarity}
\end{equation}
By the envelope theorem, $s(\mathbf{U},\mathbf{V})\in[-1,1]$ is differentiable
almost everywhere with $\nabla_{\mathbf{u}_k}s(\mathbf{U},\mathbf{V})=\frac{1}{K}\mathbf{v}_{\pi^*(k)}$
at unique optima, so gradients propagate directly through the matched inner
products with $\pi^*$ held fixed. Sharing rotary coordinate $0$ across all
$K=4$ slots (\cref{sec:reference}) preserves this exact $\mathfrak{S}_K$
invariance inside the \method DiT.

\paragraph{Singer-anchored multi-view self-distillation.}
Standard image DINO~\citep{caron2021dino} distills between random crops of a
single image, whereas a short vocal excerpt typically occupies one register and
provides an incomplete target for another register. SingerDINO resolves this
partial-view ambiguity by maintaining a persistent multi-register anchor matrix
$\mathbf{A}_y = [\mathbf{a}_{y,1},\ldots,\mathbf{a}_{y,K}]^\top \in \mathbb{R}^{K\times d}$
($\mathbf{a}_{y,k}\in\mathbb{S}^{d-1}$) for each training singer $y$. For each
singer $y$ in a training batch $\mathcal{B}$, global views $g\in\mathcal{V}_G$
concatenate phrases across multiple recordings (60--90~s montages) while local
views $v\in\mathcal{V}_L$ sample contiguous single-recording excerpts. Let
$f_{\boldsymbol{\theta}}$ denote the slot encoder and
$g_{\boldsymbol{\theta}}:\mathbb{R}^d\to\mathbb{R}^M$ denote the shared
three-layer MLP prototype head over $M=4{,}096$ prototypes. The stop-gradient
EMA teacher $(f_{\bar{\boldsymbol{\theta}}}, g_{\bar{\boldsymbol{\theta}}})$,
updated via $\bar{\boldsymbol{\theta}}^{\mathrm{new}} = m_T\bar{\boldsymbol{\theta}}^{\mathrm{old}} + (1-m_T)\boldsymbol{\theta}$
($m_T=0.996$), encodes global views $g\in\mathcal{V}_G$ into slot matrices
$\mathbf{Z}^T_{y,g}$, permutes each view's rows by
$\pi_g=\pi^*(\mathbf{A}_y^{\mathrm{old}}, \mathbf{Z}^T_{y,g})$ to average matched
slots into batch summary $\mathbf{B}_y \in \mathbb{R}^{K\times d}$, and updates
the unnormalized EMA anchor buffer $\mathbf{M}_y\in\mathbb{R}^{K\times d}$ with
anchor momentum $\rho=0.5$:
\[
  \mathbf{M}_y^{\mathrm{new}}=\rho\,\mathbf{M}_y^{\mathrm{old}}+(1-\rho)\mathbf{B}_y,
  \qquad
  \mathbf{A}_y=\operatorname{rownorm}(\mathbf{M}_y^{\mathrm{new}}),
\]
where $\operatorname{rownorm}$ normalizes each row $\mathbf{m}_{y,k}^{\mathrm{new}}$
to unit norm $\mathbf{a}_{y,k}=\mathbf{m}_{y,k}^{\mathrm{new}}/\|\mathbf{m}_{y,k}^{\mathrm{new}}\|_2$.
The student encodes every view $v\in\mathcal{V}_G\cup\mathcal{V}_L$ into
$\mathbf{Z}^S_{y,v}=[\mathbf{z}^S_{y,v,1},\ldots,\mathbf{z}^S_{y,v,K}]^\top$,
computes optimal assignment $\pi_{y,v}=\pi^*(\mathbf{Z}^S_{y,v}, \mathbf{A}_y)$,
and minimizes matched cosine distance alongside prototype cross-entropy:
\begin{equation}
  \begin{aligned}
    \ell_{\mathrm{anchor}}(y,v)
      &=\frac{1}{K}\sum_{k=1}^K\bigl(1-(\mathbf{z}^S_{y,v,k})^\top \mathbf{a}_{y,\pi_{y,v}(k)}\bigr),\\
    \ell_{\mathrm{EMA\text{-}DINO}}(y,v)
      &=-\frac{1}{K}\sum_{k=1}^K\sum_{m=1}^M
        p^T_{y,\pi_{y,v}(k),m}\log p^S_{y,v,k,m}.
  \end{aligned}
  \label{eq:ema-distill}
\end{equation}
Here $\mathbf{p}^T_{y,k} = \operatorname{softmax}((g_{\bar{\boldsymbol{\theta}}}(\mathbf{a}_{y,k})-\mathbf{c}_T)/\tau_T) \in (0,1)^M$
and $\mathbf{p}^S_{y,v,k} = \operatorname{softmax}(g_{\boldsymbol{\theta}}(\mathbf{z}^S_{y,v,k})/\tau_S) \in (0,1)^M$
have $m$-th prototype entries $p^T_{y,k,m}$ and $p^S_{y,v,k,m}$
(stacked row-wise across $k=1,\ldots,K$ into $\mathbf{P}^T_y, \mathbf{P}^S_{y,v}\in(0,1)^{K\times M}$
in \cref{fig:multi-embedding}b), $\mathbf{c}_T\in\mathbb{R}^M$ is an EMA logit
center vector that prevents single-prototype collapse, and $0<\tau_T<\tau_S$ are
teacher sharpening and student softmax temperatures ($\tau_T=0.04$,
$\tau_S=0.1$). Short single-register local clips therefore learn to predict the
full multi-register singer anchor without register annotations. Defining
batch-balanced global and local view averages
$\langle\ell\rangle_G = \frac{1}{|\mathcal{B}||\mathcal{V}_G|}\sum_{y\in\mathcal{B}}\sum_{v\in\mathcal{V}_G}\ell(y,v)$
and
$\langle\ell\rangle_L = \frac{1}{|\mathcal{B}||\mathcal{V}_L|}\sum_{y\in\mathcal{B}}\sum_{v\in\mathcal{V}_L}\ell(y,v)$
with $\mathcal{A}_{GL}(\ell)=\tfrac12\langle\ell\rangle_G+\tfrac12\langle\ell\rangle_L$
yields $\mathcal{L}_{\mathrm{anchor}}=\mathcal{A}_{GL}(\ell_{\mathrm{anchor}})$
and $\mathcal{L}_{\mathrm{EMA\text{-}DINO}}=\mathcal{A}_{GL}(\ell_{\mathrm{EMA\text{-}DINO}})$.

\paragraph{Discriminative set margins and anti-collapse regularization.}
To separate all $C$ singer identities on student global and local views, we
apply additive angular margin classification~\citep{deng2019arcface} at margin
$m_a=0.2$~rad and logit scale $\alpha=30$, replacing target-class cosine
$u_y=\cos\theta_y$ with $\cos(\theta_y+m_a)$ inside $C$-way cross-entropy:
pooled ArcFace $\mathcal{L}_{\mathrm{cls}}$ scores $u_c=\mathbf{q}^\top\mathbf{w}_c$
against unit class vectors $\{\mathbf{w}_c\}_{c=1}^C \subset \mathbb{S}^{d-1}$,
while set ArcFace $\mathcal{L}_{\mathrm{set\text{-}arc}}$ scores matched set
similarity $u_c=s(\mathbf{Z}^S_{y,v}, \mathbf{W}_c)$ against learned row-normalized
class slot sets $\{\mathbf{W}_c\}_{c=1}^C$ (parameterized independently of
$\mathbf{A}_y$). We pair these with hard-mined set triplet loss
$\mathcal{L}_{\mathrm{set\text{-}tri}}=\mathbb{E}\bigl[[m_t + s^- - s^+]_+\bigr]$,
where $[u]_+=\max(u,0)$, $m_t=0.15$ is the triplet margin, and
$s^+=s(\mathbf{Z}^S_{y,v},\mathbf{Z}^+)$ and $s^-=s(\mathbf{Z}^S_{y,v},\mathbf{Z}^-)$
denote set similarities to mined same-singer positives $\mathbf{Z}^+$ and
hard different-singer negatives $\mathbf{Z}^-$ averaged over mined batch
triplets.

To prevent slot collapse when $K>1$, two regularizers act on student global
views: pairwise slot diversity
$\ell_{\mathrm{div}}(\mathbf{Z})=\frac{2}{K(K-1)}\sum_{1\le i<j\le K}[\delta-\|\mathbf{z}_i-\mathbf{z}_j\|_2]_+^2$
with threshold $\delta=0.3$ (since $\|\mathbf{z}_i-\mathbf{z}_j\|_2\ge\delta$ on
$\mathbb{S}^{d-1}$ is equivalent to $\mathbf{z}_i^\top\mathbf{z}_j \le 1-\delta^2/2 = 0.955$,
penalizing redundant slots without imposing orthogonality), and final-iteration
assignment entropy regularization
$\ell_{\mathrm{assign}}=\widehat{H}_{\mathrm{frame}}+\beta(1-\widehat{H}_{\mathrm{usage}})$
with $\beta=0.1$. Here $\widehat{H}_{\mathrm{frame}}\in[0,1]$ and
$\widehat{H}_{\mathrm{usage}}\in[0,1]$ denote the $\log K$-normalized Shannon
entropies of the per-frame slot distribution $(P_{k,t})_{k=1}^K$ and of the
temporal mean slot usage $\bar{P}_k=|\mathcal{T}|^{-1}\sum_{t\in\mathcal{T}}P_{k,t}$,
respectively, averaged across attention heads so minimizing $\ell_{\mathrm{assign}}$
drives $\widehat{H}_{\mathrm{frame}}$ toward $0$ (selective frame ownership) and
$\widehat{H}_{\mathrm{usage}}$ toward $1$ (balanced slot usage). Setting
$\mathcal{L}_{\mathrm{div}}=\langle\ell_{\mathrm{div}}\rangle_G$ and
$\mathcal{L}_{\mathrm{assign}}=\langle\ell_{\mathrm{assign}}\rangle_G$, the
complete post-warmup SingerDINO objective is
\begin{equation}
  \mathcal{L}_{\mathrm{SingerDINO}}
  =\mathcal{L}_{\mathrm{EMA\text{-}DINO}}
   +\mathcal{L}_{\mathrm{anchor}}
   +0.2\,\mathcal{L}_{\mathrm{cls}}
   +\mathcal{L}_{\mathrm{set\text{-}arc}}
   +\mathcal{L}_{\mathrm{set\text{-}tri}}
   +\mathcal{L}_{\mathrm{div}}
   +0.05\,\mathcal{L}_{\mathrm{assign}}.
  \label{eq:multi-embedding-total}
\end{equation}
Multi-head entropy formulas, augmentations, and backbone ablations appear in
\cref{app:multivocal}.

\subsection{Stage 2: Joint Latent Fine-Tuning (JLFT)}
\label{sec:latent}

Conventional latent-diffusion post-training freezes the Stage~0 VAE and applies
SFT to the DiT on a curated post-training mixture. Because the Stage~0 VAE was
optimized purely for waveform reconstruction under an isotropic Gaussian prior,
its latent manifold retains high-curvature spectral directions that reconstruct
accurately yet resist clean conditional flow sampling. Fine-tuning only the DiT
on curated recordings over this fixed codec forces the generator to compensate
for latent-prior mismatch, degrading the pitch tracking, lyric intelligibility,
and instrumental adherence established during Stage~1 pretraining
(\cref{sec:analysis-jlft}).

We formulate \textbf{Joint Latent Fine-Tuning (JLFT)} to co-adapt the codec and
generator during post-training. Whereas GenFirst~\citep{genfirst2026} trains an
image autoencoder and diffusion model jointly from random initialization, JLFT
initializes from the converged Stage~1 DiT EMA (1B parameters), the Stage~0
complex-STFT VAE EMA (23.7M parameters), and its five-scale LSGAN critic, then
jointly updates $(\boldsymbol{\theta},\boldsymbol{\phi},\boldsymbol{\psi})$ in
alternation with the waveform discriminator on the exact same curated
proprietary post-training mixture used by the frozen-VAE SFT baseline
(\cref{app:data}). Co-adapting the encoder and decoder alongside the DiT
reshapes the latent space to support high-fidelity waveform decoding and smooth
conditional flow integration under identical initialization and post-training
data.

\paragraph{Straight-through gradient scaling and equal prior-entropy term weighting.}
For target waveform $\mathbf{x}$, encoder $E_{\boldsymbol{\phi}}$ parameterizes
the factorized diagonal Gaussian posterior
$q_{\boldsymbol{\phi}}(\mathbf{z}\mid\mathbf{x}) = \mathcal{N}\bigl(\mathbf{z};\,\boldsymbol{\mu}_{\boldsymbol{\phi}}(\mathbf{x}), \operatorname{diag}(\boldsymbol{\sigma}_{\boldsymbol{\phi}}^2(\mathbf{x}))\bigr)$
over $T_{\mathrm{tgt}}\times 64$ acoustic coordinates, with scalar mean
$\mu_{\boldsymbol{\phi},c}(f)$ and standard deviation
$\sigma_{\boldsymbol{\phi},c}(f)=\operatorname{softplus}(s_{\boldsymbol{\phi},c}(f))+10^{-4}$
at frame $f$ and channel $c\in\{1,\ldots,64\}$. One reparameterized sample
$\mathbf{z}=\boldsymbol{\mu}_{\boldsymbol{\phi}}(\mathbf{x})+\boldsymbol{\sigma}_{\boldsymbol{\phi}}(\mathbf{x})\odot\boldsymbol{\eta}$
($\boldsymbol{\eta}\sim\mathcal{N}(\mathbf{0},\mathbf{I})$) is shared between
the flow prior and waveform decoder $D_{\boldsymbol{\psi}}(\mathbf{z})$, while
the reference prefix $\operatorname{sg}(E_{\boldsymbol{\phi}}(\mathbf{r}))$
draws an independent sample with stopped gradients. Here $\operatorname{sg}(\cdot)$
denotes the stop-gradient operator, equal to the identity map
$\operatorname{sg}(\mathbf{u})=\mathbf{u}$ on the forward pass with zero
Jacobian $\partial\operatorname{sg}(\mathbf{u})/\partial\mathbf{u}=\mathbf{0}$
during backpropagation.

Backpropagating unscaled flow-matching gradients into $E_{\boldsymbol{\phi}}$
destabilizes the pretrained codec and drives posterior standard deviations
$\boldsymbol{\sigma}_{\boldsymbol{\phi}}(\mathbf{x})$ toward $\mathbf{0}$ by
making deterministic latents trivially predictable. JLFT therefore routes target
latents into the flow loss through a straight-through gradient multiplier
$\gamma\in(0,1]$,
\begin{equation}
  \tilde{\mathbf{z}}_\gamma = \gamma\, \mathbf{z} + (1-\gamma)\operatorname{sg}(\mathbf{z}),
  \label{eq:jlft-st}
\end{equation}
preserving $\tilde{\mathbf{z}}_\gamma=\mathbf{z}$ on the forward pass while
scaling encoder gradients by $\gamma$. Concatenating the 64 scaled acoustic
channels with the 64 auxiliary pitch-residual channels gives
$\mathbf{y}=[\tilde{\mathbf{z}}_\gamma;\, \mathbf{y}_{\mathrm{pitch}}]\in\mathbb{R}^{T_{\mathrm{tgt}}\times 128}$
(with $\mathbf{y}_{\mathrm{pitch}}=\mathbf{0}$ in F0 mode). Let
$s\in\{0,1\}$ equal $1$ in MIDI mode and $0$ in F0 mode, draw uniform timestep
$t\sim\mathcal{U}[0,1]$ ($t=0$ data, $t=1$ noise) and independent Gaussian
noises $\boldsymbol{\epsilon}_z,\boldsymbol{\epsilon}_{\mathrm{pitch}}\sim\mathcal{N}(\mathbf{0},\mathbf{I})$
in $\mathbb{R}^{T_{\mathrm{tgt}}\times 64}$ to form
$\boldsymbol{\epsilon}=[\boldsymbol{\epsilon}_z;\, s\,\boldsymbol{\epsilon}_{\mathrm{pitch}}]$,
and linearly interpolate $\mathbf{y}_t=(1-t)\mathbf{y}+t\boldsymbol{\epsilon}$.
Let $\boldsymbol{\chi}$ collect all DiT conditioning inputs: content tensor
$\mathbf{c}$, mode $m$, stop-gradient prefix
$\operatorname{sg}(E_{\boldsymbol{\phi}}(\mathbf{r}))$, SingerDINO slots
$\mathbf{Z}$, and quality token $q=4$ (under $0.15$ joint CFG dropout). Writing
the predicted velocity as
$\mathbf{v}_{\boldsymbol{\theta}}(\mathbf{y}_t,t;\boldsymbol{\chi})=[\hat{\mathbf{v}}_z;\,\hat{\mathbf{v}}_{F_0}]\in\mathbb{R}^{T_{\mathrm{tgt}}\times 128}$
with frame slices $\hat{\mathbf{v}}_z(f),\hat{\mathbf{v}}_{F_0}(f)\in\mathbb{R}^{64}$
and Euclidean norm $\|\cdot\|_2$ on $\mathbb{R}^{64}$, the per-frame acoustic
and pitch velocity mean squared errors are
\[
  \ell_z(f)=\frac{1}{64}\bigl\|\hat{\mathbf{v}}_z(f)-\bigl(\boldsymbol{\epsilon}_z(f)-\tilde{\mathbf{z}}_\gamma(f)\bigr)\bigr\|_2^2,
  \qquad
  \ell_{F_0}(f)=\frac{1}{64}\bigl\|\hat{\mathbf{v}}_{F_0}(f)-\bigl(s\,\boldsymbol{\epsilon}_{\mathrm{pitch}}(f)-\mathbf{y}_{\mathrm{pitch}}(f)\bigr)\bigr\|_2^2.
\]

By the variational identity
$D_{\mathrm{KL}}\bigl(q_{\boldsymbol{\phi}}(\mathbf{z}\mid\mathbf{x})\,\Vert\,p_0(\mathbf{z})\bigr) = \mathbb{E}_{q_{\boldsymbol{\phi}}}[-\log p_0(\mathbf{z})] - \mathsf{H}[q_{\boldsymbol{\phi}}(\mathbf{z}\mid\mathbf{x})]$
for prior density $p_0(\mathbf{z})$ and differential entropy
$\mathsf{H}[q_{\boldsymbol{\phi}}(\mathbf{z}\mid\mathbf{x})]=\mathbb{E}_{q_{\boldsymbol{\phi}}}[-\log q_{\boldsymbol{\phi}}(\mathbf{z}\mid\mathbf{x})]$,
replacing exact log-prior fitting $\mathbb{E}_{q_{\boldsymbol{\phi}}}[-\log p_0(\mathbf{z})]$
with the conditional flow surrogate $\ell_z$ requires retaining posterior
differential entropy to prevent variance collapse alongside a weak isotropic
Gaussian anchor. Averaging the univariate Gaussian differential entropy
$\frac{1}{2}\log(2\pi e\,\sigma^2)$ and standard-normal KL divergence
$\frac{1}{2}(\mu^2+\sigma^2-1-\log\sigma^2)$ across all $64$ acoustic channels
at frame $f$ gives
\[
  \begin{aligned}
    \bar{h}_{\boldsymbol{\phi}}(f)&=\frac{1}{64}\sum_{c=1}^{64}\frac{1}{2}\log\bigl(2\pi e\,\sigma_{\boldsymbol{\phi},c}^2(f)\bigr),\\[0.2em]
    \bar{d}_{\mathrm{KL}}(f)&=\frac{1}{64}\sum_{c=1}^{64}\frac{1}{2}
      \Bigl(\mu_{\boldsymbol{\phi},c}^2(f)+\sigma_{\boldsymbol{\phi},c}^2(f)-1-\log\sigma_{\boldsymbol{\phi},c}^2(f)\Bigr),
  \end{aligned}
\]
equivalently carrying prefactor $\frac{1}{128}$ before the channel sum. In
parallel, waveform supervision decodes aligned 65,536-sample (1.49~s) crops
$\hat{\mathbf{x}}=D_{\boldsymbol{\psi}}(\mathbf{z})$ directly from the unscaled
latent $\mathbf{z}$ under seven-scale A-weighted multi-resolution STFT
reconstruction loss $\mathcal{L}_{\mathrm{MRSTFT}}(\boldsymbol{\phi},\boldsymbol{\psi})$
($\lambda_{\mathrm{STFT}}=5.0$), five-scale complex-STFT LSGAN generator loss
$\mathcal{L}_{\mathrm{adv}}(\boldsymbol{\phi},\boldsymbol{\psi})$
($\lambda_{\mathrm{adv}}=0.5$), and normalized $L_1$ critic feature-matching
loss $\mathcal{L}_{\mathrm{feat}}(\boldsymbol{\phi},\boldsymbol{\psi})$
($\lambda_{\mathrm{fm}}=0.2$). Over valid target frames
$f\in\mathcal{T}_{\mathrm{tgt}}$ ($N_{\mathrm{tgt}}=|\mathcal{T}_{\mathrm{tgt}}|$)
with mode weight $\rho=0.5\,s\in\{0,0.5\}$, the JLFT prior and total generator
objectives are
\begin{equation}
  \begin{aligned}
  \mathcal{L}_{\mathrm{prior}}(\boldsymbol{\theta},\boldsymbol{\phi})
  &=\frac{1}{N_{\mathrm{tgt}}}\sum_{f\in\mathcal{T}_{\mathrm{tgt}}}
    \left[
      \frac{\ell_z(f)+\rho\,\ell_{F_0}(f)-\gamma\,\bar{h}_{\boldsymbol{\phi}}(f)}{1+\rho}
      +\beta_{\mathrm{KL}}\,\bar{d}_{\mathrm{KL}}(f)
    \right],\\[0.35em]
  \mathcal{L}_{\mathrm{JLFT}}(\boldsymbol{\theta},\boldsymbol{\phi},\boldsymbol{\psi})
  &=\mathcal{L}_{\mathrm{prior}}(\boldsymbol{\theta},\boldsymbol{\phi})
    +\lambda_{\mathrm{STFT}}\mathcal{L}_{\mathrm{MRSTFT}}(\boldsymbol{\phi},\boldsymbol{\psi})
    +\lambda_{\mathrm{adv}}\mathcal{L}_{\mathrm{adv}}(\boldsymbol{\phi},\boldsymbol{\psi})
    +\lambda_{\mathrm{fm}}\mathcal{L}_{\mathrm{feat}}(\boldsymbol{\phi},\boldsymbol{\psi}).
  \end{aligned}
  \label{eq:joint-loss}
\end{equation}

\begin{proposition}[Instantaneous Gradient Scaling and Equal Prior-Entropy Term Weighting]
\label{prop:jlft}
For fixed parameters $(\boldsymbol{\theta},\boldsymbol{\phi})$ and a given input
batch and noise draw, under the straight-through operator \cref{eq:jlft-st} and
JLFT prior objective \cref{eq:joint-loss}, the instantaneous parameter
gradients in the DiT parameters $\boldsymbol{\theta}$ and VAE encoder
parameters $\boldsymbol{\phi}$ satisfy
\begin{align}
  \nabla_{\boldsymbol{\theta}}\mathcal{L}_{\mathrm{prior}}
    &=\nabla_{\boldsymbol{\theta}}\mathcal{L}_{\mathrm{FM}}
     =\frac{1}{N_{\mathrm{tgt}}}\sum_{f\in\mathcal{T}_{\mathrm{tgt}}}
      \frac{\nabla_{\boldsymbol{\theta}}\ell_z^{\mathrm{raw}}(f)+\rho\,\nabla_{\boldsymbol{\theta}}\ell_{F_0}^{\mathrm{raw}}(f)}{1+\rho},
  \label{eq:jlft-grad-theta}\\
  \nabla_{\boldsymbol{\phi}}\mathcal{L}_{\mathrm{prior}}
    &=\frac{1}{N_{\mathrm{tgt}}}\sum_{f\in\mathcal{T}_{\mathrm{tgt}}}
      \left[
        \frac{\gamma}{1+\rho}\Bigl(\nabla_{\boldsymbol{\phi}}\ell_z^{\mathrm{raw}}(f)-\nabla_{\boldsymbol{\phi}}\bar{h}_{\boldsymbol{\phi}}(f)+\rho\,\nabla_{\boldsymbol{\phi}}\ell_{F_0}^{\mathrm{raw}}(f)\Bigr)
        +\beta_{\mathrm{KL}}\nabla_{\boldsymbol{\phi}}\bar{d}_{\mathrm{KL}}(f)
      \right],
  \label{eq:jlft-grad-phi}
\end{align}
where $\mathcal{L}_{\mathrm{FM}}=\frac{1}{N_{\mathrm{tgt}}}\sum_{f\in\mathcal{T}_{\mathrm{tgt}}}\frac{\ell_z(f)+\rho\,\ell_{F_0}(f)}{1+\rho}$
is the mode-weighted flow-matching loss, and $\ell_z^{\mathrm{raw}}(f)$ and
$\ell_{F_0}^{\mathrm{raw}}(f)$ denote $\ell_z(f)$ and $\ell_{F_0}(f)$ evaluated
directly on $\mathbf{z}$ without stop-gradient. Consequently, (i) at fixed
$(\boldsymbol{\theta},\boldsymbol{\phi})$ on any given batch, the instantaneous
direct partial derivative
$\nabla_{\boldsymbol{\theta}}\mathcal{L}_{\mathrm{prior}}=\nabla_{\boldsymbol{\theta}}\mathcal{L}_{\mathrm{FM}}$
is unscaled by $\gamma$, and (ii) in
$\nabla_{\boldsymbol{\phi}}\mathcal{L}_{\mathrm{prior}}$, the acoustic
flow-matching gradient term $\nabla_{\boldsymbol{\phi}}\ell_z^{\mathrm{raw}}(f)$
and the negative posterior differential-entropy gradient term
$-\nabla_{\boldsymbol{\phi}}\bar{h}_{\boldsymbol{\phi}}(f)$ carry equal
explicit scalar weighting $\frac{\gamma}{1+\rho}$, keeping this $1{:}1$ scalar
weighting ratio invariant across MIDI ($\rho=0.5$) and continuous-F0 ($\rho=0$)
modes.
\end{proposition}

\begin{proof}
At fixed $(\boldsymbol{\theta},\boldsymbol{\phi})$, the forward evaluation
satisfies $\tilde{\mathbf{z}}_\gamma=\mathbf{z}$ while
$\bar{h}_{\boldsymbol{\phi}}$ and $\bar{d}_{\mathrm{KL}}$ do not depend on
$\boldsymbol{\theta}$, so differentiating \cref{eq:joint-loss} partially in
$\boldsymbol{\theta}$ gives
$\nabla_{\boldsymbol{\theta}}\ell_z(f)=\nabla_{\boldsymbol{\theta}}\ell_z^{\mathrm{raw}}(f)$
and
$\nabla_{\boldsymbol{\theta}}\ell_{F_0}(f)=\nabla_{\boldsymbol{\theta}}\ell_{F_0}^{\mathrm{raw}}(f)$,
yielding \cref{eq:jlft-grad-theta} without any $\gamma$ factor. For
$\boldsymbol{\phi}$ at fixed $\boldsymbol{\theta}$, because
$\mathbf{y}_{\mathrm{pitch}}$ is a fixed score-residual target and the reference
prefix in $\boldsymbol{\chi}$ carries stopped gradients, both $\ell_z(f)$ and
$\ell_{F_0}(f)$ depend on $\boldsymbol{\phi}$ exclusively through
$\tilde{\mathbf{z}}_\gamma$. By \cref{eq:jlft-st} and
$\partial\operatorname{sg}(\mathbf{z})/\partial\mathbf{z}=\mathbf{0}$, the
Jacobian satisfies
$\partial\tilde{\mathbf{z}}_\gamma/\partial\boldsymbol{\phi}=\gamma\,\partial\mathbf{z}/\partial\boldsymbol{\phi}$,
giving $\nabla_{\boldsymbol{\phi}}\ell_z(f)=\gamma\,\nabla_{\boldsymbol{\phi}}\ell_z^{\mathrm{raw}}(f)$
and $\nabla_{\boldsymbol{\phi}}\ell_{F_0}(f)=\gamma\,\nabla_{\boldsymbol{\phi}}\ell_{F_0}^{\mathrm{raw}}(f)$
(where $\rho\,\nabla_{\boldsymbol{\phi}}\ell_{F_0}^{\mathrm{raw}}(f)$ vanishes
identically at $\rho=0$ and enters at $\rho=0.5$ only via the noisy acoustic
input $(1-t)\mathbf{z}$ of $\hat{\mathbf{v}}_{F_0}$, with zero direct pitch-target
Jacobian). Substituting these identities into \cref{eq:joint-loss} yields
\cref{eq:jlft-grad-phi}, with the explicit scalar weight $\gamma/(1+\rho)$
multiplying both $\nabla_{\boldsymbol{\phi}}\ell_z^{\mathrm{raw}}(f)$ and
$-\nabla_{\boldsymbol{\phi}}\bar{h}_{\boldsymbol{\phi}}(f)$.
\end{proof}

Although the instantaneous direct gradient
$\nabla_{\boldsymbol{\theta}}\mathcal{L}_{\mathrm{prior}}$ is unscaled by
$\gamma$ at fixed $(\boldsymbol{\theta},\boldsymbol{\phi})$, overall DiT
optimization across training steps is not independent of $\gamma$, because
$\gamma$ governs how $E_{\boldsymbol{\phi}}$ evolves under
\cref{eq:jlft-grad-phi} and shifts the latent distribution
$q_{\boldsymbol{\phi}}(\mathbf{z}\mid\mathbf{x})$ presented to
$G_{\boldsymbol{\theta}}$ over training. Equal weighting of acoustic
flow-matching and posterior entropy gradient terms prevents
$-\gamma\bar{h}_{\boldsymbol{\phi}}$ from being diluted relative to
$\ell_z^{\mathrm{raw}}$ when the auxiliary pitch objective activates in MIDI
mode ($\rho=0.5$), while the weak KL anchor
($\beta_{\mathrm{KL}}=4.096\times 10^{-3}$) bounds global latent scale and
$D_{\boldsymbol{\psi}}(\mathbf{z})$ receives unattenuated spectral and
adversarial gradients. Setting $\gamma=0.3$ and selecting the top validation EMA
checkpoint produces our finalized \method model (evaluated at CFG scale 2.5 and
queried at CFG scale 3.0 as the Stage~3 teacher). Decaying $\gamma$ tenfold to
$0.03$ in an extended refinement phase lowers instrumental Mel error slightly
yet degrades vocal pitch and speaker similarity (\cref{app:genfirst}),
reflecting this coupled trajectory dependence on $\gamma$ and confirming
$\gamma=0.3$ as the cross-domain operating point.

\subsection{Stage 3: Two-Step Distribution Distillation (\distilled)}
\label{sec:distillation}

Integrating 20 Euler steps with classifier-free guidance requires 40 DiT
evaluations per track. Stage~3 compresses the frozen 20-step \method teacher
(queried at guidance scale $g=3.0$) over its frozen Stage~2 VAE on the
proprietary multi-domain corpus from Stage~1 into \distilled, a two-step
conditional student $G_{\boldsymbol{\vartheta}}$ with parameter vector
$\boldsymbol{\vartheta}$ evaluated at guidance scale $1.0$ (two DiT calls total,
a $20\times$ reduction in backbone evaluations).

\paragraph{Two-step conditional rollout and online guidance bridge.}
During distillation, with probability $0.5$, target-edge conditioning reveals
contiguous left and right target boundary frames totaling
$\lfloor u T_{\mathrm{tgt}}\rfloor$ frames ($u\sim\mathcal{U}[0.2,0.8]$, where
$\lfloor\cdot\rfloor$ denotes the floor function), leaving active unrevealed
target frames $\mathcal{T}_{\mathrm{gen}}\subseteq\mathcal{T}_{\mathrm{tgt}}$.
Let $\Pi_{\boldsymbol{\chi}}$ denote the clamping projection that fixes the
reference prefix and any revealed boundary frames to their clean latents while
zeroing the 64 auxiliary pitch channels when $m=\mathrm{F0}$, and let
$\mathbf{M}_{\mathrm{gen}}\in\{0,1\}^{T_{\mathrm{tgt}}\times 128}$ be the binary
mask selecting active unrevealed coordinates (all 128 channels on
$\mathcal{T}_{\mathrm{gen}}$ in MIDI mode, and the 64 acoustic channels on
$\mathcal{T}_{\mathrm{gen}}$ in F0 mode). Starting from standard Gaussian noise
$\boldsymbol{\epsilon}\sim\mathcal{N}(\mathbf{0},\mathbf{I})$ in
$\mathbb{R}^{T_{\mathrm{tgt}}\times 128}$, the student velocity network
$\mathbf{v}_{\boldsymbol{\vartheta}}$ integrates two Euler steps on
$(t_0,t_1,t_2)=(1,0.5,0)$ for $k\in\{0,1\}$:
\begin{equation}
  \tilde{\mathbf{y}}_{t_{k+1}}
    =\Pi_{\boldsymbol{\chi}}\!\left[\tilde{\mathbf{y}}_{t_k}
        -(t_k-t_{k+1})\mathbf{v}_{\boldsymbol{\vartheta}}(\tilde{\mathbf{y}}_{t_k},t_k;\boldsymbol{\chi})\right],
  \qquad
  \tilde{\mathbf{y}}_1=\Pi_{\boldsymbol{\chi}}(\boldsymbol{\epsilon}),
  \label{eq:distill-trajectory}
\end{equation}
yielding two-step endpoint
$\tilde{\mathbf{y}}=\tilde{\mathbf{y}}_0=G_{\boldsymbol{\vartheta}}(\boldsymbol{\epsilon};\boldsymbol{\chi})\in\mathbb{R}^{T_{\mathrm{tgt}}\times 128}$.
For any target tensor $\mathbf{a}=[\mathbf{a}_z;\,\mathbf{a}_{\mathrm{pitch}}]\in\mathbb{R}^{T_{\mathrm{tgt}}\times 128}$
(with $|\mathbf{a}|$ applied elementwise), let
$\langle\mathbf{a}\rangle_z = \frac{1}{64|\mathcal{T}_{\mathrm{gen}}|}\sum_{f\in\mathcal{T}_{\mathrm{gen}}}\sum_{c=1}^{64} a_{f,c}$
and
$\langle\mathbf{a}\rangle_f = \frac{1}{64|\mathcal{T}_{\mathrm{gen}}|}\sum_{f\in\mathcal{T}_{\mathrm{gen}}}\sum_{c=65}^{128} a_{f,c}$
denote its generated-frame acoustic and pitch channel means. With mode weight
$\rho_m=0.5$ in MIDI mode and $\rho_m=0$ in F0 mode, we define the
mode-weighted mean, squared seminorm, and generated-subspace inner product:
\[
  \begin{aligned}
    \langle\mathbf{a}\rangle_m &= \frac{\langle\mathbf{a}\rangle_z + \rho_m\langle\mathbf{a}\rangle_f}{1+\rho_m},
    \qquad
    \|\mathbf{a}\|_m^2 = \langle\mathbf{a}\odot\mathbf{a}\rangle_m,\\[0.25em]
    \langle\mathbf{u},\mathbf{w}\rangle_m
      &= 64(1+\rho_m)|\mathcal{T}_{\mathrm{gen}}|\langle\mathbf{u}\odot\mathbf{w}\rangle_m
      = \sum_{f\in\mathcal{T}_{\mathrm{gen}}}\Bigl(\mathbf{u}_z(f)^\top\mathbf{w}_z(f)+\rho_m\,\mathbf{u}_{\mathrm{pitch}}(f)^\top\mathbf{w}_{\mathrm{pitch}}(f)\Bigr).
  \end{aligned}
\]

To align early student velocities with the guided teacher without offline
trajectory generation, let
$\mathbf{v}_T^{\mathrm{c}}=\mathbf{v}_{\boldsymbol{\theta}}(\mathbf{y}_t,t;\boldsymbol{\chi})$
and
$\mathbf{v}_T^{\varnothing}=\mathbf{v}_{\boldsymbol{\theta}}(\mathbf{y}_t,t;\varnothing)$
denote the conditional and unconditional velocities of the frozen Stage~2
teacher on interpolated training latents
$\mathbf{y}_t=(1-t)\mathbf{y}+t\boldsymbol{\epsilon}$ ($t\sim\mathcal{U}[0,1]$),
forming CFG velocity
$\mathbf{v}_T^g = \mathbf{v}_T^{\varnothing} + g(\mathbf{v}_T^{\mathrm{c}} - \mathbf{v}_T^{\varnothing}) = \mathbf{v}_T^{\mathrm{c}} + (g-1)(\mathbf{v}_T^{\mathrm{c}} - \mathbf{v}_T^{\varnothing})$
at $g=3.0$. Replacing $\mathbf{v}_T^{\mathrm{c}}$ with the exact conditional
path velocity $\boldsymbol{\epsilon}-\mathbf{y}$ (whose conditional expectation
matches $\mathbf{v}_T^{\mathrm{c}}$) defines the online guidance bridge:
\begin{equation}
  \mathbf{v}_g=(\boldsymbol{\epsilon}-\mathbf{y})+(g-1)(\mathbf{v}_T^{\mathrm{c}}-\mathbf{v}_T^{\varnothing}),
  \qquad
  \mathcal{L}_{\mathrm{bridge}}(\boldsymbol{\vartheta})
    =\mathbb{E}_{\mathbf{y},\boldsymbol{\chi},t,\boldsymbol{\epsilon}}\bigl\|\mathbf{v}_{\boldsymbol{\vartheta}}(\mathbf{y}_t,t;\boldsymbol{\chi})-\operatorname{sg}(\mathbf{v}_g)\bigr\|_m^2.
  \label{eq:distill-bridge}
\end{equation}
At student update $n$, its weight $\lambda_{\mathrm{b}}(n)$ decays piecewise
linearly from $0.05$ to $0.0125$ and then to $0$ once the two-step trajectory
stabilizes.

\paragraph{Projected distribution matching and dual latent-waveform critics.}
Let $\bar{\mathbf{y}} = \operatorname{sg}(\tilde{\mathbf{y}})$ be re-noised with
independent fresh Gaussian query noise
$\boldsymbol{\eta}\sim\mathcal{N}(\mathbf{0},\mathbf{I})$ into
$\tilde{\mathbf{y}}_t = \Pi_{\boldsymbol{\chi}}[(1-t)\bar{\mathbf{y}} + t\boldsymbol{\eta}]$
at $t\sim\mathcal{U}[0.05,0.8]$, and let
$q_{\boldsymbol{\vartheta},t}(\tilde{\mathbf{y}}_t\mid\boldsymbol{\chi})$ and
$p_{T,t}(\tilde{\mathbf{y}}_t\mid\boldsymbol{\chi})$ denote the conditional
noisy marginals of the student and a target teacher distribution under the same
forward Gaussian kernel. Writing their score vectors as
$\mathbf{s}_{\boldsymbol{\vartheta},t}(\tilde{\mathbf{y}}_t)=\nabla_{\tilde{\mathbf{y}}_t}\log q_{\boldsymbol{\vartheta},t}(\tilde{\mathbf{y}}_t\mid\boldsymbol{\chi})$
and
$\mathbf{s}_{T,t}(\tilde{\mathbf{y}}_t)=\nabla_{\tilde{\mathbf{y}}_t}\log p_{T,t}(\tilde{\mathbf{y}}_t\mid\boldsymbol{\chi})$,
minimizing reverse KL divergence
$\mathcal{J}_{\mathrm{DM}}(\boldsymbol{\vartheta})=\mathbb{E}_{\boldsymbol{\chi},t}\bigl[D_{\mathrm{KL}}\bigl(q_{\boldsymbol{\vartheta},t}(\cdot\mid\boldsymbol{\chi})\,\Vert\,p_{T,t}(\cdot\mid\boldsymbol{\chi})\bigr)\bigr]$
follows the distribution matching distillation
(DMD)~\citep{yin2024dmd,yin2024dmd2} parameter gradient
\begin{equation}
  \nabla_{\boldsymbol{\vartheta}}\mathcal{J}_{\mathrm{DM}}
    =\mathbb{E}_{\boldsymbol{\chi},t,\boldsymbol{\epsilon},\boldsymbol{\eta}}\!\left[(1-t)\mathbf{J}_{\boldsymbol{\vartheta}}^{\!\top}
      \bigl(\mathbf{s}_{\boldsymbol{\vartheta},t}(\tilde{\mathbf{y}}_t)-\mathbf{s}_{T,t}(\tilde{\mathbf{y}}_t)\bigr)\right],
  \qquad
  \mathbf{J}_{\boldsymbol{\vartheta}}=\frac{\partial G_{\boldsymbol{\vartheta}}(\boldsymbol{\epsilon};\boldsymbol{\chi})}{\partial\boldsymbol{\vartheta}}.
  \label{eq:distill-kl-gradient}
\end{equation}
Along the linear Gaussian path, Tweedie's identity expresses
$\mathbf{s}_{\boldsymbol{\vartheta},t}(\tilde{\mathbf{y}}_t)$ on active
coordinates through the student posterior mean
$\mathbf{y}_F^\star(\tilde{\mathbf{y}}_t,t;\boldsymbol{\chi})=\mathbb{E}_{q_{\boldsymbol{\vartheta}}}[\bar{\mathbf{y}}\mid\tilde{\mathbf{y}}_t,\boldsymbol{\chi}]$
as
$\mathbf{s}_{\boldsymbol{\vartheta},t}(\tilde{\mathbf{y}}_t)=-\frac{\tilde{\mathbf{y}}_t-(1-t)\mathbf{y}_F^\star}{t^2}$.
To approximate $\mathbf{y}_F^\star$ online, an auxiliary flow network
$\mathbf{v}_F$ is trained by conditional flow matching on re-noised detached
student outputs $\bar{\mathbf{y}}$ (\cref{app:distillation}), yielding the
one-step denoised estimate
$\widehat{\mathbf{y}}_F=\Pi_{\boldsymbol{\chi}}[\tilde{\mathbf{y}}_t-t\mathbf{v}_F(\tilde{\mathbf{y}}_t,t;\boldsymbol{\chi})]$.
On the teacher side, we apply the same affine rectified-flow mapping to the
classifier-free guided velocity
$\mathbf{v}_T^g=\mathbf{v}_T^{\varnothing}+g(\mathbf{v}_T^{\mathrm{c}}-\mathbf{v}_T^{\varnothing})$
($g=3.0$) to form the guided endpoint
$\widehat{\mathbf{y}}_T=\Pi_{\boldsymbol{\chi}}[\tilde{\mathbf{y}}_t-t\mathbf{v}_T^g(\tilde{\mathbf{y}}_t,t;\boldsymbol{\chi})]$
and surrogate score discrepancy
$\frac{1-t}{t^2}(\widehat{\mathbf{y}}_F-\widehat{\mathbf{y}}_T)$ on active
coordinates. Mapping $\mathbf{v}_T^g$ to $\widehat{\mathbf{y}}_T$ and a
surrogate score via this affine relation is a practical approximation when
$g\neq 1$, because a linear CFG combination of conditional and unconditional
velocities does not in general equal the exact noisy marginal conditional
expectation velocity of the guided teacher's endpoint distribution across all
$t\in(0,1)$. Define the masked endpoint discrepancy
$\mathbf{d}=(\widehat{\mathbf{y}}_F-\widehat{\mathbf{y}}_T)\odot \mathbf{M}_{\mathrm{gen}}$
and the sample-wise prediction residual
$\mathbf{r}=(\bar{\mathbf{y}}-\widehat{\mathbf{y}}_F)\odot \mathbf{M}_{\mathrm{gen}}$.
Following PDMD~\citep{wang2026pdmd}, we project $\mathbf{d}$ onto the
orthogonal complement of $\mathbf{r}$ (with numerical damping
$\varepsilon_{\mathrm{proj}}=10^{-8}$) before scale normalization by $a_t$ and
loss capping at $5.0$:
\begin{equation}
  \begin{aligned}
    \mathbf{d}_\perp&=\mathbf{d}-\frac{\langle \mathbf{d},\mathbf{r}\rangle_m}{\langle \mathbf{r},\mathbf{r}\rangle_m+\varepsilon_{\mathrm{proj}}}\,\mathbf{r},
    \qquad
    a_t=\max\bigl(\langle|\bar{\mathbf{y}}-\widehat{\mathbf{y}}_T|\rangle_m,\,10^{-5}\bigr),\\
    \mathcal{L}_{\mathrm{PDMD}}(\boldsymbol{\vartheta})
      &=\mathbb{E}_{\boldsymbol{\chi},t,\boldsymbol{\epsilon},\boldsymbol{\eta}}\!\left[\min\!\left(\frac12\bigl\|\tilde{\mathbf{y}}-
        \operatorname{sg}(\tilde{\mathbf{y}}-\mathbf{d}_\perp/a_t)\bigr\|_m^2,\;5.0\right)\right].
  \end{aligned}
  \label{eq:distill-pdmd}
\end{equation}

\begin{remark}[Damped Orthogonality to the Sample-Wise Prediction Residual]
\label{rem:pdmd}
Taking the $\langle\cdot,\cdot\rangle_m$ inner product with $\mathbf{r}$ in
\cref{eq:distill-pdmd} gives the exact damped orthogonality relation
\[
  \langle \mathbf{d}_\perp, \mathbf{r}\rangle_m
    =\frac{\varepsilon_{\mathrm{proj}}}{\langle \mathbf{r},\mathbf{r}\rangle_m+\varepsilon_{\mathrm{proj}}}\langle \mathbf{d},\mathbf{r}\rangle_m,
\]
which vanishes in the $\varepsilon_{\mathrm{proj}}\to 0^+$ limit whenever
$\langle\mathbf{r},\mathbf{r}\rangle_m>0$ and is suppressed by
$\varepsilon_{\mathrm{proj}}/(\langle\mathbf{r},\mathbf{r}\rangle_m+\varepsilon_{\mathrm{proj}})$
for $\langle\mathbf{r},\mathbf{r}\rangle_m\gg\varepsilon_{\mathrm{proj}}$. To
interpret what $\mathbf{r}$ contains, note that even for the ideal Bayes
denoiser
$\mathbf{y}_F^\star=\mathbb{E}_{q_{\boldsymbol{\vartheta}}}[\bar{\mathbf{y}}\mid\tilde{\mathbf{y}}_t,\boldsymbol{\chi}]$,
the posterior residual
$(\bar{\mathbf{y}}-\mathbf{y}_F^\star)\odot\mathbf{M}_{\mathrm{gen}}$ is
generally non-zero for $t>0$ because the noisy state $\tilde{\mathbf{y}}_t$
does not uniquely determine the clean rollout $\bar{\mathbf{y}}$. Writing the
online critic prediction as $\widehat{\mathbf{y}}_F=\mathbf{y}_F^\star+\mathbf{e}$
with critic estimation error $\mathbf{e}=\widehat{\mathbf{y}}_F-\mathbf{y}_F^\star$
yields
\[
  \mathbf{r}=\bigl((\bar{\mathbf{y}}-\mathbf{y}_F^\star)-\mathbf{e}\bigr)\odot\mathbf{M}_{\mathrm{gen}},
  \qquad
  \mathbf{d}=\bigl((\mathbf{y}_F^\star-\widehat{\mathbf{y}}_T)+\mathbf{e}\bigr)\odot\mathbf{M}_{\mathrm{gen}}.
\]
Because $\mathbf{r}$ combines the intrinsic stochastic posterior denoising
residual $(\bar{\mathbf{y}}-\mathbf{y}_F^\star)$ with negative critic
estimation error $(-\mathbf{e})$, projecting $\mathbf{d}$ orthogonal to
$\mathbf{r}$ does not strictly isolate or cancel critic lag or estimation bias
$\mathbf{e}$, and it may also attenuate components of the teacher discrepancy
$(\mathbf{y}_F^\star-\widehat{\mathbf{y}}_T)\odot\mathbf{M}_{\mathrm{gen}}$
aligned with $\bar{\mathbf{y}}-\mathbf{y}_F^\star$. Accordingly,
$\mathbf{d}_\perp$ acts as an empirical variance and drift regularizer whose
effect is evaluated directly against the unprojected $\mathbf{d}_\perp=\mathbf{d}$
ablation (\cref{sec:analysis-distill,app:distillation}).
\end{remark}

Because latent score matching alone can oversmooth high-frequency harmonics and
percussive attacks, Stage~3 pairs $\mathcal{L}_{\mathrm{PDMD}}$ with lightweight
dual adversarial critics (2.03M trainable parameters total). With the Stage~2
VAE held frozen throughout Stage~3, we denote the trainable latent and waveform
critics by $D_{\boldsymbol{\omega}}$ (0.16M parameters, a conditional 1D
convolutional critic evaluating re-noised 128-channel latents
$\tilde{\mathbf{y}}_{t'}=\Pi_{\boldsymbol{\chi}}[(1-t')\tilde{\mathbf{y}}+t'\boldsymbol{\xi}]$
at $t'\sim\mathcal{U}[0,1]$ and $\boldsymbol{\xi}\sim\mathcal{N}(\mathbf{0},\mathbf{I})$)
and $D_{\boldsymbol{\psi}}$ (1.87M parameters, a five-scale complex-STFT
EnCodec~\citep{defossez2022encodec} critic with sub-critics
$\{D_{\boldsymbol{\psi},s}\}_{s=1}^5$ evaluating random 64-frame, 1.49~s student
waveform crops $\tilde{\mathbf{x}}$ differentiably decoded through the frozen
Stage~2 VAE). Defining the non-saturating logistic generator losses
$\mathcal{L}_{G,\mathrm{lat}}(\boldsymbol{\vartheta})=\mathbb{E}[\operatorname{softplus}(-D_{\boldsymbol{\omega}}(\tilde{\mathbf{y}}_{t'},t';\boldsymbol{\chi}))]$
and
$\mathcal{L}_{G,\mathrm{aud}}(\boldsymbol{\vartheta})=\frac{1}{5}\sum_{s=1}^5\mathbb{E}[\operatorname{softplus}(-D_{\boldsymbol{\psi},s}(\tilde{\mathbf{x}}))]$
against the paired logistic critic objectives (\cref{app:distillation}), the
total student loss at student step $n$ and auxiliary step $m_{\mathrm{aux}}=3n$
is
\begin{equation}
  \mathcal{L}_{\mathrm{student}}(\boldsymbol{\vartheta})
    =\lambda_{\mathrm{b}}(n)\mathcal{L}_{\mathrm{bridge}}(\boldsymbol{\vartheta})
     +\lambda_{\mathrm{d}}\alpha_{\mathrm{d}}(m_{\mathrm{aux}})\mathcal{L}_{\mathrm{PDMD}}(\boldsymbol{\vartheta})
     +\alpha_{\mathrm{g}}(m_{\mathrm{aux}})\bigl(
        \lambda_{\mathrm{g,lat}}\mathcal{L}_{G,\mathrm{lat}}(\boldsymbol{\vartheta})
       +\lambda_{\mathrm{g,aud}}\mathcal{L}_{G,\mathrm{aud}}(\boldsymbol{\vartheta})\bigr),
  \label{eq:distill-dmd2}
\end{equation}
where $\lambda_{\mathrm{d}}=0.2$,
$\lambda_{\mathrm{g,lat}}=\lambda_{\mathrm{g,aud}}=6\times 10^{-4}$,
$\alpha_{\mathrm{d}}(m_{\mathrm{aux}})$ and $\alpha_{\mathrm{g}}(m_{\mathrm{aux}})$
are linear warmup ramps in $[0,1]$, and
$(\mathbf{v}_F, D_{\boldsymbol{\omega}}, D_{\boldsymbol{\psi}})$ update three
times per student update. \Cref{sec:analysis-distill} benchmarks this recipe
against clipped DMD2~\citep{yin2024dmd2} with a latent critic, unprojected and
reused-noise controls, a two-stage AnyFlow~\citep{gu2026anyflow} flow-map
student built on MeanFlow~\citep{geng2025meanflow} and Improved Mean
Flows~\citep{geng2025imf}, and a hybrid flow-map plus PDMD student, with full
flow-map equations and ablations in \cref{app:distillation}.

\section{Evaluation}
\label{sec:evaluation}

We evaluate whether a single unified zero-shot synthesizer can surpass
domain-specialized open and commercial systems across both full-length singing
voices and unseen monophonic instruments, and whether two-step distillation can
deliver order-of-magnitude faster synthesis without losing quality. Blind human
listening panels provide the primary perceptual evidence on 92 full-length
bilingual songs (24 listeners) and 60 unseen monophonic instrument clips
(13 listeners), paired with objective pitch, timbre, spectral, onset, and
automatic speech recognition (ASR) benchmarks. Throughout this section, \method
denotes our finalized unified model produced by Stage~1 pretraining and Stage~2
JLFT, and \distilled denotes its two-step Stage~3 student. Controlled ablations
against pretraining without JLFT, frozen-VAE SFT on the same curated
post-training mixture, SingerDINO slot counts, cross-modal speech-to-singing
conditioning, and alternative distillation families follow in
\cref{sec:analysis}.

\subsection{Setup, Metrics, and Baselines}
\label{sec:eval-setup}

All generated waveforms are rendered at 44.1~kHz mono. \method integrates 20
uniform Euler steps with the JLFT DiT and its jointly refined VAE under
classifier-free guidance (CFG scale 2.5 in singing and instrument benchmarks,
and CFG scale 3.0 as the Stage~3 distillation teacher), conditioned on the clean
VAE reference prefix, four SingerDINO vocal slots ($K=4$, masked inactive for
instruments), and the fixed neutral quality token ($q=4$). \distilled renders in
two conditional Euler steps at guidance scale 1.0 (two DiT calls total) over the
same refined VAE.

\paragraph{Blind human listening protocol.}
Two multi-stimulus blind listening panels evaluate perceptual fidelity, timbral
cloning, and score control on a five-point MOS scale across timbre similarity,
audio quality, and overall listening, with a single rater judging all candidate
systems per item. For zero-shot singing voice synthesis
(SVS), 24 trained listeners evaluate 92 full-length bilingual songs (25
Mandarin, 59 English, and 8 code-switched Mandarin-English songs, totaling 736
paired judgments) alongside binary pass rates for singing naturalness
($\ge 80\%$ natural), timbre consistency ($\ge 90\%$ consistent), exact MIDI
adherence, and complete, error-free lyrics. For monophonic instruments, 13
listeners evaluate 60 unseen clips from NSynth~\citep{engel2017nsynth} melodies
and windowed Slakh2100~\citep{manilow2019slakh} and
GuitarSet~\citep{xi2018guitarset} phrases (360 paired judgments) alongside
pass rates for timbre good rate (rating $>4$), playing naturalness
($\ge 80\%$), timbre consistency ($\ge 90\%$), exact MIDI adherence, and
accurate rhythm and completeness.

\paragraph{Objective metrics and baselines.}
Pitch contours are extracted via Praat~\citep{praatrawac} and measured in cents
(where 100~cents equal one musical semitone): raw pitch accuracy within
50~cents of the score (RPA50), note-center pitch MAE (Note MAE), frame-level
waveform F0 MAE against the target recording on jointly voiced frames (Wave F0
MAE), and continuous-F0 control MAE against the conditioning F0 contour. Vocal
identity similarity measures embedding cosine similarity to the reference using
WavLM~\citep{chen2022wavlm} and ERes2NetV2 (ERes2)~\citep{chen2024eres2netv2}.
Instrumental fidelity and timing use audio-embedding cosine similarity to the
target or reference via CLAP~\citep{wu2023clap}, MERT~\citep{li2024mert}, and
PANNs~\citep{kong2020panns}, multi-scale STFT spectral distance (MSS),
mel-spectrogram $L_1$ error (Mel MAE), and note-onset transcription $F_1$ score
(Onset F1) from YourMT3+~\citep{chang2024yourmt3}. Lyrical intelligibility uses
corpus-micro Mandarin syllable error rate (Zh SER), English word error rate (En
WER), and Japanese kana character error rate (Ja CER), pooling edit distance
over total reference units per language. Automatic perceptual predictors,
comprising SingMOS-Pro (SingMOS)~\citep{tang2025singmospro},
CalMOS~\citep{ferreira2026calmos}, and Audiobox Aesthetics Production Quality
(AES-PQ)~\citep{tjandra2025audiobox}, are reported strictly where human panels
were not run. Singing baselines are commercial non-zero-shot ACE
Studio~\citep{acestudio2026docs}, SoulX-Singer~\citep{soulxsinger2026}, and
YingMusic-Singer~\citep{zheng2025yingmusicsinger}. Instrument baselines are
TokenSynth~\citep{tokensynth2025} (evaluated natively on NSynth and via
windowed long-phrase adaptation on Slakh2100 and GuitarSet stems) and
LiveSynth~\citep{livesynth2026}.

\subsection{Zero-Shot Singing Voice Synthesis}
\label{sec:eval-svs}

\begin{figure}[!t]
  \centering
  \includegraphics[width=\linewidth]{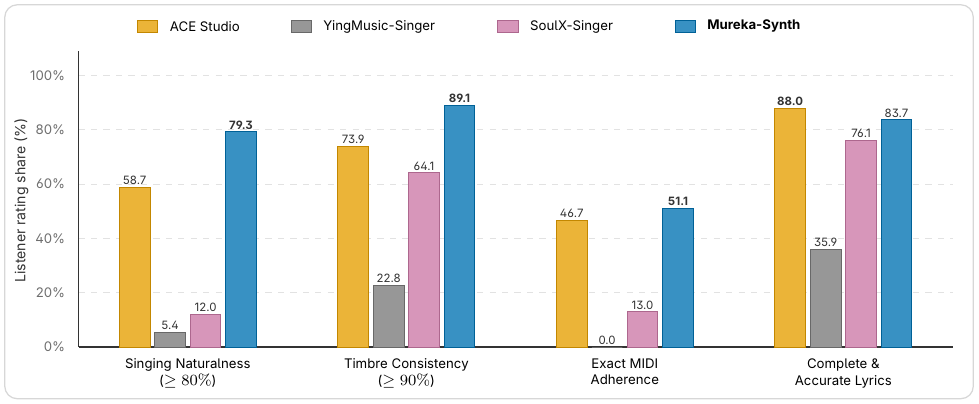}
  \caption{Categorical human listening rating shares on the 92-song bilingual
    SVS benchmark (24 listeners). Bold numbers mark the top system per
    dimension.}
  \label{fig:svs-subjective}
\end{figure}

\paragraph{Blind human listening (92 bilingual full-length songs).}
\method achieves the highest human scores across all three MOS dimensions,
outperforming both open zero-shot singing specialists and commercial
voicebank-trained ACE Studio (\cref{tab:svs-mos}). \method reaches 4.05 timbre
similarity, 4.21 audio quality, and 4.14 overall listening MOS against
SoulX-Singer (3.17, 3.54, and 3.45), YingMusic-Singer (2.12, 3.03, and 2.95),
and ACE Studio (4.02 audio quality and 3.97 overall listening MOS). On
categorical listener ratings (\cref{fig:svs-subjective}), 79.3\% of \method
songs are judged natural ($\ge 80\%$) against 58.7\% for ACE Studio, 12.0\% for
SoulX-Singer, and 5.4\% for YingMusic-Singer. \method also leads on timbre
consistency (89.1\% vs.\ 73.9\% for ACE Studio and 64.1\% for SoulX-Singer) and
exact MIDI adherence (51.1\% vs.\ 46.7\% and 13.0\%, with 94.6\% reaching
$\ge 90\%$ adherence). ACE Studio holds an advantage only on complete,
error-free lyric rendering (88.0\% vs.\ 83.7\% for \method, 76.1\% for
SoulX-Singer, and 35.9\% for YingMusic-Singer). Despite conditioning on a short
zero-shot prompt instead of 30 to 100 minutes of dedicated voicebank recordings,
\method leads on every MOS, naturalness, consistency, and score-adherence
criterion.

\begin{table}[!t]
  \centering
  \caption{Blind human listening MOS on the 92-song zero-shot bilingual SVS
    benchmark (24 listeners, best values in bold). \na{} marks reference-cloning
    metrics undefined for voicebank-based ACE Studio. Categorical rating shares
    appear in \cref{fig:svs-subjective}.}
  \label{tab:svs-mos}
  \small
  \setlength{\tabcolsep}{5.5pt}
  \begin{tabular}{@{}lccc@{}}
    \toprule
    \textbf{System} & \textbf{Timbre Sim.\ MOS $\uparrow$} & \textbf{Audio Quality MOS $\uparrow$} & \textbf{Overall Listening MOS $\uparrow$} \\
    \midrule
    ACE Studio~\citep{acestudio2026docs} (non-zero-shot) & \na & 4.02 & 3.97 \\
    YingMusic-Singer~\citep{zheng2025yingmusicsinger} & 2.12 & 3.03 & 2.95 \\
    SoulX-Singer~\citep{soulxsinger2026} & 3.17 & 3.54 & 3.45 \\
    \midrule
    \textbf{\method} & \best{4.05} & \best{4.21} & \best{4.14} \\
    \bottomrule
  \end{tabular}
\end{table}

\paragraph{Objective speaker, pitch, and lyric accuracy.}
Objective metrics on the same 92 songs corroborate the listening study
(\cref{tab:svs-zs92}). \method ranks first on WavLM speaker similarity (0.9332),
ERes2 similarity (0.8118 vs.\ 0.7827 for SoulX-Singer and 0.5098 for
YingMusic-Singer), Mandarin SER (1.74\% vs.\ 1.98\% for SoulX-Singer and 2.53\%
for ACE Studio), and English WER (5.51\% vs.\ 7.36\% and 8.80\%). Among
zero-shot systems, \method also achieves the highest RPA50 (65.93\% vs.\
65.72\% for SoulX-Singer and 3.43\% for YingMusic-Singer). Voicebank-based ACE
Studio attains tighter mechanical note-center pitch (12.47~cents Note MAE,
73.30\% RPA50), whereas \method's joint F0 residual head produces natural vibrato
and portamento that human raters prefer on both naturalness (79.3\% vs.\
58.7\%) and exact perceived MIDI adherence (51.1\% vs.\ 46.7\%).

\begin{table}[!t]
  \centering
  \caption{Objective speaker similarity, pitch adherence, and lyric
    intelligibility on the 92-song bilingual SVS benchmark (MIDI score mode,
    best values in bold). \na{} marks reference-cloning metrics undefined for
    voicebank-based ACE Studio.}
  \label{tab:svs-zs92}
  \small
  \setlength{\tabcolsep}{3.5pt}
  \begin{tabular*}{\textwidth}{@{\extracolsep{\fill}}lcccccc@{}}
    \toprule
    \textbf{System} & \textbf{WavLM $\uparrow$} & \textbf{ERes2 $\uparrow$} & \begin{tabular}[b]{@{}c@{}}\textbf{RPA50}\\\textbf{(\%) $\uparrow$}\end{tabular} & \begin{tabular}[b]{@{}c@{}}\textbf{Note MAE}\\\textbf{(c) $\downarrow$}\end{tabular} & \begin{tabular}[b]{@{}c@{}}\textbf{Zh SER}\\\textbf{(\%) $\downarrow$}\end{tabular} & \begin{tabular}[b]{@{}c@{}}\textbf{En WER}\\\textbf{(\%) $\downarrow$}\end{tabular} \\
    \midrule
    ACE Studio~\citep{acestudio2026docs} & \na & \na & \best{73.30} & \best{12.47} & 2.53 & 8.80 \\
    YingMusic-Singer~\citep{zheng2025yingmusicsinger} & 0.8602 & 0.5098 & 3.43 & 565.04 & 8.72 & 22.01 \\
    SoulX-Singer~\citep{soulxsinger2026} & 0.9276 & 0.7827 & 65.72 & 18.40 & 1.98 & 7.36 \\
    \midrule
    \textbf{\method} & \best{0.9332} & \best{0.8118} & 65.93 & 25.35 & \best{1.74} & \best{5.51} \\
    \bottomrule
  \end{tabular*}
\end{table}

\FloatBarrier
\subsection{Unified Monophonic Instrument Rendering}
\label{sec:eval-instrument}

\begin{figure}[!t]
  \centering
  \includegraphics[width=\linewidth]{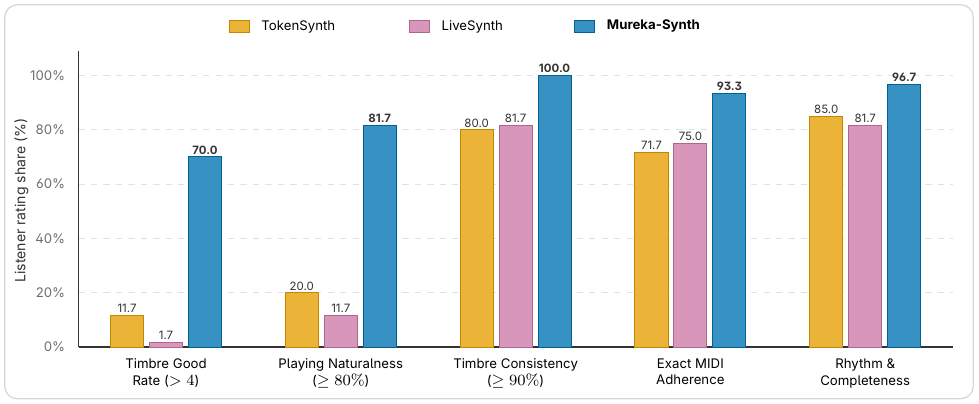}
  \caption{Categorical human listening rating shares across 60 unseen
    monophonic instrument clips (13 listeners). Bold numbers indicate the top
    system per dimension.}
  \label{fig:inst-subjective}
\end{figure}

\paragraph{Blind human listening (60 unseen monophonic instrument clips).}
Using the identical unified weights trained across singing, speech, and
instruments, \method outperforms dedicated zero-shot instrument synthesizers by
more than 0.8 MOS points on every dimension (\cref{tab:inst-mos}): 4.39 timbre
similarity, 4.35 audio quality, and 4.29 overall listening MOS against
TokenSynth (3.23, 3.52, and 3.47) and LiveSynth (2.99, 3.23, and 3.29). On
categorical ratings (\cref{fig:inst-subjective}), \method leads all five
criteria: 70.0\% timbre good rate (vs.\ 11.7\% for TokenSynth and 1.7\% for
LiveSynth), 81.7\% natural playing ($\ge 80\%$, vs.\ 20.0\% and 11.7\%),
100.0\% timbre consistency at $\ge 90\%$ (90.0\% completely consistent), 93.3\%
exact MIDI adherence (vs.\ 71.7\% and 75.0\%), and 96.7\% accurate rhythm and
completeness (vs.\ 85.0\% and 81.7\%).

\begin{table}[!t]
  \centering
  \caption{Blind human listening MOS across 60 unseen monophonic instrument
    clips from NSynth, Slakh2100, and GuitarSet (13 listeners, best values in
    bold). Categorical rating shares appear in \cref{fig:inst-subjective}.}
  \label{tab:inst-mos}
  \small
  \setlength{\tabcolsep}{7pt}
  \begin{tabular}{@{}lccc@{}}
    \toprule
    \textbf{System} & \textbf{Timbre Sim.\ MOS $\uparrow$} & \textbf{Audio Quality MOS $\uparrow$} & \textbf{Overall Listening MOS $\uparrow$} \\
    \midrule
    TokenSynth~\citep{tokensynth2025} & 3.23 & 3.52 & 3.47 \\
    LiveSynth~\citep{livesynth2026} & 2.99 & 3.23 & 3.29 \\
    \midrule
    \textbf{\method} & \best{4.39} & \best{4.35} & \best{4.29} \\
    \bottomrule
  \end{tabular}
\end{table}

\paragraph{Objective benchmarks for \method and \distilled.}
Across all 836 unseen clips spanning NSynth melodies ($n=481$), separated
Slakh2100 and GuitarSet stems ($n=265$), and GuitarSet solo acoustic guitar
($n=90$), both 20-step \method and two-step \distilled beat TokenSynth and
LiveSynth on every timbre, spectral, and onset metric (\cref{tab:instrument}).
On NSynth melodies, \method lifts CLAP target similarity from 0.7266
(TokenSynth) and 0.5636 (LiveSynth) to 0.8569 while lowering MSS distance from
14.6506 to 9.0664. Baseline failure modes diverge on realistic multi-second
performances: autoregressive codec sampling in TokenSynth loses timbral identity
on solo GuitarSet phrases (0.4406 CLAP vs.\ 0.8820 for \method), whereas
frame-streaming LiveSynth blurs plucked note attacks (0.0462 Onset F1 vs.\
0.7465 for \method). Two-step \distilled closely tracks teacher CLAP (0.8513 vs.\ 0.8569 on NSynth
and 0.8345 vs.\ 0.8388 on Slakh2100 stems) while surpassing the 20-step teacher
on stem MERT (0.6876 vs.\ 0.6671), MSS (8.0249 vs.\ 8.3270), and Onset F1
(0.7713 vs.\ 0.7614 on stems, and 0.5718 vs.\ 0.5864 ground truth on NSynth),
trading only solo-guitar Onset F1 (0.6860 vs.\ 0.7465).

\begin{table}[!t]
  \centering
  \caption{Objective zero-shot monophonic instrument evaluation across three
    public benchmarks (sample means, where Ground truth provides reference upper
    bounds, MSS is multi-scale STFT distance, and best model values are in
    bold). Both 20-step \method and two-step \distilled use the same unified
    multi-domain model.}
  \label{tab:instrument}
  \small
  \setlength{\tabcolsep}{4pt}
  \begin{tabular}{@{}llccccc@{}}
    \toprule
    \textbf{Benchmark} & \textbf{System} & \textbf{CLAP $\uparrow$} & \textbf{MERT $\uparrow$} & \textbf{PANNs $\uparrow$} & \textbf{MSS $\downarrow$} & \textbf{Onset F1 $\uparrow$} \\
    \midrule
    \multirow{5}{*}{\begin{tabular}[c]{@{}l@{}}NSynth Melodies\\ \citep{engel2017nsynth}\\ ($n=481$)\end{tabular}}
    & Ground truth & 1.0000 & 1.0000 & 0.8688 & 0.0000 & 0.5864 \\
    \cmidrule(l){2-7}
    & TokenSynth~\citep{tokensynth2025} & 0.7266 & 0.6046 & 0.7938 & 14.6506 & 0.3872 \\
    & LiveSynth~\citep{livesynth2026} & 0.5636 & 0.4743 & 0.7585 & 16.7280 & 0.1673 \\
    & \textbf{\method} (20 steps) & \best{0.8569} & \best{0.7367} & \best{0.8473} & \best{9.0664} & 0.5650 \\
    & \textbf{\distilled} (2 steps) & 0.8513 & 0.7326 & 0.8420 & 9.1171 & \best{0.5718} \\
    \midrule
    \multirow{5}{*}{\begin{tabular}[c]{@{}l@{}}Slakh2100~\citep{manilow2019slakh}\\ + GuitarSet~\citep{xi2018guitarset}\\ ($n=265$)\end{tabular}}
    & Ground truth & 1.0000 & 1.0000 & 0.8856 & 0.0000 & 0.8309 \\
    \cmidrule(l){2-7}
    & TokenSynth & 0.5895 & 0.5715 & 0.7600 & 18.2848 & 0.4952 \\
    & LiveSynth & 0.7101 & 0.6141 & 0.8059 & 8.9676 & 0.3967 \\
    & \textbf{\method} (20 steps) & \best{0.8388} & 0.6671 & \best{0.8841} & 8.3270 & 0.7614 \\
    & \textbf{\distilled} (2 steps) & 0.8345 & \best{0.6876} & 0.8838 & \best{8.0249} & \best{0.7713} \\
    \midrule
    \multirow{5}{*}{\begin{tabular}[c]{@{}l@{}}GuitarSet Solo\\ ($n=90$)\end{tabular}}
    & Ground truth & 1.0000 & 1.0000 & 0.9544 & 0.0000 & 0.7853 \\
    \cmidrule(l){2-7}
    & TokenSynth & 0.4406 & 0.4432 & 0.6361 & 20.3956 & 0.5529 \\
    & LiveSynth & 0.7357 & 0.4317 & 0.7886 & 12.4162 & 0.0462 \\
    & \textbf{\method} (20 steps) & \best{0.8820} & 0.5438 & \best{0.9416} & 9.8815 & \best{0.7465} \\
    & \textbf{\distilled} (2 steps) & 0.8515 & \best{0.5633} & 0.9319 & \best{9.0325} & 0.6860 \\
    \bottomrule
  \end{tabular}
\end{table}

\FloatBarrier
\subsection{Two-Step Synthesis Efficiency and Quality with \distilled}
\label{sec:eval-distilled}

\begin{figure}[!t]
  \centering
  \includegraphics[width=\linewidth]{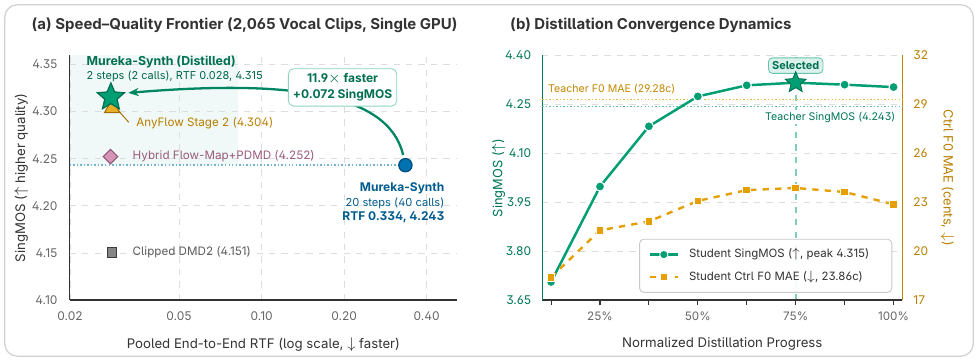}
  \caption{Speed-quality frontier and convergence dynamics of two-step
    distillation on the 2,065-clip paired vocal suite (single GPU).
    (a) \distilled (2 steps, 2 DiT calls) cuts pooled end-to-end RTF by
    $11.9\times$ relative to 20-step \method (40 DiT calls) while raising
    SingMOS by $+0.072$ (4.2431 to 4.3152), ahead of clipped DMD2, AnyFlow
    Stage~2, and hybrid flow-map plus PDMD students. (b) Student SingMOS and
    continuous-F0 control MAE over normalized distillation progress, where the
    validation-selected checkpoint exceeds the 20-step teacher on both axes
    simultaneously.}
  \label{fig:distillation-pareto}
\end{figure}

Compressing 20-step \method (40 DiT evaluations at CFG~3.0) into two
conditional steps (2 DiT evaluations at CFG~1.0) breaks the conventional
speed-quality trade-off (\cref{fig:distillation-pareto}). Single-GPU efficiency
at batch size~1 is measured by $\mathrm{RTF} = T_{\mathrm{gen}} / T_{\mathrm{audio}}$
for wall-clock generation time $T_{\mathrm{gen}}$ and audio duration
$T_{\mathrm{audio}}$. Across all 2,065 paired vocal clips (1,012 MIDI and 1,053
continuous-F0 clips averaging 14.2~s), \distilled cuts pooled end-to-end RTF by
$11.9\times$ in MIDI mode (0.3344 to 0.0282) and $12.1\times$ in F0 mode
(0.3339 to 0.0275), reaching 0.0097 RTF on 30~s clips (290.1~ms total) where
once-per-clip VAE encoding and decoding are amortized (\cref{app:distillation}).
Simultaneously, \distilled surpasses its 20-step teacher on objective vocal
quality and pitch tracking: overall SingMOS rises from 4.2431 to 4.3152 (regular
MIDI 4.2999 vs.\ 4.2408, regular F0 4.3172 vs.\ 4.2292), regular MIDI RPA50
rises from 69.83\% to 70.72\% with lower Wave F0 MAE (61.21 vs.\ 63.93~cents)
and lower Mel MAE (1.1625 vs.\ 1.2550), continuous-F0 control MAE drops from
29.28 to 23.86~cents, and regular MIDI Japanese kana CER falls from 21.71\% to
13.65\%. \Cref{sec:analysis-distill} shows how projecting the PDMD update orthogonal to
the sample-wise prediction residual alongside dual critics produces these gains
over competing distillation families.

\FloatBarrier
\section{Ablations and Mechanistic Analysis}
\label{sec:analysis}

The preceding benchmarks establish \method's perceptual and objective lead over
external specialists. We next isolate the four core design choices behind these
gains: Joint Latent Fine-Tuning versus pretraining and frozen-VAE SFT
(\cref{sec:analysis-jlft}), SingerDINO multi-slot vocal conditioning
(\cref{sec:analysis-register}), pitch-quantized score transposition in
speech-to-singing transfer (\cref{sec:analysis-twopass}), and
residual-orthogonal PDMD with dual critics in two-step distillation
(\cref{sec:analysis-distill}).
Stage~0 and Stage~1 representation, waveform-decoder, and quality-token
ablations appear in \cref{app:stable-comparisons}.

\subsection{Why JLFT Outperforms Pretraining and Frozen-VAE SFT}
\label{sec:analysis-jlft}

\paragraph{Human perceptual impact of JLFT.}
Because \method initializes Stage~2 JLFT directly from Stage~1 pretraining
without an intermediate frozen-VAE SFT stage, comparing JLFT against the
Stage~1 pretrained checkpoint (Pretrained) on the identical blind human
listening panels measures the perceptual gain of joint curated post-training
(\cref{tab:jlft-human}). Across 92 bilingual full-length songs, JLFT raises
timbre similarity MOS from 3.98 to 4.05, audio quality MOS from 4.18 to 4.21,
overall listening MOS from 4.12 to 4.14, and exact MIDI adherence from 48.9\% to
51.1\%, while lowering objective English WER from 5.98\% to 5.51\% and
note-center MAE from 26.26 to 25.35~cents. On 60 unseen monophonic instrument
clips, the perceptual gains are larger still. JLFT lifts timbre similarity MOS
from 4.31 to 4.39, audio quality MOS from 4.32 to 4.35, and overall listening
MOS from 4.24 to 4.29. Categorical ratings rise in step: timbre good rate climbs
by $+6.7$ points (63.3\% to 70.0\%), natural playing rises by $+8.4$ points
(73.3\% to 81.7\%, with $\ge 90\%$ high-naturalness ratings moving from 26.7\% to
35.0\%), exact MIDI adherence moves from 90.0\% to 93.3\%, and timbre
consistency reaches 100.0\% from 98.3\%.

\begin{table}[!t]
  \centering
  \caption{Blind human listening ablation of \method comparing Stage~1
    pretraining (Pretrained) and Joint Latent Fine-Tuning (JLFT) on 92 bilingual
    songs (24 listeners) and 60 unseen monophonic instrument clips (13
    listeners, best values in bold). Pretrained uses the Stage~1 DiT over the
    frozen Stage~0 VAE.}
  \label{tab:jlft-human}
  \small
  \setlength{\tabcolsep}{3.5pt}
  \begin{tabular*}{\textwidth}{@{\extracolsep{\fill}}lcccccccc@{}}
    \toprule
    & \multicolumn{4}{c}{\textbf{92-Song Bilingual SVS (24 Listeners)}} & \multicolumn{4}{c}{\textbf{60-Clip Instruments (13 Listeners)}} \\
    \cmidrule(lr){2-5} \cmidrule(l){6-9}
    \begin{tabular}[b]{@{}l@{}}\textbf{Training}\\\textbf{Recipe}\end{tabular} & \begin{tabular}[b]{@{}c@{}}\textbf{Timbre}\\\textbf{MOS $\uparrow$}\end{tabular} & \begin{tabular}[b]{@{}c@{}}\textbf{Quality}\\\textbf{MOS $\uparrow$}\end{tabular} & \begin{tabular}[b]{@{}c@{}}\textbf{Overall}\\\textbf{MOS $\uparrow$}\end{tabular} & \begin{tabular}[b]{@{}c@{}}\textbf{Exact}\\\textbf{MIDI (\%) $\uparrow$}\end{tabular} & \begin{tabular}[b]{@{}c@{}}\textbf{Timbre}\\\textbf{MOS $\uparrow$}\end{tabular} & \begin{tabular}[b]{@{}c@{}}\textbf{Quality}\\\textbf{MOS $\uparrow$}\end{tabular} & \begin{tabular}[b]{@{}c@{}}\textbf{Overall}\\\textbf{MOS $\uparrow$}\end{tabular} & \begin{tabular}[b]{@{}c@{}}\textbf{Natural}\\\textbf{(\%) $\uparrow$}\end{tabular} \\
    \midrule
    Pretrained & 3.98 & 4.18 & 4.12 & 48.9 & 4.31 & 4.32 & 4.24 & 73.3 \\
    \textbf{JLFT} & \best{4.05} & \best{4.21} & \best{4.14} & \best{51.1} & \best{4.39} & \best{4.35} & \best{4.29} & \best{81.7} \\
    \bottomrule
  \end{tabular*}
\end{table}

\paragraph{JLFT versus frozen-VAE curated SFT across six routes.}
Because Frozen-VAE Curated SFT and JLFT share the exact same Stage~1
initialization and curated proprietary post-training mixture (\cref{app:data}),
\cref{tab:unified} is a strictly controlled ablation isolating joint VAE-DiT
co-adaptation against frozen-VAE fine-tuning across the 2,860-item six-route
unified benchmark (955 vocal MIDI, 996 vocal F0, 57 corner singing items per
mode, 361 instrumental MIDI, 361 instrumental F0, and an auxiliary
speaker-overlapping diagnostic slice of 15 MIDI and 58 F0 items).

Comparing the two post-trained models directly confirms the motivation of
\cref{sec:latent}. Tuning only the DiT over a frozen codec on the curated
mixture over-specializes generator trajectories: it slightly reduces vocal Mel
MAE (1.2243 MIDI, 1.0390 F0) and raises speaker-overlapping expansion
similarity, yet it worsens vocal pitch tracking (Wave F0 error rising from
65.60 to 66.64~cents in MIDI and 16.07 to 16.59~cents in F0), increases
Mandarin syllable error (4.24\% MIDI, 4.43\% F0) and vocal MIDI English WER
(10.05\% vs.\ 9.13\%), and degrades instrumental pitch adherence and spectral
fidelity (instrumental RPA50 falling to 89.06\% MIDI / 87.25\% F0 and Mel MAE
rising to 0.9133 / 0.8737). Co-adapting the VAE and DiT on that identical
curated mixture with equal weighting of acoustic flow-matching and posterior
entropy gradient terms lets the latent space refine acoustic detail while
preserving conditioning accuracy across all six routes. JLFT preserves top
vocal WavLM speaker similarity (0.8624 in both modes), achieves the lowest
vocal waveform F0 error (64.33~cents MIDI, 15.90~cents F0) and instrumental
MIDI F0 error (35.81~cents), attains the highest instrumental RPA50 in both
modes (89.84\% MIDI, 87.74\% F0), and lowers English WER to 8.14\% (MIDI) and
8.88\% (F0) alongside 3.90\% F0 Mandarin SER. Regular MIDI Japanese kana error
stays near the pretrained level under JLFT (22.00\% vs.\ 21.89\%) before
Stage~3 distillation lowers it to 13.65\% (\cref{sec:analysis-distill}). Under
matched CFG~3.0 decoding (\cref{app:genfirst}), JLFT improves over the
Stage~1 frozen-VAE parent simultaneously on vocal MIDI F0 MAE (63.93 vs.\
66.62~cents), RPA50 (69.83\% vs.\ 69.48\%), English WER (8.10\% vs.\ 8.75\%
MIDI, 8.29\% vs.\ 10.50\% F0), and instrumental MIDI RPA50 (89.91\% vs.\
89.49\%).

\begin{table}[!t]
  \centering
  \caption{Controlled post-training ablation of \method on the 2,860-item
    unified six-route suite comparing Pretrained, Frozen-VAE Curated SFT, and
    JLFT. Frozen-VAE Curated SFT and JLFT share the identical Stage~1
    initialization and curated post-training mixture, isolating joint VAE-DiT
    co-adaptation against frozen-VAE fine-tuning. Language error rates (Zh SER,
    En WER, Ja CER) use corpus-micro aggregation, and other columns report clip
    macro averages. The expansion routes overlap training speakers and are
    separated from unseen benchmarks.}
  \label{tab:unified}
  \small
  \setlength{\tabcolsep}{4pt}
  \resizebox{\textwidth}{!}{%
  \begin{tabular}{@{}llccccccc@{}}
    \toprule
    \multicolumn{9}{c}{\textbf{Panel A: Regular Singing Routes (Vocal MIDI $n=955$, Vocal F0 $n=996$)}} \\
    \midrule
    \textbf{Route} & \textbf{Training Recipe} & \textbf{RPA50 (\%) $\uparrow$} & \textbf{Wave F0 (c) $\downarrow$} & \textbf{Mel $\downarrow$} & \textbf{WavLM $\uparrow$} & \textbf{Zh SER (\%) $\downarrow$} & \textbf{En WER (\%) $\downarrow$} & \textbf{Ja CER (\%) $\downarrow$} \\
    \midrule
    \multirow{3}{*}{Vocal MIDI}
    & Pretrained & 69.55 & 65.60 & 1.2248 & 0.8622 & \best{4.04} & 9.13 & 21.89 \\
    & Frozen-VAE Curated SFT & \best{69.77} & 66.64 & \best{1.2243} & \best{0.8624} & 4.24 & 10.05 & \best{18.13} \\
    & \textbf{JLFT} & 69.66 & \best{64.33} & 1.2361 & \best{0.8624} & 4.13 & \best{8.14} & 22.00 \\
    \midrule
    \multirow{3}{*}{Vocal F0}
    & Pretrained & \best{63.92} & 16.07 & 1.0409 & \best{0.8627} & 3.91 & 10.91 & 19.43 \\
    & Frozen-VAE Curated SFT & 63.91 & 16.59 & \best{1.0390} & 0.8616 & 4.43 & 9.69 & \best{19.21} \\
    & \textbf{JLFT} & \best{63.92} & \best{15.90} & 1.0560 & 0.8624 & \best{3.90} & \best{8.88} & 19.52 \\
    \midrule
    \multicolumn{9}{c}{\textbf{Panel B: Instrumental Routes ($n=361$ per mode) and Speaker-Overlapping Expansion ($n=15$ / $n=58$)}} \\
    \midrule
    \textbf{Training Recipe} & \multicolumn{2}{c}{\textbf{Inst MIDI RPA / F0 / Mel}} & \multicolumn{2}{c}{\textbf{Inst F0 RPA / F0 / Mel}} & \multicolumn{2}{c}{\textbf{Expand MIDI WavLM $\uparrow$}} & \multicolumn{2}{c}{\textbf{Expand F0 WavLM $\uparrow$}} \\
    \midrule
    Pretrained & \multicolumn{2}{c}{89.53 / 36.54 / \best{0.8963}} & \multicolumn{2}{c}{87.70 / 27.29 / \best{0.8583}} & \multicolumn{2}{c}{0.8626} & \multicolumn{2}{c}{0.9173} \\
    Frozen-VAE Curated SFT & \multicolumn{2}{c}{89.06 / 36.08 / 0.9133} & \multicolumn{2}{c}{87.25 / \best{22.60} / 0.8737} & \multicolumn{2}{c}{\best{0.8755}} & \multicolumn{2}{c}{\best{0.9178}} \\
    \textbf{JLFT} & \multicolumn{2}{c}{\best{89.84} / \best{35.81} / 0.9039} & \multicolumn{2}{c}{\best{87.74} / 27.74 / 0.8664} & \multicolumn{2}{c}{0.8604} & \multicolumn{2}{c}{0.9167} \\
    \bottomrule
  \end{tabular}}
\end{table}

\FloatBarrier
\subsection{SingerDINO: Slot Count, Cross-Register Fidelity, and Length Invariance}
\label{sec:analysis-register}

Evaluating standalone SingerDINO encoders built on
WeSpeaker~\citep{wang2022wespeaker} across slot counts $K\in\{2,4,8,16\}$ on a
proprietary verification and retrieval gallery validates both design choices
of \cref{sec:multi-embedding} (\cref{tab:register,app:multivocal}).
First, across every slot count and evaluation condition, permutation-invariant
Hungarian set matching outperforms single-vector pooled readout from the exact
same checkpoint. Preserving unordered multi-slot geometry therefore retains
discriminative timbral information that averaging discards. Second, $K=4$
maximizes zero-shot generalization to unseen singers: under mismatched partial
queries and enrollment (200 unseen identities, 2,000 queries), $K=4$ set
matching cuts equal error rate (EER) from 10.85\% (pretrained WeSpeaker) and
3.50\% (pooled readout) to 3.25\%, and raises Recall@1 from 35.70\% and 58.25\%
to 60.30\% (74.15\% on full recordings). Expanding to $K=16$ improves
memorization on seen singers (81.43\% full R@1) while lowering unseen-singer
R@1 across every split (58.25\% partial), so $K=4$ gives the strongest
generalization capacity for \method.

Downstream synthesis studies confirm both cross-register transfer and
prompt-length robustness. On a separate frozen-VAE singing model ($K=8$,
\cref{app:multivocal}), combining SingerDINO slots with the acoustic prefix
lifts strict cross-register target similarity ($n=57$) from 0.468 to 0.489 (and
from 0.450 to 0.470 on 3~s prompts), while replacing a single pooled WeSpeaker
vector with multi-slot conditioning without acoustic prefix raises full-reference
cosine similarity from 0.628 to 0.650 ($n=1,012$). Although
SingerDINO trains with a 120~s crop cap, evaluating native short prompts
(median 7.72~s, range 3.58--11.65~s) versus 120~s looped prompts across 6,664
reannotated SoulX-Singer-Eval pairs changes WavLM similarity by less than
0.0012 (0.9126 vs.\ 0.9133 MIDI, 0.8961 vs.\ 0.8972 F0, and $+0.0010$ on the
1,667 hash-matched subset, \cref{app:multivocal}). Short prompts therefore
require no artificial looping at inference.

\begin{table}[!t]
  \centering
  \caption{SingerDINO verification and retrieval across slot counts
    $K\in\{2,4,8,16\}$ on the proprietary multi-singer gallery (\cref{app:multivocal},
    best values per column in bold). Cells give EER (\%, $\downarrow$) / R@1
    (\%, $\uparrow$). $K=8$ uses random gain perturbation ($\pm 6$ / $\pm 3$~dB),
    whereas $K\in\{2,4,16\}$ use 0~dB gain.}
  \label{tab:register}
  \small
  \setlength{\tabcolsep}{4pt}
  \begin{tabular*}{\textwidth}{@{\extracolsep{\fill}}llcccc@{}}
    \toprule
    \textbf{Slot Count} & \textbf{Readout} & \begin{tabular}[b]{@{}c@{}}\textbf{Unseen}\\\textbf{Full / Full}\end{tabular} & \begin{tabular}[b]{@{}c@{}}\textbf{Unseen}\\\textbf{Partial / Partial}\end{tabular} & \begin{tabular}[b]{@{}c@{}}\textbf{Seen}\\\textbf{Full / Full}\end{tabular} & \begin{tabular}[b]{@{}c@{}}\textbf{Seen}\\\textbf{Partial / Partial}\end{tabular} \\
    \midrule
    WeSpeaker~\citep{wang2022wespeaker} & Pretrained & 8.00 / 58.05 & 10.85 / 35.70 & 7.63 / 57.81 & 10.06 / 36.50 \\
    \addlinespace
    \multirow{2}{*}{$K=2$} & Pooled & 2.70 / 71.10 & 3.89 / 55.55 & 1.84 / 78.88 & 2.98 / 66.37 \\
     & Set & 2.53 / 73.85 & 3.60 / 59.55 & 1.74 / 80.26 & 2.75 / 68.54 \\
    \addlinespace
    \multirow{2}{*}{$K=4$ (selected)} & Pooled & 2.55 / 72.95 & 3.50 / 58.25 & 1.73 / 80.17 & 2.62 / 68.35 \\
     & Set & 2.45 / \best{74.15} & \best{3.25} / \best{60.30} & 1.66 / 80.67 & \best{2.46} / 69.48 \\
    \addlinespace
    \multirow{2}{*}{$K=8$ ($\pm 6$/3~dB)} & Pooled & \best{2.40} / 72.45 & 3.80 / 58.20 & 2.04 / 78.62 & 3.17 / 66.07 \\
     & Set & \best{2.40} / 73.65 & 3.50 / 59.35 & 1.96 / 79.02 & 3.00 / 66.81 \\
    \addlinespace
    \multirow{2}{*}{$K=16$} & Pooled & 2.64 / 72.80 & 3.60 / 57.90 & \best{1.57} / \best{81.45} & 2.53 / 69.77 \\
     & Set & 2.50 / 73.10 & 3.60 / 58.25 & \best{1.57} / 81.43 & 2.48 / \best{69.84} \\
    \bottomrule
  \end{tabular*}
\end{table}

\FloatBarrier
\subsection{Cross-Modal Speech-to-Singing Transfer}
\label{sec:analysis-twopass}

Spoken references sit far below singing tessitura and carry unaligned
conversational prosody, so naively conditioning on raw speech degrades
articulation. On 27 same-language pairs drawn from 9 training-overlapping
spoken prompts (24 Mandarin and 3 Japanese) evaluated with \method (CFG~3.0,
\cref{tab:speech-ref}), two-semitone quantized MIDI beats continuous speech F0
and zero-pitch MIDI on speaker similarity (0.8760 WavLM, 0.6842 ERes2NetV2),
yet untransposed Mandarin error remains 38.80\% because of pitch-range
mismatch. Pairing two-semitone quantization with vocable-filtered tempo
matching and integer-semitone score transposition resolves this bottleneck:
single-pass median alignment cuts Mandarin syllable error nearly eightfold to
4.81\% while lifting speaker similarity to 0.9571 WavLM and 0.8035 ERes2NetV2,
and approximate $+5$~semitone transposition reaches 5.16\% Mandarin SER and
25.91\% Japanese kana CER across the three Japanese pairs. Adding a second
noise-reused pass nudges RPA50 up slightly (56.76\% to 57.61\%) at a minor
similarity trade-off.

\begin{table}[!t]
  \centering
  \caption{Cross-modal speech-to-singing evaluation (27 pairs from 9 speakers:
    24 Mandarin, 3 Japanese) with \method (CFG~3.0, best values per panel in
    bold). Panel~A tests untransposed Pass-1 conditioning, and Panel~B applies
    two-semitone quantized MIDI with tempo-matched integer-semitone
    transposition.}
  \label{tab:speech-ref}
  \small
  \setlength{\tabcolsep}{3.5pt}
  \begin{tabular*}{\textwidth}{@{\extracolsep{\fill}}lcccccc@{}}
    \toprule
    \textbf{Conditioning / Transfer Setting} & \textbf{WavLM $\uparrow$} & \textbf{ERes2 $\uparrow$} & \begin{tabular}[b]{@{}c@{}}\textbf{Zh SER}\\\textbf{(\%) $\downarrow$}\end{tabular} & \begin{tabular}[b]{@{}c@{}}\textbf{Ja CER}\\\textbf{(\%) $\downarrow$}\end{tabular} & \begin{tabular}[b]{@{}c@{}}\textbf{RPA50}\\\textbf{(\%) $\uparrow$}\end{tabular} & \begin{tabular}[b]{@{}c@{}}\textbf{Note MAE}\\\textbf{(c) $\downarrow$}\end{tabular} \\
    \midrule
    \multicolumn{7}{c}{\textbf{Panel A: Untransposed Pass-1 Reference Conditioning ($n=27$)}} \\
    \midrule
    Continuous speech F0 & 0.8625 & 0.6653 & 38.49 & 29.71 & \best{82.91} & \best{17.81} \\
    Two-semitone quantized MIDI & \best{0.8760} & \best{0.6842} & 38.80 & \best{29.35} & 72.25 & 38.09 \\
    Zero-pitch MIDI & 0.8713 & 0.6523 & \best{38.41} & \best{29.35} & 74.48 & 32.30 \\
    \midrule
    \multicolumn{7}{c}{\textbf{Panel B: Two-Semitone Quantized MIDI with Tempo-Matched Transposition ($n=27$)}} \\
    \midrule
    Approx.\ ($+5$~st), Single-pass & 0.9475 & 0.7298 & 5.16 & \best{25.91} & 60.45 & \best{30.20} \\
    Approx.\ ($+5$~st), Two-pass reuse & 0.9383 & 0.6941 & 5.58 & 27.27 & \best{60.54} & 32.34 \\
    Median-aligned (nearest st), Single-pass & \best{0.9571} & \best{0.8035} & \best{4.81} & 26.82 & 56.76 & 38.25 \\
    Median-aligned (nearest st), Two-pass reuse & 0.9509 & 0.7638 & 5.16 & 26.36 & 57.61 & 36.19 \\
    \bottomrule
  \end{tabular*}
\end{table}

\subsection{Distillation Architecture and Method Comparison}
\label{sec:analysis-distill}

Across four two-step distillation families initialized from the identical
20-step \method teacher over its matched frozen Stage~2 VAE (2,065 vocal and
836 instrument clips), every student cuts pooled single-GPU RTF by roughly
$12\times$ (from 0.3344/0.3339 to 0.0281--0.0285 / 0.0275--0.0276), yet the
choice of distillation objective governs the quality-control trade-off
(\cref{tab:distill-main,app:distillation}).

Clipped DMD2~\citep{yin2024dmd2} with a latent-only critic achieves the tightest
continuous-F0 tracking (20.67~cents) but suffers a sharp drop in perceptual
singing quality (4.1505 SingMOS, well below the 4.2431 teacher). Two-stage
AnyFlow~\citep{gu2026anyflow} recovers strong singing quality (4.3036 SingMOS)
and leads on solo GuitarSet onset F1 (0.8367), yet trails on continuous-F0
tracking (29.95~cents). Combining residual-orthogonal PDMD~\citep{wang2026pdmd}
(\cref{rem:pdmd}) with our online guidance bridge and dual latent and EnCodec
waveform critics reaches the best overall balance (\distilled): peak 4.3152
SingMOS, lowest regular MIDI kana error (13.65\%), strong continuous-F0
tracking (23.86~cents, and 22.86~cents under extended distillation), and high
NSynth and Slakh2100 CLAP similarity (0.8513 / 0.8345). Controlled ablations in
\cref{app:distillation} verify that both projecting the teacher-critic
discrepancy $\mathbf{d}$ orthogonal to the sample-wise prediction residual
$\mathbf{r}$ (as an empirical drift and variance regularizer, because
$\mathbf{r}$ combines stochastic posterior denoising residual with online
critic estimation error) and independent query re-noising (sampling fresh
$\boldsymbol{\eta}$ rather than reusing rollout noise $\boldsymbol{\epsilon}$)
are required: reusing rollout noise drops SingMOS from 4.2826 to 4.2625 and
inflates regular MIDI Mel MAE from 1.1552 to 1.3128, while removing projection
raises regular MIDI kana error from 15.31\% to 19.44\%.

\begin{table}[!t]
  \centering
  \caption{Controlled comparison of two-step distillation methods against the
    20-step \method teacher (CFG~3.0) across all 2,065 vocal clips and
    NSynth/Slakh2100/GuitarSet instruments (\cref{app:distillation}, best
    two-step student values per column in bold). All students run two
    conditional DiT calls at CFG~1.0.}
  \label{tab:distill-main}
  \small
  \setlength{\tabcolsep}{4pt}
  \resizebox{\textwidth}{!}{%
  \begin{tabular}{@{}lcrrrrrr@{}}
    \toprule
    \textbf{Model / Distillation Family} & \shortstack{\textbf{Steps}\\\textbf{(Calls)}} & \shortstack{\textbf{SingMOS $\uparrow$}\\\textbf{(All / Reg.\ M)}} & \shortstack{\textbf{Reg.\ M}\\\textbf{Kana (\%) $\downarrow$}} & \shortstack{\textbf{F0 Ctrl}\\\textbf{MAE (c) $\downarrow$}} & \shortstack{\textbf{NSynth / Slakh}\\\textbf{CLAP $\uparrow$}} & \shortstack{\textbf{GuitarSet}\\\textbf{Onset F1 $\uparrow$}} & \shortstack{\textbf{Pooled RTF $\downarrow$}\\\textbf{(M / F0)}} \\
    \midrule
    \method (Teacher, CFG~3.0) & 20 (40) & 4.2431 / 4.2408 & 21.71 & 29.28 & 0.8559 / 0.8386 & 0.7733 & 0.3344 / 0.3339 \\
    \midrule
    \textbf{\distilled} (PDMD~\citep{wang2026pdmd} + Dual GAN) & 2 (2) & \best{4.3152} / 4.2999 & \best{13.65} & 23.86 & \best{0.8513} / 0.8345 & 0.6860 & 0.0282 / \best{0.0275} \\
    PDMD + Dual GAN (extended) & 2 (2) & 4.3016 / 4.2832 & 18.92 & 22.86 & 0.8476 / 0.8357 & 0.6948 & 0.0285 / \best{0.0275} \\
    Clipped DMD2~\citep{yin2024dmd2} + Latent GAN & 2 (2) & 4.1505 / 4.0523 & 13.75 & \best{20.67} & 0.8510 / 0.8272 & 0.6454 & 0.0285 / 0.0276 \\
    AnyFlow~\citep{gu2026anyflow} Stage~2 & 2 (2) & 4.3036 / \best{4.3017} & 15.46 & 29.95 & 0.8503 / 0.8310 & \best{0.8367} & 0.0285 / \best{0.0275} \\
    Hybrid Flow-Map + PDMD & 2 (2) & 4.2522 / 4.2699 & 21.80 & 30.09 & 0.8343 / \best{0.8389} & 0.7659 & \best{0.0281} / \best{0.0275} \\
    \bottomrule
  \end{tabular}}
\end{table}

\FloatBarrier
\section{Related Work and Discussion}
\label{sec:related-discussion}

\subsection{Related Work}
\label{sec:related}

\paragraph{Singing voice synthesis.}
Early neural score-to-singing systems targeted fixed training speakers:
DiffSinger~\citep{liu2022diffsinger} denoises mel spectrograms from a score,
VISinger~\citep{zhang2022visinger} performs end-to-end variational waveform
synthesis, and VISinger2~\citep{zhang2023visinger2} adds a digital signal
processing decoder for full-band fidelity. Learn2Sing~\citep{xue2021learn2sing}
and Learn2Sing~2.0~\citep{xue2022learn2sing2} transfer singing to target
speakers who have only spoken data via a teacher corpus. Zero-shot singing
systems extend synthesis to unseen identities from short references:
StyleSinger~\citep{zhang2024stylesinger} and TCSinger~\citep{zhang2024tcsinger}
combine a single speaker embedding with fine-grained style codes drawn from the
same reference, while Everyone-Can-Sing~\citep{dai2025everyonecansing} clones a
voice from 5~s of speech with learned style tokens. Recent flow-matching DiTs
such as SoulX-Singer~\citep{soulxsinger2026} (trained on over 42,000 hours) and
YingMusic-Singer~\citep{zheng2025yingmusicsinger} condition on an audio prompt
and support either MIDI or an extracted F0 curve, whereas commercial ACE
Studio~\citep{acestudio2026docs} trains dedicated voicebanks from 30--100
minutes of singing per voice. \method advances beyond these systems in three
ways: it unifies singing and monophonic instruments within one shared model,
captures multi-register vocal identity via permutation-invariant SingerDINO
slots instead of a single pooled vector, and decouples phrasing from timbre
across arbitrary scores through shared-weight two-pass decoding.

\paragraph{Speech, singing, and instrument unification.}
Zero-shot speech synthesizers such as VALL-E~\citep{chen2025valle} and
Voicebox~\citep{le2023voicebox} established in-context prompt cloning, and
UniVoice~\citep{univoice2026} extends conditional flow matching to speech and
MIDI-driven singing without instruments or continuous-F0 control. On the
instrumental side, DDSP~\citep{engel2020ddsp} and
MIDI-DDSP~\citep{wu2022mididdsp} synthesize fixed instrument sets, whereas
zero-shot models such as TokenSynth~\citep{tokensynth2025} (autoregressive
codec tokens with CLAP conditioning), AnySynth~\citep{anysynth2026} (in-context
mel-spectrogram flow matching), and LiveSynth~\citep{livesynth2026} (causal
streaming adversarial generator reporting 10~ms latency and 0.88 RTF on an M3
MacBook Air) handle instruments exclusively. T5-All~\citep{t5all2026} adapted a
multi-instrument diffusion model to voice conversion, yet pooling instruments
into the vocal generator dropped naturalness relative to a vocal-only model
(53.15 vs.\ 68.63 on speech and 49.94 vs.\ 59.11 on singing). In contrast,
\method pairs in-context complex-STFT latent prefixes and SingerDINO vocal
slots with JLFT co-adaptation to surpass dedicated open specialists in both
domains simultaneously (\cref{sec:eval-svs,sec:eval-instrument}).

\paragraph{Latent-generator co-adaptation and few-step distillation.}
Training an image autoencoder jointly with a diffusion model from scratch was
introduced in GenFirst~\citep{genfirst2026}. JLFT adapts variational
prior-entropy decomposition to post-pretraining audio adaptation:
\cref{prop:jlft} establishes equal weighting of acoustic flow-matching and
posterior entropy gradient terms on the encoder across both pitch modes while
leaving instantaneous direct DiT flow-matching gradients unscaled by $\gamma$
at fixed encoder parameters, and our ablations show that co-adaptation improves
perceptual fidelity and conditioning accuracy over both Stage~1 pretraining and
frozen-VAE SFT on the identical curated post-training mixture. For fast
sampling, DMD~\citep{yin2024dmd} and DMD2~\citep{yin2024dmd2} match re-noised
student and teacher scores, PDMD~\citep{wang2026pdmd} projects the
distribution-matching update orthogonal to the sample-wise prediction residual,
and MeanFlow~\citep{geng2025meanflow} and AnyFlow~\citep{gu2026anyflow} learn
two-time flow maps. \distilled combines residual-orthogonal PDMD with an online
CFG bridge and dual latent and complex-STFT waveform critics to surpass its
20-step teacher on objective vocal quality at $11.9\times$ lower RTF.

\subsection{Discussion and Limitations}
\label{sec:discussion}

\paragraph{Practical value and deployment regimes.}
Consolidating singing voices, speech, and solo instruments into one 1B backbone
replaces separate vocal voicebanks and instrument plugins in music production.
For offline studio rendering, 20-step \method clones unseen vocalists and
instruments from short unlooped prompts (median 7.72~s) with higher perceptual
quality than both open zero-shot specialists and commercial multi-minute
voicebanks (\cref{sec:eval-svs,sec:eval-instrument}). Because both domains share one
continuous F0 space, musicians can play monophonic instrument lines directly
into singing without DAW MIDI programming, hum melodies directly into solo
instrument tracks, or decouple phrasing from singer identity via two-pass
decoding (\cref{app:samples}). For interactive score editing and rapid
auditioning on a single GPU, two-step \distilled delivers $11.9\times$ lower
latency (0.0282 pooled RTF, 0.0097 on 30~s clips) while matching or exceeding
teacher vocal quality.

\paragraph{Evaluation scope and methodological boundaries.}
Several concrete boundaries define the scope of these results. First, blind
human listening panels cover single-pass Mandarin and English full-length
singing (92 songs, 24 listeners) and unseen monophonic instruments (60 clips, 13
listeners), with one rater judging all systems per item without multi-rater
per-item overlap for inter-rater variance estimation. Japanese singing,
cross-modal speech-to-singing transfer, two-pass performance controls, and
\distilled are evaluated with automatic predictors (SingMOS, CalMOS, AES-PQ)
and objective metrics, while extended cross-domain workflows
(instrument-to-singing, singing-to-instrument, instrument timbre conversion,
singing-to-speech, and speech voice conversion) are demonstrated qualitatively
(\cref{app:samples}). Outside multi-seed SingerDINO retrieval runs, benchmark
scores are single-run point estimates.

Second, two-pass performance transfer transmits only the continuous F0 contour
(pitch, vibrato, portamento, and transitions) from the performance reference,
so breathiness, phonation type, dynamics, and articulation remain governed by
the timbre reference and lyrics. Cross-modal speech-to-singing transfer
requires two-semitone pitch quantization and tempo-matched integer
transposition (\cref{sec:analysis-twopass}), and its 9 spoken prompts overlap
training speakers with only three Japanese pairs.

Third, distillation introduces specific trade-offs alongside its speed and
SingMOS gains. While \distilled lifts vocal SingMOS (4.3152 vs.\ 4.2431), cuts
regular MIDI kana CER (13.65\% vs.\ 21.71\%), and improves Slakh2100 Onset F1
(0.7713 vs.\ 0.7614), kana CER drifts upward under extended distillation
(18.92\%), regular English F0 WER rises relative to the 20-step teacher
(10.98\% vs.\ 8.29\%), and GuitarSet solo guitar Onset F1 trails the CFG~3.0
teacher (0.6860 vs.\ 0.7733, whereas AnyFlow reaches 0.8367 at higher
continuous-F0 error). In the Stage~3 optimization-scale comparison, learning
rate increased alongside batch size, so batch-scale and step-size effects are
not isolated separately.

Fourth, \method generates complete clips offline instead of streaming frame by
frame, so we make no claim on streaming time to first audio (unlike LiveSynth).
Internal training and evaluation partitions remain proprietary, whereas public
benchmarks (\cref{app:baselines}) can be reproduced directly. Comparison against
commercial ACE Studio reflects differing data budgets (multi-minute voicebanks
vs.\ short zero-shot prompts) and an evolving hosted product. Finally, the
$K=8$ SingerDINO synthesis ablations (\cref{app:multivocal}) used a smaller
200M-parameter frozen-VAE DiT, whereas the isolated 8~s/30~s module timings
(\cref{app:distillation}) used an earlier frozen-VAE two-step
student with identical 1B backbone dimensions.

\section{Conclusion}
\label{sec:conclusion}

\method shows that zero-shot singing voice synthesis and monophonic instrument
rendering do not require separate, single-domain architectures. Unifying both
domains inside one 1B dual-mode flow-matching DiT with three targeted training
advances establishes a new perceptual and objective standard across singing and
instruments. SingerDINO preserves vocal identity across registers via
permutation-invariant multi-slot self-distillation, JLFT co-adapts the
complex-STFT VAE and DiT with equal weighting of acoustic flow-matching and
posterior entropy gradient terms to surpass frozen-VAE SFT on the same curated
post-training data, and two-step PDMD projected orthogonal to the sample-wise
prediction residual with dual latent-waveform critics compiles the generator
into \distilled. In blind human listening, \method leads
every open and commercial baseline across 92 bilingual full-length songs (4.05
timbre similarity, 4.21 audio quality, and 4.14 overall listening MOS, with
5.51\% English WER and 1.74\% Mandarin SER) and 60 unseen monophonic instruments
(4.39, 4.35, and 4.29 MOS, with 100.0\% timbre consistency). \distilled cuts
single-GPU pooled RTF by $11.9\times$ (to 0.0282 across 1,012 clips and 0.0097
on 30~s clips) while lifting predicted singing quality from 4.2431 to 4.3152
SingMOS.

Immediate next experiments are blind human listening evaluations of \distilled
and cross-singer two-pass performance transfer, multilingual curated JLFT
post-training mixtures that lower Japanese kana CER without losing speaker
fidelity, and hybrid
distillation objectives that combine PDMD's vocal quality and continuous-F0
precision (23.86~cents) with AnyFlow's solo guitar Onset F1 (0.8367) while
closing the regular English F0 WER gap.

\clearpage
\bibliographystyle{plainnat}
\begingroup\raggedright 
\bibliography{references}

\begin{thebibliography}{77}
\providecommand{\natexlab}[1]{#1}
\providecommand{\url}[1]{\texttt{#1}}
\expandafter\ifx\csname urlstyle\endcsname\relax
  \providecommand{\doi}[1]{doi: #1}\else
  \providecommand{\doi}{doi: \begingroup \urlstyle{rm}\Url}\fi

\bibitem[{ACE Studio}(2026)]{acestudio2026docs}
{ACE Studio}.
\newblock Cloning a voice for {Vocal Synth}.
\newblock \url{https://docs.acestudio.ai/voice-cloning/cloning-a-voice-for-vocal-synth}, 2026.
\newblock Accessed 2026-10-29.

\bibitem[Boersma(2024)]{praatrawac}
Paul Boersma.
\newblock Pitch analysis by raw autocorrelation.
\newblock Praat Manual, 2024.
\newblock URL \url{https://www.fon.hum.uva.nl/praat/manual/pitch_analysis_by_raw_autocorrelation.html}.

\bibitem[Caron et~al.(2021)Caron, Touvron, Misra, J{\'e}gou, Mairal, Bojanowski, and Joulin]{caron2021dino}
Mathilde Caron, Hugo Touvron, Ishan Misra, Herv{\'e} J{\'e}gou, Julien Mairal, Piotr Bojanowski, and Armand Joulin.
\newblock Emerging properties in self-supervised vision transformers.
\newblock arXiv:2104.14294, 2021.
\newblock URL \url{https://arxiv.org/abs/2104.14294}.

\bibitem[Chang et~al.(2024)Chang, Benetos, Kirchhoff, and Dixon]{chang2024yourmt3}
Sungkyun Chang, Emmanouil Benetos, Holger Kirchhoff, and Simon Dixon.
\newblock {YourMT3+}: Multi-instrument music transcription with enhanced transformer architectures and cross-dataset stem augmentation.
\newblock In \emph{IEEE 34th International Workshop on Machine Learning for Signal Processing (MLSP)}, pages 1--6, 2024.
\newblock \doi{10.1109/mlsp58920.2024.10734819}.
\newblock URL \url{https://arxiv.org/abs/2407.04822}.

\bibitem[Chen et~al.(2026)Chen, Li, Liu, and Zhou]{chen2026wansong}
Binghui Chen, Pandeng Li, Yu~Liu, and Jingren Zhou.
\newblock {WanSong v1.0 Technical Report}.
\newblock \emph{arXiv preprint arXiv:2607.14749}, 2026.

\bibitem[Chen et~al.(2022)Chen, Wang, Chen, Wu, Liu, Chen, Li, Kanda, Yoshioka, Xiao, Wu, Zhou, Ren, Qian, Qian, Wu, Zeng, Yu, and Wei]{chen2022wavlm}
Sanyuan Chen, Chengyi Wang, Zhengyang Chen, Yu~Wu, Shujie Liu, Zhuo Chen, Jinyu Li, Naoyuki Kanda, Takuya Yoshioka, Xiong Xiao, Jian Wu, Long Zhou, Shuo Ren, Yanmin Qian, Yao Qian, Jian Wu, Michael Zeng, Xiangzhan Yu, and Furu Wei.
\newblock {WavLM}: Large-scale self-supervised pre-training for full stack speech processing.
\newblock \emph{IEEE Journal of Selected Topics in Signal Processing}, 2022.
\newblock \doi{10.1109/JSTSP.2022.3188113}.

\bibitem[Chen et~al.(2025)Chen, Wang, Wu, Zhang, Zhou, Liu, Chen, Liu, Wang, Li, He, Zhao, and Wei]{chen2025valle}
Sanyuan Chen, Chengyi Wang, Yu~Wu, Ziqiang Zhang, Long Zhou, Shujie Liu, Zhuo Chen, Yanqing Liu, Huaming Wang, Jinyu Li, Lei He, Sheng Zhao, and Furu Wei.
\newblock Neural codec language models are zero-shot text to speech synthesizers.
\newblock \emph{IEEE Transactions on Audio, Speech and Language Processing}, 33:\penalty0 705--718, 2025.
\newblock \doi{10.1109/TASLPRO.2025.3530270}.

\bibitem[Chen et~al.(2024)Chen, Zheng, Wang, Cheng, Chen, Zhang, and Li]{chen2024eres2netv2}
Yafeng Chen, Siqi Zheng, Hui Wang, Luyao Cheng, Qian Chen, Shiliang Zhang, and Junjie Li.
\newblock {ERes2NetV2}: Boosting short-duration speaker verification performance with computational efficiency.
\newblock arXiv:2406.02167, 2024.
\newblock URL \url{https://arxiv.org/abs/2406.02167}.

\bibitem[Dai et~al.(2026)Dai, Fan, Li, Li, Li, Ma, Ma, Ni, Shi, Tian, Wang, Wu, Yu, Zhang, Zhao, Zhao, and Zhu]{dai2026fullsong}
Junyu Dai, Xinyue Fan, Weiqin Li, Xiangang Li, Yunjia Li, Bin Ma, Yukun Ma, Chongjia Ni, Yufei Shi, Biao Tian, Haoxu Wang, Menglin Wu, Jianwei Yu, Huaicheng Zhang, Han Zhao, Shengkui Zhao, and Haina Zhu.
\newblock {Pushing the Frontier of Full-Song Generation: Hierarchical Autoregressive Planning Meets Flow-Matching Rendering}.
\newblock \emph{arXiv preprint arXiv:2607.20253}, 2026.

\bibitem[Dai et~al.(2025)Dai, Wang, Dannenberg, and Jin]{dai2025everyonecansing}
Shuqi Dai, Yunyun Wang, Roger~B. Dannenberg, and Zeyu Jin.
\newblock {Everyone-Can-Sing}: Zero-shot singing voice synthesis and conversion with speech reference.
\newblock In \emph{ICASSP 2025 - 2025 IEEE International Conference on Acoustics, Speech and Signal Processing (ICASSP)}, pages 1--5, Hyderabad, India, 2025. IEEE.
\newblock \doi{10.1109/ICASSP49660.2025.10889751}.

\bibitem[D{\'e}fossez et~al.(2023)D{\'e}fossez, Copet, Synnaeve, and Adi]{defossez2022encodec}
Alexandre D{\'e}fossez, Jade Copet, Gabriel Synnaeve, and Yossi Adi.
\newblock High fidelity neural audio compression.
\newblock \emph{Transactions on Machine Learning Research}, 2023.
\newblock ISSN 2835-8856.
\newblock URL \url{https://openreview.net/forum?id=ivCd8z8zR2}.

\bibitem[Deng et~al.(2019)Deng, Guo, Xue, and Zafeiriou]{deng2019arcface}
Jiankang Deng, Jia Guo, Niannan Xue, and Stefanos Zafeiriou.
\newblock {ArcFace}: Additive angular margin loss for deep face recognition.
\newblock arXiv:1801.07698v3, 2019.
\newblock URL \url{https://arxiv.org/abs/1801.07698v3}.

\bibitem[Engel et~al.(2017)Engel, Resnick, Roberts, Dieleman, Norouzi, Eck, and Simonyan]{engel2017nsynth}
Jesse Engel, Cinjon Resnick, Adam Roberts, Sander Dieleman, Mohammad Norouzi, Douglas Eck, and Karen Simonyan.
\newblock Neural audio synthesis of musical notes with {W}ave{N}et autoencoders.
\newblock In Doina Precup and Yee~Whye Teh, editors, \emph{Proceedings of the 34th International Conference on Machine Learning}, volume~70 of \emph{Proceedings of Machine Learning Research}, pages 1068--1077. PMLR, 2017.
\newblock URL \url{https://proceedings.mlr.press/v70/engel17a.html}.

\bibitem[Engel et~al.(2020)Engel, Hantrakul, Gu, and Roberts]{engel2020ddsp}
Jesse Engel, Lamtharn Hantrakul, Chenjie Gu, and Adam Roberts.
\newblock {DDSP}: Differentiable digital signal processing.
\newblock In \emph{International Conference on Learning Representations (ICLR)}, 2020.
\newblock URL \url{https://openreview.net/forum?id=B1x1ma4tDr}.

\bibitem[Esser et~al.(2024)Esser, Kulal, Blattmann, Entezari, M{\"u}ller, Saini, Levi, Lorenz, Sauer, Boesel, Podell, Dockhorn, English, and Rombach]{esser2024sd3}
Patrick Esser, Sumith Kulal, Andreas Blattmann, Rahim Entezari, Jonas M{\"u}ller, Harry Saini, Yam Levi, Dominik Lorenz, Axel Sauer, Frederic Boesel, Dustin Podell, Tim Dockhorn, Zion English, and Robin Rombach.
\newblock Scaling rectified flow transformers for high-resolution image synthesis.
\newblock In \emph{Proceedings of the 41st International Conference on Machine Learning}, volume 235 of \emph{Proceedings of Machine Learning Research}, pages 12606--12633. PMLR, 2024.
\newblock URL \url{https://proceedings.mlr.press/v235/esser24a.html}.

\bibitem[Feng et~al.(2026)Feng, Wu, Song, Dai, Wang, Yuan, Gong, Zhao, Guo, Yu, Zhang, Yang, and Yan]{feng2026stepmusic}
Chengli Feng, Zhiyue Wu, Jiahao Song, Zheqi Dai, Boyang Wang, Ruibin Yuan, Junming Gong, Wenxiao Zhao, Jing Guo, Gang Yu, Xiangyu Zhang, Xuerui Yang, and Chao Yan.
\newblock {StepAudio 3 Music Technical Report}.
\newblock \emph{arXiv preprint arXiv:2609.16034}, 2026.

\bibitem[Ferreira et~al.(2026)Ferreira, Botelho, Silva, Casanova, Faustino, Oliveira, Galv{\~a}o~Filho, and Soares]{ferreira2026calmos}
Alef~Iury Ferreira, Pedro Botelho, Fernanda Silva, Daniel Casanova, Rafael Faustino, Frederico Oliveira, Arlindo Galv{\~a}o~Filho, and Anderson da~Silva Soares.
\newblock {CAL-MOS}: Bridging layers with adapters for robust mos prediction across speech foundation models.
\newblock In \emph{Interspeech 2026}, pages 174--179, 2026.
\newblock \doi{10.21437/Interspeech.2026-2960}.
\newblock URL \url{https://arxiv.org/abs/2609.14956}.

\bibitem[Geng et~al.(2025{\natexlab{a}})Geng, Deng, Bai, Kolter, and He]{geng2025meanflow}
Zhengyang Geng, Mingyang Deng, Xingjian Bai, J.~Zico Kolter, and Kaiming He.
\newblock Mean flows for one-step generative modeling.
\newblock \emph{arXiv preprint arXiv:2505.13447}, 2025{\natexlab{a}}.
\newblock URL \url{https://arxiv.org/abs/2505.13447}.

\bibitem[Geng et~al.(2025{\natexlab{b}})Geng, Lu, Wu, Shechtman, Kolter, and He]{geng2025imf}
Zhengyang Geng, Yiyang Lu, Zongze Wu, Eli Shechtman, J.~Zico Kolter, and Kaiming He.
\newblock Improved mean flows: On the challenges of fastforward generative models.
\newblock \emph{arXiv preprint arXiv:2512.02012}, 2025{\natexlab{b}}.
\newblock URL \url{https://arxiv.org/abs/2512.02012}.

\bibitem[Gu et~al.(2026)Gu, Fang, Jiang, Mao, Han, Cai, and Shou]{gu2026anyflow}
Yuchao Gu, Guian Fang, Yuxin Jiang, Weijia Mao, Song Han, Han Cai, and Mike~Zheng Shou.
\newblock {AnyFlow}: Any-step video diffusion model with on-policy flow map distillation.
\newblock \emph{arXiv preprint arXiv:2605.13724}, 2026.
\newblock URL \url{https://arxiv.org/abs/2605.13724}.

\bibitem[Henrich(2006)]{henrich2006registers}
Nathalie Henrich.
\newblock Mirroring the voice from {Garcia} to the present day: Some insights into singing voice registers.
\newblock \emph{Logopedics Phoniatrics Vocology}, 31\penalty0 (1):\penalty0 3--14, 2006.
\newblock \doi{10.1080/14015430500344844}.

\bibitem[Ho and Salimans(2022)]{ho2022cfg}
Jonathan Ho and Tim Salimans.
\newblock Classifier-free diffusion guidance.
\newblock \emph{arXiv preprint arXiv:2207.12598}, 2022.

\bibitem[Huang et~al.(2021)Huang, Chen, Ren, Liu, Cui, and Zhao]{huang2021opensinger}
Rongjie Huang, Feiyang Chen, Yi~Ren, Jinglin Liu, Chenye Cui, and Zhou Zhao.
\newblock {Multi-Singer}: Fast multi-singer singing voice vocoder with a large-scale corpus.
\newblock In \emph{Proceedings of the 29th ACM International Conference on Multimedia}, pages 3945--3954, 2021.
\newblock \doi{10.1145/3474085.3475437}.

\bibitem[Jing et~al.(2026)Jing, Zhang, Yang, Wu, Fan, and Wu]{anysynth2026}
Chong Jing, Junan Zhang, Jing Yang, Yulun Wu, Fan Fan, and Zhizheng Wu.
\newblock {AnySynth}: Zero-shot instrument cloning via in-context learning and asymmetric hierarchical guidance.
\newblock \emph{arXiv preprint arXiv:2607.11143}, 2026.

\bibitem[Kim et~al.(2025)Kim, Koo, Lee, Joung, and Lee]{tokensynth2025}
Kyungsu Kim, Junghyun Koo, Sungho Lee, Haesun Joung, and Kyogu Lee.
\newblock {TokenSynth}: A token-based neural synthesizer for instrument cloning and text-to-instrument.
\newblock In \emph{ICASSP 2025 - 2025 IEEE International Conference on Acoustics, Speech and Signal Processing (ICASSP)}, pages 1--5. IEEE, 2025.
\newblock \doi{10.1109/ICASSP49660.2025.10888403}.

\bibitem[Kim et~al.(2026)Kim, Kim, and Lee]{livesynth2026}
Kyungsu Kim, Yejin Kim, and Kyogu Lee.
\newblock {LiveSynth}: A streaming neural synthesizer for instrument cloning and text-to-instrument.
\newblock \emph{arXiv preprint arXiv:2610.13054}, 2026.

\bibitem[Kingma and Welling(2014)]{kingma2014vae}
Diederik~P. Kingma and Max Welling.
\newblock Auto-encoding variational {B}ayes.
\newblock In \emph{International Conference on Learning Representations (ICLR)}, 2014.
\newblock URL \url{https://arxiv.org/abs/1312.6114}.

\bibitem[Kong et~al.(2020)Kong, Cao, Iqbal, Wang, Wang, and Plumbley]{kong2020panns}
Qiuqiang Kong, Yin Cao, Turab Iqbal, Yuxuan Wang, Wenwu Wang, and Mark~D. Plumbley.
\newblock {PANNs}: Large-scale pretrained audio neural networks for audio pattern recognition.
\newblock \emph{IEEE/ACM Transactions on Audio, Speech, and Language Processing}, 28:\penalty0 2880--2894, 2020.
\newblock URL \url{https://arxiv.org/abs/1912.10211}.

\bibitem[Kuhn(1955)]{kuhn1955hungarian}
H.~W. Kuhn.
\newblock The {H}ungarian method for the assignment problem.
\newblock \emph{Naval Research Logistics Quarterly}, 2\penalty0 (1--2):\penalty0 83--97, 1955.
\newblock \doi{10.1002/nav.3800020109}.

\bibitem[Lam et~al.(2023)Lam, Tian, Li, Yin, Feng, Tu, Ji, Xia, Ma, Song, Chen, Wang, and Wang]{lam2023efficient}
Max W.~Y. Lam, Qiao Tian, Tang Li, Zongyu Yin, Siyuan Feng, Ming Tu, Yuliang Ji, Rui Xia, Mingbo Ma, Xuchen Song, Jitong Chen, Yuping Wang, and Yuxuan Wang.
\newblock Efficient neural music generation.
\newblock In \emph{Advances in Neural Information Processing Systems}, volume~36, pages 17450--17463, 2023.

\bibitem[Lam et~al.(2025)Lam, Xing, You, Wu, Yin, Jiang, Liu, Liu, Li, Lu, Chen, Feng, Zhao, Liu, Song, Li, and Zhou]{lam2025analyzable}
Max W.~Y. Lam, Yijin Xing, Weiya You, Jingcheng Wu, Zongyu Yin, Fuqiang Jiang, Hangyu Liu, Feng Liu, Xingda Li, Wei-Tsung Lu, Hanyu Chen, Tong Feng, Tianwei Zhao, Chien-Hung Liu, Xuchen Song, Yang Li, and Yahui Zhou.
\newblock Analyzable chain-of-musical-thought prompting for high-fidelity music generation.
\newblock \emph{arXiv preprint arXiv:2503.19611}, 2025.

\bibitem[Larsen et~al.(2016)Larsen, S{\o}nderby, Larochelle, and Winther]{larsen2016vaegan}
Anders Boesen~Lindbo Larsen, S{\o}ren~Kaae S{\o}nderby, Hugo Larochelle, and Ole Winther.
\newblock Autoencoding beyond pixels using a learned similarity metric.
\newblock In Maria~Florina Balcan and Kilian~Q. Weinberger, editors, \emph{Proceedings of The 33rd International Conference on Machine Learning}, volume~48 of \emph{Proceedings of Machine Learning Research}, pages 1558--1566, New York, New York, USA, 2016. PMLR.
\newblock URL \url{https://proceedings.mlr.press/v48/larsen16.html}.

\bibitem[Le et~al.(2023)Le, Vyas, Shi, Karrer, Sari, Moritz, Williamson, Manohar, Adi, Mahadeokar, and Hsu]{le2023voicebox}
Matthew Le, Apoorv Vyas, Bowen Shi, Brian Karrer, Leda Sari, Rashel Moritz, Mary Williamson, Vimal Manohar, Yossi Adi, Jay Mahadeokar, and Wei-Ning Hsu.
\newblock {Voicebox}: Text-guided multilingual universal speech generation at scale.
\newblock In A.~Oh, T.~Naumann, A.~Globerson, K.~Saenko, M.~Hardt, and S.~Levine, editors, \emph{Advances in Neural Information Processing Systems}, volume~36, pages 14005--14034. Curran Associates, Inc., 2023.
\newblock \doi{10.52202/075280-0618}.

\bibitem[Lei et~al.(2024)Lei, Zhou, Tang, Lam, Liu, Liu, Wu, Kang, Wu, and Meng]{lei2024songcreator}
Shun Lei, Yixuan Zhou, Boshi Tang, Max W.~Y. Lam, Feng Liu, Hangyu Liu, Jingcheng Wu, Shiyin Kang, Zhiyong Wu, and Helen Meng.
\newblock {SongCreator}: Lyrics-based universal song generation.
\newblock In \emph{Advances in Neural Information Processing Systems}, volume~37, pages 80107--80140, 2024.

\bibitem[Li et~al.(2024)Li, Yuan, Zhang, Ma, Chen, Yin, Lin, Ragni, Benetos, Gyenge, Dannenberg, Liu, Chen, Xia, Shi, Huang, Guo, and Fu]{li2024mert}
Yizhi Li, Ruibin Yuan, Ge~Zhang, Yinghao Ma, Xingran Chen, Hanzhi Yin, Chenghua Lin, Anton Ragni, Emmanouil Benetos, Norbert Gyenge, Roger Dannenberg, Ruibo Liu, Wenhu Chen, Gus Xia, Yemin Shi, Wenhao Huang, Yike Guo, and Jie Fu.
\newblock {MERT}: Acoustic music understanding model with large-scale self-supervised training.
\newblock In \emph{International Conference on Learning Representations (ICLR)}, 2024.
\newblock URL \url{https://arxiv.org/abs/2306.00107}.

\bibitem[Lin et~al.(2024)Lin, Liu, Li, and Yang]{lin2024common}
Shanchuan Lin, Bingchen Liu, Jiashi Li, and Xiao Yang.
\newblock Common diffusion noise schedules and sample steps are flawed.
\newblock In \emph{Proceedings of the IEEE/CVF Conference on Computer Vision and Pattern Recognition (CVPR)}, 2024.
\newblock URL \url{https://arxiv.org/abs/2305.08891}.

\bibitem[Lipman et~al.(2023)Lipman, Chen, Ben-Hamu, Nickel, and Le]{lipman2023flowmatching}
Yaron Lipman, Ricky T.~Q. Chen, Heli Ben-Hamu, Maximilian Nickel, and Matt Le.
\newblock Flow matching for generative modeling.
\newblock In \emph{International Conference on Learning Representations (ICLR)}, 2023.
\newblock URL \url{https://openreview.net/forum?id=PqvMRDCJT9t}.

\bibitem[Liu et~al.(2022)Liu, Li, Ren, Chen, and Zhao]{liu2022diffsinger}
Jinglin Liu, Chengxi Li, Yi~Ren, Feiyang Chen, and Zhou Zhao.
\newblock {DiffSinger}: Singing voice synthesis via shallow diffusion mechanism.
\newblock \emph{Proceedings of the AAAI Conference on Artificial Intelligence}, 36\penalty0 (10):\penalty0 11020--11028, 2022.
\newblock \doi{10.1609/aaai.v36i10.21350}.

\bibitem[Liu et~al.(2023)Liu, Gong, and Liu]{liu2023rectifiedflow}
Xingchao Liu, Chengyue Gong, and Qiang Liu.
\newblock Flow straight and fast: Learning to generate and transfer data with rectified flow.
\newblock In \emph{International Conference on Learning Representations (ICLR)}, 2023.
\newblock URL \url{https://arxiv.org/abs/2209.03003}.

\bibitem[Locatello et~al.(2020)Locatello, Weissenborn, Unterthiner, Mahendran, Heigold, Uszkoreit, Dosovitskiy, and Kipf]{locatello2020slot}
Francesco Locatello, Dirk Weissenborn, Thomas Unterthiner, Aravindh Mahendran, Georg Heigold, Jakob Uszkoreit, Alexey Dosovitskiy, and Thomas Kipf.
\newblock Object-centric learning with slot attention.
\newblock In \emph{Advances in Neural Information Processing Systems}, 2020.
\newblock URL \url{https://arxiv.org/abs/2006.15055}.

\bibitem[Loshchilov and Hutter(2019)]{loshchilov2019adamw}
Ilya Loshchilov and Frank Hutter.
\newblock Decoupled weight decay regularization.
\newblock In \emph{International Conference on Learning Representations}, 2019.
\newblock URL \url{https://arxiv.org/abs/1711.05101v3}.

\bibitem[Ma et~al.(2024)Ma, {\O}land, Ragni, Del~Sette, Saitis, Donahue, Lin, Plachouras, Benetos, Shatri, Morreale, Zhang, Fazekas, Xia, Zhang, Manco, Huang, Guinot, Lin, Marinelli, Lam, Sharma, Kong, Dannenberg, Yuan, Wu, Wu, Dai, Lei, Kang, Dixon, Chen, Huang, Du, Qu, Tan, Li, Tian, Wu, Wu, Ma, and Wang]{ma2024foundation}
Yinghao Ma, Anders {\O}land, Anton Ragni, Bleiz~MacSen Del~Sette, Charalampos Saitis, Chris Donahue, Chenghua Lin, Christos Plachouras, Emmanouil Benetos, Elona Shatri, Fabio Morreale, Ge~Zhang, Gy{\"o}rgy Fazekas, Gus Xia, Huan Zhang, Ilaria Manco, Jiawen Huang, Julien Guinot, Liwei Lin, Luca Marinelli, Max W.~Y. Lam, Megha Sharma, Qiuqiang Kong, Roger~B. Dannenberg, Ruibin Yuan, Shangda Wu, Shih-Lun Wu, Shuqi Dai, Shun Lei, Shiyin Kang, Simon Dixon, Wenhu Chen, Wenhao Huang, Xingjian Du, Xingwei Qu, Xu~Tan, Yizhi Li, Zeyue Tian, Zhiyong Wu, Zhizheng Wu, Ziyang Ma, and Ziyu Wang.
\newblock Foundation models for music: A survey.
\newblock \emph{arXiv preprint arXiv:2408.14340}, 2024.

\bibitem[Maman et~al.(2026)Maman, Zalkow, Berendes, Sani, Dittmar, and M{\"u}ller]{t5all2026}
Ben Maman, Frank Zalkow, Hans-Ulrich Berendes, Paolo Sani, Christian Dittmar, and Meinard M{\"u}ller.
\newblock Adapting diffusion-based music synthesis to speech and singing voice conversion.
\newblock In \emph{Proceedings of the 29th International Conference on Digital Audio Effects (DAFx26)}, pages 339--346, Cambridge, MA, USA, September 2026.
\newblock URL \url{https://dafx.de/paper-archive/2026/papers/DAFx26_paper_42.pdf}.

\bibitem[Manilow et~al.(2019)Manilow, Wichern, Seetharaman, and Le~Roux]{manilow2019slakh}
Ethan Manilow, Gordon Wichern, Prem Seetharaman, and Jonathan Le~Roux.
\newblock Cutting music source separation some {Slakh}: A dataset to study the impact of training data quality and quantity.
\newblock In \emph{IEEE Workshop on Applications of Signal Processing to Audio and Acoustics (WASPAA)}, pages 45--49, 2019.
\newblock \doi{10.1109/WASPAA.2019.8937170}.

\bibitem[Mao et~al.(2017)Mao, Li, Xie, Lau, Wang, and Smolley]{mao2017lsgan}
Xudong Mao, Qing Li, Haoran Xie, Raymond Y.~K. Lau, Zhen Wang, and Stephen~Paul Smolley.
\newblock Least squares generative adversarial networks.
\newblock In \emph{Proceedings of the IEEE International Conference on Computer Vision (ICCV)}, pages 2813--2821. IEEE, 2017.
\newblock \doi{10.1109/ICCV.2017.304}.

\bibitem[Panayotov et~al.(2015)Panayotov, Chen, Povey, and Khudanpur]{panayotov2015librispeech}
Vassil Panayotov, Guoguo Chen, Daniel Povey, and Sanjeev Khudanpur.
\newblock {LibriSpeech}: An {ASR} corpus based on public domain audio books.
\newblock In \emph{2015 IEEE International Conference on Acoustics, Speech and Signal Processing (ICASSP)}, pages 5206--5210, 2015.
\newblock \doi{10.1109/ICASSP.2015.7178964}.

\bibitem[Peebles and Xie(2023)]{peebles2023dit}
William Peebles and Saining Xie.
\newblock Scalable diffusion models with transformers.
\newblock In \emph{Proceedings of the IEEE/CVF International Conference on Computer Vision (ICCV)}, pages 4172--4182, 2023.
\newblock \doi{10.1109/ICCV51070.2023.00387}.

\bibitem[Qian et~al.(2026)Qian, Meng, Zheng, Zhu, Lin, Dai, Xie, Cao, Shang, Wu, Liu, Wen, Zhao, Jiang, Chen, Yin, Tao, Wei, Xie, and Wang]{soulxsinger2026}
Jiale Qian, Hao Meng, Tian Zheng, Pengcheng Zhu, Haopeng Lin, Yuhang Dai, Hanke Xie, Wenxiao Cao, Ruixuan Shang, Jun Wu, Hongmei Liu, Hanlin Wen, Jian Zhao, Zhonglin Jiang, Yong Chen, Shunshun Yin, Ming Tao, Jianguo Wei, Lei Xie, and Xinsheng Wang.
\newblock {SoulX-Singer}: Towards high-quality zero-shot singing voice synthesis.
\newblock \emph{arXiv preprint arXiv:2602.07803}, 2026.

\bibitem[Su et~al.(2024)Su, Ahmed, Lu, Pan, Bo, and Liu]{su2024roformer}
Jianlin Su, Murtadha Ahmed, Yu~Lu, Shengfeng Pan, Wen Bo, and Yunfeng Liu.
\newblock {RoFormer}: Enhanced transformer with rotary position embedding.
\newblock \emph{Neurocomputing}, 568:\penalty0 127063, 2024.
\newblock \doi{10.1016/j.neucom.2023.127063}.

\bibitem[Sundberg and Thal{\'e}n(2010)]{sundberg2010twang}
Johan Sundberg and Margareta Thal{\'e}n.
\newblock What is ``twang''?
\newblock \emph{Journal of Voice}, 24\penalty0 (6):\penalty0 654--660, 2010.
\newblock \doi{10.1016/j.jvoice.2009.03.003}.

\bibitem[{\v S}vec et~al.(2008){\v S}vec, Sundberg, and Hertegård]{svec2008registers}
Jan~G. {\v S}vec, Johan Sundberg, and Stellan Hertegård.
\newblock Three registers in an untrained female singer analyzed by videokymography, strobolaryngoscopy and sound spectrography.
\newblock \emph{The Journal of the Acoustical Society of America}, 123\penalty0 (1):\penalty0 347--353, 2008.
\newblock \doi{10.1121/1.2804939}.

\bibitem[Tang et~al.(2025)Tang, Liu, Feng, Zhao, Han, Yu, Shi, and Jin]{tang2025singmospro}
Yuxun Tang, Lan Liu, Wenhao Feng, Yiwen Zhao, Jionghao Han, Yifeng Yu, Jiatong Shi, and Qin Jin.
\newblock {SingMOS-Pro}: An comprehensive benchmark for singing quality assessment.
\newblock \emph{arXiv preprint arXiv:2510.01812}, 2025.
\newblock URL \url{https://arxiv.org/abs/2510.01812}.

\bibitem[Thal{\'e}n and Sundberg(2001)]{thalen2001styles}
Margareta Thal{\'e}n and Johan Sundberg.
\newblock Describing different styles of singing: A comparison of a female singer's voice source in ``classical'', ``pop'', ``jazz'' and ``blues''.
\newblock \emph{Logopedics Phoniatrics Vocology}, 26\penalty0 (2):\penalty0 82--93, 2001.
\newblock \doi{10.1080/140154301753207458}.

\bibitem[Tjandra et~al.(2025)Tjandra, Wu, Guo, Hoffman, Ellis, Vyas, Shi, Chen, Le, Zacharov, Wood, Lee, and Hsu]{tjandra2025audiobox}
Andros Tjandra, Yi-Chiao Wu, Baishan Guo, John Hoffman, Brian Ellis, Apoorv Vyas, Bowen Shi, Sanyuan Chen, Matt Le, Nick Zacharov, Carleigh Wood, Ann Lee, and Wei-Ning Hsu.
\newblock Meta {Audiobox} aesthetics: Unified automatic quality assessment for speech, music, and sound.
\newblock \emph{arXiv preprint arXiv:2502.05139}, 2025.
\newblock URL \url{https://arxiv.org/abs/2502.05139}.

\bibitem[Wang et~al.(2022{\natexlab{a}})Wang, Liang, Wang, Chen, Zhang, Xiang, Deng, and Qian]{wang2022wespeaker}
Hongji Wang, Chengdong Liang, Shuai Wang, Zhengyang Chen, Binbin Zhang, Xu~Xiang, Yanlei Deng, and Yanmin Qian.
\newblock {WeSpeaker}: A research and production oriented speaker embedding learning toolkit.
\newblock arXiv:2210.17016, 2022{\natexlab{a}}.
\newblock URL \url{https://arxiv.org/abs/2210.17016}.

\bibitem[Wang et~al.(2023)Wang, Zheng, Chen, Cheng, and Chen]{wang2023campplus}
Hui Wang, Siqi Zheng, Yafeng Chen, Luyao Cheng, and Qian Chen.
\newblock {CAM++}: A fast and efficient network for speaker verification using context-aware masking.
\newblock arXiv:2303.00332, 2023.
\newblock URL \url{https://arxiv.org/abs/2303.00332}.

\bibitem[Wang et~al.(2022{\natexlab{b}})Wang, Wang, Zhu, Wu, Li, Xue, Zhang, Xie, and Bi]{wang2022opencpop}
Yu~Wang, Xinsheng Wang, Pengcheng Zhu, Jie Wu, Hanzhao Li, Heyang Xue, Yongmao Zhang, Lei Xie, and Mengxiao Bi.
\newblock {Opencpop}: A high-quality open source {C}hinese popular song corpus for singing voice synthesis.
\newblock In \emph{Proc. Interspeech 2022}, pages 4242--4246. ISCA, 2022{\natexlab{b}}.
\newblock \doi{10.21437/Interspeech.2022-48}.

\bibitem[Wang et~al.(2026)Wang, Yuan, Wang, Yang, Zhang, Yuan, Huang, Liu, Wang, Yang, Ma, and Qian]{wang2026pdmd}
Zimo Wang, Junkun Yuan, Angtian Wang, Haotian Yang, Canyu Zhang, Siyuan Yuan, Xingchang Huang, Bo~Liu, Yizhi Wang, Yiding Yang, Chongyang Ma, and Gordon~Guocheng Qian.
\newblock {PDMD}: Projected distribution matching distillation for video diffusion models.
\newblock \emph{arXiv preprint arXiv:2609.35768}, 2026.
\newblock URL \url{https://arxiv.org/abs/2609.35768}.

\bibitem[Wei et~al.(2023)Wei, Cao, Dan, and Chen]{wei2023rmvpe}
Haojie Wei, Xueke Cao, Tangpeng Dan, and Yueguo Chen.
\newblock {RMVPE}: A robust model for vocal pitch estimation in polyphonic music.
\newblock In \emph{Proc. Interspeech}, pages 528--532, 2023.
\newblock \doi{10.21437/Interspeech.2023-528}.
\newblock URL \url{https://arxiv.org/abs/2306.15412}.

\bibitem[Wu et~al.(2022)Wu, Manilow, Deng, Swavely, Kastner, Cooijmans, Courville, Huang, and Engel]{wu2022mididdsp}
Yusong Wu, Ethan Manilow, Yi~Deng, Rigel Swavely, Kyle Kastner, Tim Cooijmans, Aaron Courville, Cheng-Zhi~Anna Huang, and Jesse Engel.
\newblock {MIDI-DDSP}: Detailed control of musical performance via hierarchical modeling.
\newblock In \emph{International Conference on Learning Representations (ICLR)}, 2022.
\newblock URL \url{https://openreview.net/forum?id=UseMOjWENv}.

\bibitem[Wu et~al.(2023)Wu, Chen, Zhang, Hui, Berg-Kirkpatrick, and Dubnov]{wu2023clap}
Yusong Wu, Ke~Chen, Tianyu Zhang, Yuchen Hui, Taylor Berg-Kirkpatrick, and Shlomo Dubnov.
\newblock Large-scale contrastive language-audio pretraining with feature fusion and keyword-to-caption augmentation.
\newblock In \emph{ICASSP 2023 - 2023 IEEE International Conference on Acoustics, Speech and Signal Processing (ICASSP)}, pages 1--5. IEEE, 2023.
\newblock \doi{10.1109/ICASSP49357.2023.10095969}.

\bibitem[Xi et~al.(2018)Xi, Bittner, Pauwels, Ye, and Bello]{xi2018guitarset}
Qingyang Xi, Rachel~M. Bittner, Johan Pauwels, Xuzhou Ye, and Juan~Pablo Bello.
\newblock {GuitarSet}: A dataset for guitar transcription.
\newblock In \emph{Proceedings of the 19th International Society for Music Information Retrieval Conference (ISMIR)}, pages 453--460, 2018.

\bibitem[Xu et~al.(2026)Xu, Wang, Yuan, Lei, Wang, Cheng, Zhang, Zhang, Chen, Wang, Wang, Guo, Liu, Lin, Guo, Hu, Xie, Ma, Xue, Guo, Zhu, Wei, Li, Lv, Wang, Chu, and Wu]{xu2026qwenmusic}
Jin Xu, Kangdi Wang, Ruibin Yuan, Shun Lei, Xiong Wang, Xize Cheng, Xueyao Zhang, Yang Zhang, Yiheng Chen, Yongqi Wang, Yue Wang, Zhifang Guo, Zihan Liu, Zijian Lin, Dake Guo, Hangrui Hu, Lei Xie, Linhan Ma, Wei Xue, Wenxiang Guo, Xinfa Zhu, Xipin Wei, Yangze Li, Yuanjun Lv, Yuxuan Wang, Yunfei Chu, and Zhiyong Wu.
\newblock {Qwen-Music Technical Report}.
\newblock \emph{arXiv preprint arXiv:2607.11699}, 2026.

\bibitem[Xue et~al.(2021)Xue, Yang, Lei, Xie, and Li]{xue2021learn2sing}
Heyang Xue, Shan Yang, Yi~Lei, Lei Xie, and Xiulin Li.
\newblock {Learn2Sing}: Target speaker singing voice synthesis by learning from a singing teacher.
\newblock In \emph{2021 IEEE Spoken Language Technology Workshop (SLT)}, pages 522--529, 2021.
\newblock \doi{10.1109/SLT48900.2021.9383585}.

\bibitem[Xue et~al.(2022)Xue, Wang, Zhang, Xie, Zhu, and Bi]{xue2022learn2sing2}
Heyang Xue, Xinsheng Wang, Yongmao Zhang, Lei Xie, Pengcheng Zhu, and Mengxiao Bi.
\newblock {Learn2Sing 2.0}: Diffusion and mutual information-based target speaker {SVS} by learning from singing teacher.
\newblock In \emph{Proc. Interspeech 2022}, pages 4267--4271, 2022.
\newblock \doi{10.21437/Interspeech.2022-960}.

\bibitem[Yin et~al.(2024{\natexlab{a}})Yin, Gharbi, Park, Zhang, Shechtman, Durand, and Freeman]{yin2024dmd2}
Tianwei Yin, Micha{\"e}l Gharbi, Taesung Park, Richard Zhang, Eli Shechtman, Fr{\'e}do Durand, and William~T. Freeman.
\newblock Improved distribution matching distillation for fast image synthesis.
\newblock In A.~Globerson, L.~Mackey, D.~Belgrave, A.~Fan, U.~Paquet, J.~Tomczak, and C.~Zhang, editors, \emph{Advances in Neural Information Processing Systems}, volume~37, pages 47455--47487. Curran Associates, Inc., 2024{\natexlab{a}}.
\newblock \doi{10.52202/079017-1505}.

\bibitem[Yin et~al.(2024{\natexlab{b}})Yin, Gharbi, Zhang, Shechtman, Durand, Freeman, and Park]{yin2024dmd}
Tianwei Yin, Micha{\"e}l Gharbi, Richard Zhang, Eli Shechtman, Fr{\'e}do Durand, William~T. Freeman, and Taesung Park.
\newblock One-step diffusion with distribution matching distillation.
\newblock In \emph{Proceedings of the IEEE/CVF Conference on Computer Vision and Pattern Recognition (CVPR)}, pages 6613--6623, 2024{\natexlab{b}}.
\newblock \doi{10.1109/CVPR52733.2024.00632}.

\bibitem[Yuan et~al.(2026)Yuan, Pan, Jiang, Wu, Zhou, Sun, Li, Zhang, Gu, Tian, Dai, Lin, Li, Wu, Liu, Wang, Liu, Wang, Ma, Yin, Chen, Zhang, Ma, Liao, Zhao, Huang, Yan, Ke, Yu, Liu, Guo, Xue, Xia, Xue, and Guo]{yuan2026yue2}
Ruibin Yuan, Jiahao Pan, Junyan Jiang, Zhiyue Wu, Ziya Zhou, Jiankai Sun, Yizhi Li, Ge~Zhang, Yicheng Gu, Zeyue Tian, Junyu Dai, Hanfeng Lin, Kai Li, Shangda Wu, Xuanjie Liu, Jiaming Wang, Zihan Liu, Yue Wang, Yinghao Ma, Hanzhi Yin, Kangrui Chen, Xinyue Zhang, Ziyang Ma, Mengqi Liao, Hejia Zhao, Guowei Huang, Chao Yan, Lei Ke, Jianwei Yu, Bei Liu, Joe Guo, Liumeng Xue, Gus Xia, Wei Xue, and Yike Guo.
\newblock {YuE2: Unifying Symbolic and Audio Music Generation at Frontier Quality}.
\newblock \emph{arXiv preprint arXiv:2609.33757}, 2026.

\bibitem[Zhang et~al.(2022{\natexlab{a}})Zhang, Li, Wang, Deng, Liu, Ren, He, Huang, Zhu, Chen, and Zhao]{zhang2022m4singer}
Lichao Zhang, Ruiqi Li, Shoutong Wang, Liqun Deng, Jinglin Liu, Yi~Ren, Jinzheng He, Rongjie Huang, Jieming Zhu, Xiao Chen, and Zhou Zhao.
\newblock {M4Singer}: A multi-style, multi-singer and musical score provided {M}andarin singing corpus.
\newblock In S.~Koyejo, S.~Mohamed, A.~Agarwal, D.~Belgrave, K.~Cho, and A.~Oh, editors, \emph{Advances in Neural Information Processing Systems}, volume~35, pages 6914--6926. Curran Associates, Inc., 2022{\natexlab{a}}.
\newblock \doi{10.52202/068431-0501}.
\newblock Datasets and Benchmarks Track.

\bibitem[Zhang et~al.(2022{\natexlab{b}})Zhang, Cong, Xue, Xie, Zhu, and Bi]{zhang2022visinger}
Yongmao Zhang, Jian Cong, Heyang Xue, Lei Xie, Pengcheng Zhu, and Mengxiao Bi.
\newblock {VISinger}: Variational inference with adversarial learning for end-to-end singing voice synthesis.
\newblock In \emph{ICASSP 2022 - 2022 IEEE International Conference on Acoustics, Speech and Signal Processing (ICASSP)}, pages 7237--7241, 2022{\natexlab{b}}.
\newblock \doi{10.1109/ICASSP43922.2022.9747664}.

\bibitem[Zhang et~al.(2023)Zhang, Xue, Li, Xie, Guo, Zhang, and Gong]{zhang2023visinger2}
Yongmao Zhang, Heyang Xue, Hanzhao Li, Lei Xie, Tingwei Guo, Ruixiong Zhang, and Caixia Gong.
\newblock {VISinger2}: High-fidelity end-to-end singing voice synthesis enhanced by digital signal processing synthesizer.
\newblock In \emph{Proc. Interspeech 2023}, pages 4444--4448, 2023.
\newblock \doi{10.21437/Interspeech.2023-391}.

\bibitem[Zhang et~al.(2024{\natexlab{a}})Zhang, Huang, Li, He, Xia, Chen, Duan, Huai, and Zhao]{zhang2024stylesinger}
Yu~Zhang, Rongjie Huang, Ruiqi Li, JinZheng He, Yan Xia, Feiyang Chen, Xinyu Duan, Baoxing Huai, and Zhou Zhao.
\newblock {StyleSinger}: Style transfer for out-of-domain singing voice synthesis.
\newblock \emph{Proceedings of the AAAI Conference on Artificial Intelligence}, 38\penalty0 (17):\penalty0 19597--19605, 2024{\natexlab{a}}.
\newblock \doi{10.1609/aaai.v38i17.29932}.

\bibitem[Zhang et~al.(2024{\natexlab{b}})Zhang, Jiang, Li, Pan, He, Huang, Wang, and Zhao]{zhang2024tcsinger}
Yu~Zhang, Ziyue Jiang, Ruiqi Li, Changhao Pan, Jinzheng He, Rongjie Huang, Chuxin Wang, and Zhou Zhao.
\newblock {TCSinger}: Zero-shot singing voice synthesis with style transfer and multi-level style control.
\newblock In Yaser Al-Onaizan, Mohit Bansal, and Yun-Nung Chen, editors, \emph{Proceedings of the 2024 Conference on Empirical Methods in Natural Language Processing}, pages 1960--1975, Miami, Florida, USA, November 2024{\natexlab{b}}. Association for Computational Linguistics.
\newblock \doi{10.18653/v1/2024.emnlp-main.117}.
\newblock URL \url{https://aclanthology.org/2024.emnlp-main.117/}.

\bibitem[Zhang et~al.(2024{\natexlab{c}})Zhang, Pan, Guo, Li, Zhu, Wang, Xu, Lu, Hong, Wang, Zhang, He, Jiang, Chen, Yang, Zhou, Cheng, and Zhao]{zhang2024gtsinger}
Yu~Zhang, Changhao Pan, Wenxiang Guo, Ruiqi Li, Zhiyuan Zhu, Jialei Wang, Wenhao Xu, Jingyu Lu, Zhiqing Hong, Chuxin Wang, LiChao Zhang, Jinzheng He, Ziyue Jiang, Yuxin Chen, Chen Yang, Jiecheng Zhou, Xinyu Cheng, and Zhou Zhao.
\newblock {GTSinger}: A global multi-technique singing corpus with realistic music scores for all singing tasks.
\newblock In A.~Globerson, L.~Mackey, D.~Belgrave, A.~Fan, U.~Paquet, J.~Tomczak, and C.~Zhang, editors, \emph{Advances in Neural Information Processing Systems}, volume~37, pages 1117--1140. Curran Associates, Inc., 2024{\natexlab{c}}.
\newblock \doi{10.52202/079017-0034}.
\newblock Datasets and Benchmarks Track.

\bibitem[Zheng et~al.(2026{\natexlab{a}})Zheng, Zhang, Yang, Chen, Zhu, Deng, and Zhang]{genfirst2026}
Guangting Zheng, Yiyuan Zhang, Tao Yang, Yunpeng Chen, Rui Zhu, Jiajun Deng, and Yanyong Zhang.
\newblock {GenFirst}: Generation before reconstruction for stable end-to-end latent generative modeling.
\newblock \emph{arXiv preprint arXiv:2608.29335}, 2026{\natexlab{a}}.

\bibitem[Zheng et~al.(2025)Zheng, Hao, Ma, Zhang, Chen, Ding, Chen, and Xie]{zheng2025yingmusicsinger}
Junjie Zheng, Chunbo Hao, Guobin Ma, Xiaoyu Zhang, Gongyu Chen, Chaofan Ding, Zihao Chen, and Lei Xie.
\newblock {YingMusic-Singer}: Zero-shot singing voice synthesis and editing with annotation-free melody guidance.
\newblock \emph{arXiv preprint arXiv:2512.04779}, 2025.

\bibitem[Zheng et~al.(2026{\natexlab{b}})Zheng, Xue, Ren, Ding, Liu, and Chen]{univoice2026}
Junjie Zheng, Huixin Xue, Shihong Ren, Chaofan Ding, Hao Liu, and Zihao Chen.
\newblock {UniVoice}: A unified model for speech and singing voice generation.
\newblock \emph{arXiv preprint arXiv:2606.05852}, 2026{\natexlab{b}}.

\end{thebibliography}
\endgroup

\clearpage
\beginappendix
\suppressfloats[t] 
\section{Architecture and Conditioning Specifications}
\label{app:architecture}

\Cref{tab:architecture} summarizes the executed \method model dimensions. The
complex-STFT variational autoencoder (23,662,146 parameters: 6,818,816 encoder
and 16,843,330 decoder parameters) operates on 44.1~kHz mono audio at a
1,024-sample hop (43.0664 frames per second) with 64 acoustic latent channels.
During Stage~1 pretraining, Stage~2 JLFT, and the frozen-VAE curated SFT
ablation, acoustic reference prefixes and targets draw from the diagonal
Gaussian posterior
$\boldsymbol{\mu}+(\operatorname{softplus}(\mathbf{s})+10^{-4})\odot\boldsymbol{\epsilon}$,
where $\boldsymbol{\mu}$ and $\mathbf{s}$ denote the encoder mean and
unconstrained scale tensors and $\boldsymbol{\epsilon}\sim\mathcal{N}(\mathbf{0},\mathbf{I})$
is standard Gaussian noise (with the Stage~0 VAE frozen in Stage~1 and
frozen-VAE SFT, and co-adapted with the DiT in Stage~2 JLFT). Content conditions combine 512-dimensional
embeddings across 224 phoneme entries, 129 discrete note-pitch entries, and 360
continuous F0 bins (spaced at 20~cents per bin) through four 1D convolutional
blocks into a 384-dimensional conditioning stream at hop 512, which is
average-pooled to hop 1,024. Nominal note pitch is smoothed over 60~ms, and the
pitch residual relative to nominal score pitch is clipped to $[-12, 12]$
semitones, divided by 8, and repeated across 64 auxiliary pitch channels
(zeroed in continuous-F0 mode and inverted at inference). Each of the $K=4$
SingerDINO vocal slot vectors (WeSpeaker ResNet34 backbone) passes through a
bias-free linear projection from 192 to 1,280 dimensions (245,760 parameters)
into the 32-layer Diffusion Transformer (1,060,256,897 total trainable DiT and
frontend parameters).

\begin{table}[t]
  \centering
  \caption{Model architecture and exact parameter configuration for \method.}
  \label{tab:architecture}
  \small
  \setlength{\tabcolsep}{5pt}
  \begin{tabular}{@{}L{3.5cm}L{7.4cm}L{4.7cm}@{}}
    \toprule
    \textbf{Component} & \textbf{Configuration} & \textbf{Dimensions / Count} \\
    \midrule
    Complex-STFT VAE & 44.1~kHz mono, hop 1,024 (43.0664~Hz), Gaussian sample & 23,662,146 params, 64 latent ch \\
    Content frontend & 4 conv blocks, hop 512 pooled to 1,024, 224 ph / 129 note / 360 F0 bins & 512 embed $\to$ 384 conditioning width \\
    Auxiliary pitch branch & 60~ms note smoothing, $[-12,12]$~st residual / 8 & 64 channels (0 in F0 mode) \\
    SingerDINO projection & Bias-free linear projection from $K=4$ SingerDINO slots & $192 \to 1280$, 245,760 params \\
    DiT backbone & Depth 32, hidden width 1,280, 16 heads (head dim 80), RMSNorm ($\epsilon=10^{-6}$) & 1,060,256,897 trainable total \\
    \bottomrule
  \end{tabular}
\end{table}

\section{Training Data and Preprocessing}
\label{app:data}

Stage~1 pretraining and Stage~3 distillation train on the full multi-domain
proprietary audio corpus covering singing voices, spoken audio, and solo
monophonic instruments, sampling equally (50\%/50\%) between discrete MIDI
score conditioning and continuous F0 conditioning for singing and instruments
while conditioning speech in F0 mode. Stage~2 JLFT and the ablated frozen-VAE
curated supervised fine-tuning (SFT) baseline both resume from the identical
converged Stage~1 checkpoint on the exact same curated proprietary
post-training mixture (using the same 50\%/50\% MIDI and F0 mode sampling),
differing solely in whether the complex-STFT VAE is co-adapted jointly with
the DiT or held frozen at its Stage~0 weights.
SingerDINO ($K=4$) vocal embeddings are pre-extracted on the first
$\min(T_{\mathrm{src}}, 120\,\mathrm{s})$ of each training recording of source
duration $T_{\mathrm{src}}$ at 16~kHz,
whereas evaluation prompts are encoded directly from their native reference
clips (3.58--11.65~s in SoulX-Singer-Eval) without looping. A proprietary
speaker-overlapping diagnostic slice (15 MIDI and 58 F0 items in the unified
suite) and the 9-speaker speech-reference transfer set (27 pairs) overlap with
training speaker identities and are therefore reported separately from held-out
test partitions.

\FloatBarrier
\section{Training Objectives and Optimization Setup}
\label{app:schedule}

\Cref{tab:loss-schedule} records the active training objectives across the
complex-STFT VAE (Stage~0), the three-stage flagship recipe (Stage~1
pretraining, Stage~2 JLFT yielding \method, and Stage~3 two-step distillation
yielding \distilled), and the ablated frozen-VAE curated SFT baseline.
\Cref{tab:recipe} summarizes the optimizer, schedule, and EMA smoothing choices
per stage.

Stage~0 trains the complex-STFT VAE~\citep{larsen2016vaegan} with seven-scale
perceptually weighted multi-resolution STFT reconstruction (weight 5.0),
Gaussian KL regularization (weight $10^{-3}$), and a five-scale complex-STFT
least-squares GAN (adversarial weight 0.5, normalized $L_1$ feature matching
0.2). Stage~1 pretrains the 1B-parameter DiT and conditioning frontend from
scratch using AdamW~\citep{loshchilov2019adamw} (peak learning rate $10^{-4}$,
$(\beta_1,\beta_2)=(0.9,0.999)$, $\epsilon=10^{-8}$, weight decay 0.001), an InverseLR
schedule with warmup, gradient clipping at 1.0, EMA
decay 0.999, logit-normal rectified-flow timestep sampling, unconditional
dropout probability $p_{\mathrm{uncond}}=0.15$, and fixed quality token~4. As a controlled post-training ablation, frozen-VAE curated SFT resumes from
the converged Stage~1 backbone on a curated proprietary post-training mixture
while holding the Stage~0 VAE frozen.

Stage~2 JLFT jointly fine-tunes the converged Stage~1 DiT, Stage~0 VAE, and
paired five-scale discriminator on the same curated proprietary post-training
mixture as the frozen-VAE SFT ablation with alternating generator and
discriminator updates (\cref{eq:joint-loss,eq:audio-genfirst}), preserving
equal weighting of acoustic flow-matching and posterior entropy gradient terms
on the encoder across both pitch modes while leaving instantaneous direct DiT
flow-matching gradients unscaled by $\gamma$ at fixed encoder parameters.
Phase~1 uses $\gamma=0.3$, Gaussian KL mean weight $4.096\times 10^{-3}$,
seven-scale MRSTFT weight 5.0, LSGAN adversarial weight 0.5, feature-matching
weight 0.2, linear warmup followed by InverseLR decay, prior gradient
clipping at 1.0, and joint EMA 0.999. The validation-selected Phase~1 EMA
checkpoint is finalized as \method (decoded at CFG 2.5 in primary evaluations
and queried at CFG 3.0 as the Stage~3 teacher). An extended Phase~2 ablation
lowers $\gamma$ to 0.03 and halves peak learning rates without warmup restart.

Stage~3 distills the 20-step \method teacher (CFG~3.0) over its matched frozen
Stage~2 VAE on the full multi-domain proprietary training mixture into
two-step \distilled (CFG~1.0) using PDMD~\citep{wang2026pdmd}
($\lambda_{\mathrm{d}}=0.2$, projecting the teacher-critic discrepancy
orthogonal to the sample-wise prediction residual), a piecewise-linear online
velocity bridge decaying from $0.05$ to $0.0125$ and then to $0$, and dual
latent ($0.16\text{M}$) and waveform ($1.87\text{M}$) softplus-logistic
critics at a $3:1$ auxiliary-to-student update ratio with AdamW and EMA 0.999,
alongside clipped DMD2~\citep{yin2024dmd2} and AnyFlow~\citep{gu2026anyflow}
comparisons (\cref{app:distillation}).

\begin{table}[t]
  \centering
  \caption{Active objective terms across training stages and the ablated frozen-VAE SFT branch.}
  \label{tab:loss-schedule}
  \small
  \setlength{\tabcolsep}{4pt}
  \begin{tabular}{@{}L{1.75cm}L{2.85cm}L{3.7cm}L{3.9cm}L{2.9cm}@{}}
    \toprule
    \textbf{Stage} & \textbf{Trainable Modules} & \textbf{Flow / Prior Loss} & \textbf{Reconstruction / Adv.} & \textbf{Role / Selection} \\
    \midrule
    Stage~0 & VAE encoder \& decoder & None & 7-scale MRSTFT (5.0) + KL ($10^{-3}$) + 5-scale LSGAN (0.5) + feat.\ (0.2) & Pretrained acoustic codec \\
    Stage~1 & DiT + frontend (frozen VAE) & Rectified flow (logit-normal) & None & Multi-domain pretrained backbone \\
    Ablated SFT & DiT + frontend (frozen VAE) & Rectified flow (same curated mix) & None & Frozen-VAE SFT ablation \\
    Stage~2 JLFT (Ph.~1) & Joint VAE + DiT + frontend & DiT FM (1.0), VAE FM \& ent.\ ($\gamma=0.3$), mean KL (0.004096) & 7-scale MRSTFT (5.0) + 5-scale LSGAN (0.5) + feat.\ (0.2) & Validation-selected as \method (CFG 2.5 eval., 3.0 teacher) \\
    JLFT Ph.~2 (abl.) & Joint VAE + DiT + frontend & DiT FM (1.0), VAE FM \& ent.\ ($\gamma=0.03$), mean KL (0.004096) & Same 7-scale MRSTFT + 5-scale LSGAN + feat.\ & Low-$\gamma$ refinement ablation \\
    Stage~3 Distill & 2-step student + $\mathbf{v}_F$ + dual $D$ (frozen Stage~2 VAE) & PDMD (0.2, cap 5.0) + online bridge ($0.05\to 0.0125\to 0$) + fake FM (1.0) & Latent (0.16M) + 5-scale STFT audio (1.87M) softplus GAN ($G$: $6\times 10^{-4}$, $D$: $2\times 10^{-3}$) & Validation-selected as \distilled \\
    \bottomrule
  \end{tabular}
\end{table}

\begin{table}[t]
  \centering
  \caption{Optimizer, schedule family, and EMA smoothing settings per training stage.}
  \label{tab:recipe}
  \small
  \setlength{\tabcolsep}{5pt}
  \begin{tabular}{@{}L{2.4cm}L{4.2cm}L{4.4cm}L{3.8cm}@{}}
    \toprule
    \textbf{Stage} & \textbf{Optimizer / Peak LR} & \textbf{Schedule / Stability} & \textbf{EMA Smoothing} \\
    \midrule
    Stage~0 & AdamW (VAE $1.5\times 10^{-4}$, D $3\times 10^{-4}$) & InverseLR decay & EMA \\
    Stage~1 & AdamW ($10^{-4}$, wd $10^{-3}$) & Warmup + InverseLR / clip 1.0 & 0.999 \\
    Ablated SFT & Resumed AdamW & InverseLR / clip 1.0 & 0.999 \\
    Stage~2 JLFT (Ph.~1) & AdamW (Prior $10^{-4}$, VAE $3\times 10^{-5}$, D $6\times 10^{-5}$) & Warmup + InverseLR / clip 1.0 ($G$/$D$ alt.) & Joint DiT \& VAE 0.999 \\
    JLFT Ph.~2 (abl.) & AdamW (Prior $5\times 10^{-5}$, VAE $1.5\times 10^{-5}$, D $3\times 10^{-5}$) & InverseLR (no warmup restart) / clip 1.0 & Joint DiT \& VAE 0.999 \\
    Stage~3 Distill & AdamW (wd 0) & $3:1$ aux.-to-student ratio, DMD \& GAN ramps / clip 1.0 & 0.999 (frozen Stage~2 VAE) \\
    \bottomrule
  \end{tabular}
\end{table}

\FloatBarrier
\section{Evaluation Benchmarks and Metrics}
\label{app:baselines}

\Cref{tab:datasets} summarizes every human listening panel and objective dataset
partition executed in \cref{sec:evaluation,sec:analysis,app:multivocal}. Public
music datasets include NSynth~\citep{engel2017nsynth},
Slakh2100~\citep{manilow2019slakh}, GuitarSet~\citep{xi2018guitarset},
SoulX-Singer-Eval~\citep{soulxsinger2026},
LibriSpeech~\citep{panayotov2015librispeech},
OpenSinger~\citep{huang2021opensinger}, and
M4Singer~\citep{zhang2022m4singer}. Related singing datasets such as
GTSinger~\citep{zhang2024gtsinger} and Opencpop~\citep{wang2022opencpop} are not
evaluated directly in this benchmark suite. \Cref{tab:metrics} summarizes the
subjective and objective metrics used across singing, instrumental,
speech-to-singing, and retrieval evaluations.

\begin{table}[t]
  \centering
  \caption{Executed evaluation datasets, listening panels, and subset counts.}
  \label{tab:datasets}
  \small
  \setlength{\tabcolsep}{5pt}
  \begin{tabular}{@{}L{4.6cm}L{6.0cm}L{5.0cm}@{}}
    \toprule
    \textbf{Benchmark / Dataset} & \textbf{Scope and Size} & \textbf{Condition / Overlap Status} \\
    \midrule
    Full-song bilingual SVS & 92 Mandarin/English songs (24 listeners, 736 paired ratings) & Held-out zero-shot MIDI singing \\
    Instrument human listening panel & 60 clips across NSynth, Slakh2100, and GuitarSet (13 listeners, 360 paired ratings) & Unseen monophonic instrument timbre and control \\
    SoulX-Singer-Eval~\citep{soulxsinger2026} (reannotated) & 6,664 valid of 7,604 pairs (3,098 MIDI, 3,566 F0) & Public unseen and studio splits, reannotated alignment \\
    NSynth~\citep{engel2017nsynth} & 481 melodies & Monophonic zero-shot instrument synthesis \\
    Slakh2100~\citep{manilow2019slakh} + GuitarSet~\citep{xi2018guitarset} stems & 265 stems & Separated real instrument stems \\
    GuitarSet solo & 90 solo guitar clips & Solo acoustic guitar synthesis \\
    Unified six-route suite & 2,860 items (955+57 MIDI, 996+57 F0, 361$\times$2 inst, 15+58 diag.) & Diagnostic slice (15/58) overlaps training speakers \\
    Curated human singing slice & 199 MIDI + 199 F0 regular studio clips & Studio singing evaluation slice (\cref{app:genfirst}) \\
    9-speaker speech-to-singing set & 27 pairs from 9 speakers (24 Zh, 3 Ja) & Speech-to-singing (training-speaker overlap) \\
    Retrieval gallery (\cref{app:multivocal}) & Proprietary seen/unseen singers (200 unseen), 146 LibriSpeech~\citep{panayotov2015librispeech}, 76 OpenSinger~\citep{huang2021opensinger}, 20 M4Singer~\citep{zhang2022m4singer} & 2,000 unseen, seen proprietary, 173 speech, 899 song queries \\
    \bottomrule
  \end{tabular}
\end{table}

\begin{table}[t]
  \centering
  \caption{Subjective listening protocols and objective metrics used across singing, instrumental, and retrieval benchmarks.}
  \label{tab:metrics}
  \small
  \setlength{\tabcolsep}{5pt}
  \begin{tabular}{@{}L{4.8cm}L{5.6cm}L{5.2cm}@{}}
    \toprule
    \textbf{Metric / Extractor} & \textbf{Measured Property} & \textbf{Direction / Domain} \\
    \midrule
    Human listening MOS & Timbre similarity, audio quality, and overall listening & $\uparrow$ (92 SVS songs and 60 instrument clips) \\
    Human categorical shares (\%) & Instrument timbre good rate, $\ge 80\%$ naturalness, $\ge 90\%$ consistency, MIDI, and lyrics/rhythm & $\uparrow$ (92 SVS songs and 60 instrument clips) \\
    Praat~\citep{praatrawac} (RPA50, Note/Wave/Ctrl MAE) & Pitch tracking within 50~cents and cent deviations & RPA50 $\uparrow$, MAE $\downarrow$ (singing \& inst.) \\
    RMVPE~\citep{wei2023rmvpe} (FFE) & F0 frame error vs.\ ground-truth pitch & $\downarrow$ (SoulX-Singer-Eval) \\
    WavLM~\citep{chen2022wavlm} / ERes2NetV2~\citep{chen2024eres2netv2} & Speaker/timbre cosine similarity to reference & $\uparrow$ (singing \& retrieval EER $\downarrow$ / R@1 $\uparrow$) \\
    SingMOS-Pro~\citep{tang2025singmospro} / CalMOS~\citep{ferreira2026calmos} & Automatic predicted singing quality MOS & $\uparrow$ (non-panel ablations and distillation) \\
    Audiobox Aesthetics~\citep{tjandra2025audiobox} (AES-PQ) & Automatic audio production quality & $\uparrow$ (non-panel ablations and distillation) \\
    CLAP~\citep{wu2023clap} / MERT~\citep{li2024mert} / PANNs~\citep{kong2020panns} & Target/reference musical and timbral cosine similarity & $\uparrow$ (instruments) \\
    YourMT3+~\citep{chang2024yourmt3} (Onset F1), MSS, Mel MAE & Note onset accuracy and STFT/mel spectral fidelity & Onset F1 $\uparrow$, MSS/Mel $\downarrow$ \\
    ASR (Zh SER, Zh CER, En WER, Ja CER) & Lyrical intelligibility (corpus micro or macro per table) & $\downarrow$ (singing and speech-to-singing) \\
    \bottomrule
  \end{tabular}
\end{table}

\FloatBarrier

\FloatBarrier

\section{Acoustic Representation, Decoder, and Quality-Token Ablations}
\label{app:stable-comparisons}

This appendix reports three controlled design ablations motivating the
continuous complex-STFT VAE latent representation, native complex-STFT waveform
decoder, and fixed neutral quality-token conditioning adopted in
\cref{sec:unified-model}. All values are single-run point estimates evaluated
with 20 Euler steps at classifier-free guidance scale 2.5.

\subsection{Continuous VAE Latents versus Mel-Spectrogram Targets}
\label{app:representation}

To motivate modeling continuous 64-channel complex-STFT VAE latents rather than
mel spectrograms, \cref{tab:representation} compares matched early-training
runs on 955 regular MIDI pairs and 996 regular continuous-F0 pairs (including
41 speech pairs) using identical training data, pair identities, optimization
budgets, and exponential moving average (EMA) smoothing. Predicting frozen VAE
latents raises WavLM reference cosine similarity (from 0.8340 to 0.8536 in MIDI
mode and from 0.8342 to 0.8566 in F0 mode), lifts predicted SingMOS in both
modes (3.667 to 3.801 MIDI and 3.713 to 3.818 F0), and substantially lowers
lyric recognition errors across all three languages: English word error rate
drops from 32.73\% to 18.00\% in MIDI mode and from 27.89\% to 16.35\% in F0
mode, Japanese kana character error rate drops from 24.43\% to 17.07\% (MIDI)
and 20.35\% to 17.84\% (F0), and Mandarin syllable error rate drops from
11.30\% to 6.59\% (MIDI) and 9.76\% to 5.81\% (F0). Waveform F0 mean absolute
error (MAE, computed via Praat autocorrelation over 50--1,600~Hz on jointly
voiced frames) drops from 80.20 to 72.65~cents in MIDI mode while rising from
17.39 to 21.83~cents in F0 mode alongside slightly lower CalMOS. Because the
mel-spectrogram baseline pairs a different frame rate and vocoder with the
acoustic target, this comparison evaluates the representation-and-decoder pair
jointly.

\begin{table}[!t]
  \centering
  \caption{Matched early-training comparison between mel-spectrogram and frozen
    complex-STFT VAE latent targets across 955 regular MIDI and 996 regular F0
    pairs (20 Euler steps, CFG~2.5, best values per mode in bold). Acoustic
    metrics report clip means and lyric error rates pool total edits over
    reference units per language.}
  \label{tab:representation}
  \small
  \setlength{\tabcolsep}{2.5pt}
  \begin{tabular*}{\textwidth}{@{\extracolsep{\fill}}llccccccc@{}}
    \toprule
    \textbf{Mode} & \textbf{Acoustic Target} & \textbf{WavLM $\uparrow$}
      & \textbf{SingMOS $\uparrow$} & \textbf{CalMOS $\uparrow$}
      & \begin{tabular}[b]{@{}c@{}}\textbf{F0 MAE}\\\textbf{(c) $\downarrow$}\end{tabular}
      & \begin{tabular}[b]{@{}c@{}}\textbf{En WER}\\\textbf{(\%) $\downarrow$}\end{tabular}
      & \begin{tabular}[b]{@{}c@{}}\textbf{Ja CER}\\\textbf{(\%) $\downarrow$}\end{tabular}
      & \begin{tabular}[b]{@{}c@{}}\textbf{Zh SER}\\\textbf{(\%) $\downarrow$}\end{tabular} \\
    \midrule
    \multirow{2}{*}{MIDI ($955$)}
    & Mel spectrogram & 0.8340 & 3.667 & \best{4.077} & 80.20 & 32.73 & 24.43 & 11.30 \\
    & Frozen VAE latent & \best{0.8536} & \best{3.801} & 4.006 & \best{72.65} & \best{18.00} & \best{17.07} & \best{6.59} \\
    \midrule
    \multirow{2}{*}{F0 ($996$)}
    & Mel spectrogram & 0.8342 & 3.713 & \best{4.136} & \best{17.39} & 27.89 & 20.35 & 9.76 \\
    & Frozen VAE latent & \best{0.8566} & \best{3.818} & 4.056 & 21.83 & \best{16.35} & \best{17.84} & \best{5.81} \\
    \bottomrule
  \end{tabular*}
\end{table}

\subsection{Complex-STFT Decoder versus Source-Filter Decoder}
\label{app:decoder-ablation}

Holding generated acoustic latents, reference recordings, target MIDI scores,
and sampling seeds fixed across 24 external-reference MIDI outputs (eight
unseen references across three scores), \cref{tab:decoder-ablation} compares
our native complex-STFT VAE decoder (which reconstructs waveforms solely from
the 64 acoustic latent channels) against a neural source-filter replacement decoder that also receives cached
predicted F0. Note that the
replacement decoder was trained on posterior samples whereas the generator here
emits posterior means, so the comparison evaluates end-to-end decoder
replacement. The native complex-STFT decoder achieves higher WavLM reference
similarity (0.957531 vs.\ 0.949218), SingMOS (3.969 vs.\ 3.718), and CalMOS
(4.206 vs.\ 3.914).

\begin{table}[!t]
  \centering
  \caption{Waveform decoder comparison on 24 external-reference MIDI outputs
    holding generated acoustic latents, references, scores, and seeds fixed
    (clip means, best values in bold).}
  \label{tab:decoder-ablation}
  \small
  \setlength{\tabcolsep}{6pt}
  \begin{tabular}{@{}lccc@{}}
    \toprule
    \textbf{Waveform Decoder} & \textbf{WavLM $\uparrow$}
      & \textbf{SingMOS $\uparrow$} & \textbf{CalMOS $\uparrow$} \\
    \midrule
    Native complex-STFT decoder & \best{0.957531} & \best{3.969} & \best{4.206} \\
    Source-filter decoder with predicted F0 & 0.949218 & 3.718 & 3.914 \\
    \bottomrule
  \end{tabular}
\end{table}

\subsection{Neutral Quality-Token Conditioning}
\label{app:quality-token}

During pretraining, discrete corpus quality annotations are embedded as a
conditioning token so lower-fidelity archival recordings do not corrupt high-tier
generation. \Cref{tab:ablation-quality} compares conditioning Stage~1 inference
on fixed neutral quality token $q=4$ against matching each reference clip's
annotated source quality label across 1,012 MIDI and 1,053 F0 pairs. Source
matching increases WavLM and ERes2NetV2 similarity slightly by reproducing
channel artifacts of the prompt (0.8492 to 0.8524 WavLM in MIDI) at the cost of
markedly lower predicted singing quality (SingMOS dropping from 4.2905 to
4.2251 in MIDI and from 4.2949 to 4.2377 in F0, and CalMOS dropping by roughly
0.10 points in both modes). Fixing $q=4$ at inference preserves clean vocal
naturalness and is adopted across all \method evaluations.

\begin{table}[!t]
  \centering
  \caption{Fixed neutral quality token ($q=4$) versus source-matched quality
    conditioning at matched Stage~1 training progress ($n=1,012$ MIDI,
    $n=1,053$ F0, best values per mode in bold).}
  \label{tab:ablation-quality}
  \small
  \setlength{\tabcolsep}{4pt}
  \begin{tabular*}{\textwidth}{@{\extracolsep{\fill}}llcccccc@{}}
    \toprule
    \textbf{Mode} & \textbf{Quality Conditioning} & \textbf{WavLM $\uparrow$} & \textbf{ERes2 $\uparrow$} & \textbf{SingMOS $\uparrow$} & \textbf{CalMOS $\uparrow$} & \textbf{RPA50 (\%) $\uparrow$} & \textbf{F0 MAE (c) $\downarrow$} \\
    \midrule
    \multirow{2}{*}{MIDI ($1,012$)}
    & Fixed quality token ($q=4$) & 0.8492 & 0.6728 & \best{4.2905} & \best{4.5748} & 68.60 & 69.33 \\
    & Source-matched quality & \best{0.8524} & \best{0.6822} & 4.2251 & 4.4712 & \best{70.21} & \best{67.34} \\
    \midrule
    \multirow{2}{*}{F0 ($1,053$)}
    & Fixed quality token ($q=4$) & 0.8490 & 0.6638 & \best{4.2949} & \best{4.5089} & \best{63.96} & \best{16.42} \\
    & Source-matched quality & \best{0.8526} & \best{0.6725} & 4.2377 & 4.4190 & 63.88 & 16.61 \\
    \bottomrule
  \end{tabular*}
\end{table}

\FloatBarrier
\section{SingerDINO: Multi-Slot Vocal Embedding Experiments}
\label{app:multivocal}

\subsection{SingerDINO Representation, Entropy Regularizers, and Training}

We study SingerDINO (\cref{sec:multi-embedding}) in standalone verification,
retrieval, downstream synthesis conditioning, and prompt-length invariance
experiments. Slots carry no explicit register or technique labels, and encoder
training uses a proprietary multi-singer vocal corpus. Let $K$ denote the slot
count, $H$ the number of Slot Attention heads, and $\mathcal{T}$ the index set
of valid non-padded acoustic frames (of cardinality $|\mathcal{T}|$). In the
final Slot Attention iteration, let $P_{h,k,t}\in(0,1)$ denote the competitive
assignment probability from frame $t\in\mathcal{T}$ to slot $k\in\{1,\ldots,K\}$
under head $h\in\{1,\ldots,H\}$ (satisfying $\sum_{k=1}^K P_{h,k,t}=1$), with
temporal mean usage
$\bar{P}_{h,k}=|\mathcal{T}|^{-1}\sum_{t\in\mathcal{T}}P_{h,k,t}$. Normalizing
by the maximum Shannon entropy $\log K$ over $K$ outcomes maps both per-frame
assignment entropy and aggregate slot-usage entropy into $[0,1]$:
\[
  \widehat{H}_{\mathrm{frame}}
    =\frac{1}{H|\mathcal{T}|\log K}\sum_{h=1}^H\sum_{t\in\mathcal{T}}
      \left(-\sum_{k=1}^K P_{h,k,t}\log P_{h,k,t}\right),
  \qquad
  \widehat{H}_{\mathrm{usage}}
    =\frac{1}{H\log K}\sum_{h=1}^H
      \left(-\sum_{k=1}^K \bar{P}_{h,k}\log\bar{P}_{h,k}\right).
\]
Minimizing
$\ell_{\mathrm{assign}}=\widehat{H}_{\mathrm{frame}}+\beta(1-\widehat{H}_{\mathrm{usage}})$
with balance weight $\beta=0.1$ encourages selective per-frame slot ownership
($\widehat{H}_{\mathrm{frame}}$ small) while preventing dead slots
($\widehat{H}_{\mathrm{usage}}$ close to $1$). Both $\ell_{\mathrm{div}}$ and
$\ell_{\mathrm{assign}}$ are identically zero when $K=1$.

As formulated in \cref{sec:multi-embedding}, the
encoder takes 80-bin log-Mel filterbank features from 16~kHz audio and extracts
frame features before temporal pooling from CAM++, ERes2NetV2, or large-margin
WeSpeaker ResNet34. Projected frames with sinusoidal positional encodings pass
through a six-layer Transformer ($d_m=512$, $H=8$ attention heads, feed-forward
multiplier 4, dropout 0.1) followed by three iterations of competitive Slot
Attention ($\varepsilon=10^{-8}$) initialized from $K$ learned slot vectors in
$\mathbb R^{K\times 512}$. Output slot dimension is $d=192$, and the DINO
projection head $g_{\boldsymbol{\theta}}$ is a three-layer multilayer perceptron (hidden width
1024, bottleneck dimension 256) with $M=4{,}096$ normalized prototypes.

Global views combine phrases across recordings by the same singer (four views per
singer, 60--90~s per montage), whereas local views sample contiguous phrases
from a single recording (two views per singer, up to 60~s), using 10~ms fades at
phrase joins. Student views apply additive white noise with probability
0.1 (10--30~dB signal-to-noise ratio), time-frequency masking with probability 0.1
(up to 6 frequency bins and up to 0.1~s or 5\% of valid duration), and time
stretching with probability 0.1 (rate 0.9--1.1), without reverberation
augmentation. Teacher views apply the same corruptions with probability 0.05
(20--35~dB signal-to-noise ratio, up to 3 frequency bins and 0.05~s, stretch
rate 0.95--1.05).

Teacher parameters track the student with EMA momentum $m_T=0.996$, and
aligned teacher global sets across all distributed ranks update each singer's
unnormalized EMA anchor buffer $\mathbf{M}_y$ with momentum $\rho=0.5$ before row
normalization (initialized from the batch globals on a singer's first batch with
two alignment passes and committed after optimizer updates). DINO centering and
sharpening use $\tau_T=0.04$, $\tau_S=0.1$, and center momentum 0.9. Both pooled ArcFace ($\mathcal{L}_{\mathrm{cls}}$, weight 0.2) and set ArcFace
($\mathcal{L}_{\mathrm{set\text{-}arc}}$, weight 1.0) classify across all $C$
proprietary training identities with logit scale $\alpha=30$ and final additive
angular margin $m_a=0.2$~rad. For target-class cosine similarity $u\in[-1,1]$
(given by $\mathbf{q}^\top\mathbf{w}_y$ for pooled readout or matched set
similarity $s(\mathbf{Z},\mathbf{W}_y)$ for set readout), logits follow
$\cos(\arccos(u)+m_a)$ when $u>\cos(\pi-m_a)$ and the monotonic linear tail
$u-m_a\sin(\pi-m_a)$ when $u\le\cos(\pi-m_a)$. Set triplet loss
($\mathcal{L}_{\mathrm{set\text{-}tri}}$, weight 1.0) uses margin $m_t=0.15$ and
mines, for each student view anchor, all other same-singer global views and up
to 4 hardest local positives against the hardest view from each of up to 16
hardest negative singers. Global slot diversity ($\mathcal{L}_{\mathrm{div}}$,
weight 1.0) uses Euclidean separation threshold $\delta=0.3$, and global
assignment regularization ($\mathcal{L}_{\mathrm{assign}}$, weight 0.05) uses
$\beta=0.1$.

For WeSpeaker training, optimization uses AdamW with peak learning rate
$10^{-4}$, CNN backbone multiplier 0.1, weight decay 0.01, gradient norm
clipping at 3.0, and a minimum cosine-decay ratio of 0.01. Learning rate warms
up linearly while the pretrained CNN backbone and the final DINO prototype layer
remain frozen. Both the EMA-DINO weight $\lambda_D(n)$ and the ArcFace angular
margin $m_a(n)$ ramp linearly to their final values during warmup. Runs for
$K\in\{2,4,16\}$ use 0~dB random gain perturbation, whereas the $K=8$ run
applies random gain of $\pm 6$~dB on student views and $\pm 3$~dB on teacher
views (shared with \cref{tab:multivocal-verification}).

\subsection{Verification and Retrieval}

Full and partial recordings are evaluated against a shared multi-singer gallery
combining seen proprietary training singers, 200 unseen proprietary singers (400
enrollment recordings), 146 LibriSpeech speakers (221 enrollment recordings),
76 OpenSinger singers, and 20 M4Singer singers (192 combined external singing
enrollment recordings). The benchmark evaluates 2{,}000 queries from unseen
proprietary singers, held-out recording queries from seen proprietary singers,
173 external speech queries, and 899 external singing queries. For proprietary
singers, two songs are enrolled per singer and disjoint songs serve as queries.
Each partial singing view retains a fixed subset of two to five phrases, and a
candidate identity's score averages similarities across its enrolled
recordings. Equal error rate (EER) evaluates pairwise query-identity verification
trials, and Recall@1 (R@1) ranks gallery identities. Within each row group,
pooled ($\mathbf{q}$) and set ($\mathbf{Z}$) readouts evaluate the identical
trained checkpoint, whereas pretrained baselines evaluate off-the-shelf
single-vector speaker encoders before SingerDINO training.

\begin{table}[!t]
  \centering
  \small
  \caption{Unseen-singer verification and retrieval by query and enrollment
    duration. Each cell gives EER (\%, $\downarrow$) / R@1 (\%, $\uparrow$),
    with best values per column in bold.
    The pooled and set rows within a backbone use the same trained encoder.}
  \label{tab:multivocal-verification}
  \begin{tabular}{@{}llrrrr@{}}
    \toprule
    & & \multicolumn{4}{c}{\textbf{Query / enrollment}} \\
    \cmidrule(lr){3-6}
    \textbf{Backbone} & \textbf{Readout} & \textbf{Full / full}
      & \textbf{Full / partial} & \textbf{Partial / full}
      & \textbf{Partial / partial} \\
    \midrule
    \multirow{3}{*}{CAM++~\citep{wang2023campplus}} & Pretrained & 9.42 / 39.30 & 10.15 / 30.55 & 10.65 / 31.40 & 11.58 / 24.05 \\
     & Pooled & 3.75 / 66.10 & 3.85 / 55.75 & 4.18 / 58.40 & 4.20 / 50.90 \\
     & Set & 3.32 / 66.85 & 3.60 / 58.75 & 3.95 / 60.65 & 3.68 / 53.15 \\
    \addlinespace
    \multirow{3}{*}{ERes2NetV2~\citep{chen2024eres2netv2}} & Pretrained & 9.05 / 42.70 & 10.37 / 33.60 & 10.15 / 35.20 & 11.33 / 26.40 \\
     & Pooled & 2.70 / 68.50 & 3.15 / 60.60 & 3.40 / 61.00 & 3.90 / 53.75 \\
     & Set & 2.60 / 69.30 & 2.89 / 62.45 & 3.30 / 62.70 & 3.60 / 56.15 \\
    \addlinespace
    \multirow{3}{*}{WeSpeaker~\citep{wang2022wespeaker}} & Pretrained & 8.00 / 58.05 & 8.76 / 44.45 & 9.91 / 47.60 & 10.85 / 35.70 \\
     & Pooled & \best{2.40} / 72.45 & 3.00 / 65.80 & 3.30 / 65.05 & 3.80 / 58.20 \\
     & Set & \best{2.40} / \best{73.65} & \best{2.85} / \best{66.80} & \best{3.10} / \best{66.25} & \best{3.50} / \best{59.35} \\
    \bottomrule
  \end{tabular}
\end{table}

With partial queries and enrollment at $K=8$, WeSpeaker's set readout lowers
EER from 3.80\% to 3.50\% and raises R@1 from 58.20\% to 59.35\% relative to
pooling (\cref{tab:multivocal-verification}). \Cref{tab:multivocal-slots}
compares slot counts $K\in\{2,4,8,16\}$ for the trained WeSpeaker encoder on
both unseen and seen proprietary singers against the shared evaluation
gallery.

\begin{table}[!t]
  \centering
  \small
  \caption{WeSpeaker verification and retrieval across slot counts
    $K\in\{2,4,8,16\}$ on the shared proprietary evaluation gallery. Each cell gives
    EER (\%, $\downarrow$) / R@1 (\%, $\uparrow$), with best values per panel
    and column in bold. Within each slot count,
    pooled ($\mathbf{q}$) and set ($\mathbf{Z}$) readouts evaluate the same checkpoint. The $K=8$
    run uses gain perturbation ($\pm 6$~dB student, $\pm 3$~dB teacher) and an
    earlier snapshot, whereas $K\in\{2,4,16\}$ use 0~dB gain perturbation.}
  \label{tab:multivocal-slots}
  \begin{tabular}{@{}llrrrr@{}}
    \toprule
    & & \multicolumn{4}{c}{\textbf{Query / enrollment}} \\
    \cmidrule(lr){3-6}
    \textbf{Model} & \textbf{Readout} & \textbf{Full / full}
      & \textbf{Full / partial} & \textbf{Partial / full}
      & \textbf{Partial / partial} \\
    \midrule
    \multicolumn{6}{@{}l}{\textbf{Unseen proprietary singers (200 identities, 2{,}000 queries)}} \\
    WeSpeaker~\citep{wang2022wespeaker} & Pretrained & 8.00 / 58.05 & 8.76 / 44.45 & 9.91 / 47.60 & 10.85 / 35.70 \\
    \addlinespace
    \multirow{2}{*}{$K=2$} & Pooled & 2.70 / 71.10 & 3.20 / 64.35 & 3.58 / 64.35 & 3.89 / 55.55 \\
     & Set & 2.53 / 73.85 & 2.95 / 67.55 & 3.25 / 67.05 & 3.60 / 59.55 \\
    \addlinespace
    \multirow{2}{*}{$K=4$} & Pooled & 2.55 / 72.95 & 2.90 / 65.70 & 3.15 / 65.60 & 3.50 / 58.25 \\
     & Set & 2.45 / \best{74.15} & \best{2.75} / \best{67.60} & \best{2.85} / \best{67.85} & \best{3.25} / \best{60.30} \\
    \addlinespace
    \multirow{2}{*}{$K=8$} & Pooled & \best{2.40} / 72.45 & 3.00 / 65.80 & 3.30 / 65.05 & 3.80 / 58.20 \\
     & Set & \best{2.40} / 73.65 & 2.85 / 66.80 & 3.10 / 66.25 & 3.50 / 59.35 \\
    \addlinespace
    \multirow{2}{*}{$K=16$} & Pooled & 2.64 / 72.80 & 3.10 / 66.90 & 3.10 / 64.40 & 3.60 / 57.90 \\
     & Set & 2.50 / 73.10 & 3.01 / 67.15 & 3.06 / 64.75 & 3.60 / 58.25 \\
    \midrule
    \multicolumn{6}{@{}l}{\textbf{Seen proprietary singers (held-out recordings)}} \\
    WeSpeaker & Pretrained & 7.63 / 57.81 & 8.41 / 45.97 & 9.05 / 46.97 & 10.06 / 36.50 \\
    \addlinespace
    \multirow{2}{*}{$K=2$} & Pooled & 1.84 / 78.88 & 2.20 / 73.81 & 2.57 / 72.07 & 2.98 / 66.37 \\
     & Set & 1.74 / 80.26 & 2.07 / 75.55 & 2.39 / 73.92 & 2.75 / 68.54 \\
    \addlinespace
    \multirow{2}{*}{$K=4$} & Pooled & 1.73 / 80.17 & 1.98 / 75.48 & 2.31 / 73.74 & 2.62 / 68.35 \\
     & Set & 1.66 / 80.67 & 1.88 / 76.30 & \best{2.18} / 74.74 & \best{2.46} / 69.48 \\
    \addlinespace
    \multirow{2}{*}{$K=8$} & Pooled & 2.04 / 78.62 & 2.40 / 73.62 & 2.76 / 71.74 & 3.17 / 66.07 \\
     & Set & 1.96 / 79.02 & 2.27 / 74.17 & 2.62 / 72.46 & 3.00 / 66.81 \\
    \addlinespace
    \multirow{2}{*}{$K=16$} & Pooled & \best{1.57} / \best{81.45} & 1.86 / 76.72 & 2.22 / 75.09 & 2.53 / 69.77 \\
     & Set & \best{1.57} / 81.43 & \best{1.82} / \best{76.74} & \best{2.18} / \best{75.17} & 2.48 / \best{69.84} \\
    \bottomrule
  \end{tabular}
\end{table}

Set matching equals or improves upon pooled scoring from the same checkpoint
across all tested slot counts and duration pairs in \cref{tab:multivocal-slots}.
On unseen singers, $K=4$ achieves the best set-readout R@1 in all four duration
settings (74.15\% on full recordings and 60.30\% on partial queries and
enrollment) and the lowest EER on mixed and partial conditions (2.75\% on full
queries with partial enrollment, 2.85\% on partial queries with full enrollment,
and 3.25\% on partial pairs). Comparing $K=2$, $K=4$, and $K=16$ under the same
0~dB gain configuration shows that increasing slots to $K=16$ improves seen-singer
retrieval to 81.43\% R@1 on full recordings and 69.84\% on partial pairs,
whereas unseen-singer R@1 drops below $K=4$ in every condition (down to 58.25\% on
partial pairs) and the gap between set matching and pooling narrows to 0.35
percentage points on unseen partial pairs (versus 2.05 points at $K=4$ and 4.00
points at $K=2$). Because $K=8$ was evaluated at an earlier checkpoint with gain
perturbation active, its slightly higher seen-singer EER (1.96\% versus 1.66\%
at $K=4$) cannot be isolated from training duration and gain augmentation. Across
all four $K$ values, external speech (173 queries) stays near ceiling at
0.00\%--0.06\% set EER and 95.95\%--100.00\% R@1, and external singing (899
queries) reaches 0.11\%--0.14\% set EER and 96.00\%--98.22\% R@1. These metrics
measure identity scoring on recorded audio and do not establish synthesized
voice quality.

\FloatBarrier
\subsection{Score-Conditioned Singing Synthesis Ablations}

To isolate how multi-slot vocal embeddings interact with in-context acoustic
reference latents during generation, we trained controlled 200M-parameter
frozen-VAE singing DiT models (16 Transformer blocks, hidden width 768, 12
attention heads, 20 Euler steps at CFG~2.5 under matched optimization budgets)
conditioned on the frozen $K=8$ WeSpeaker SingerDINO encoder. As in \method,
singer slot tokens carry no temporal rotary position and receive neither flow
noise nor reconstruction loss. In \cref{tab:multivocal-acoustic}, all variants
retain the acoustic reference prefix and both reference and target scores while
varying the auxiliary singer representation. In \cref{tab:multivocal-conditions},
we further ablate removing the acoustic prefix (embedding-only conditioning) or
conditioning on external unseen singers (5~s and 20~s excerpts drawn from the
same fixed 20~s scoring reference, where ground-truth target similarity is not
applicable because the target song was recorded by a different singer). We
report reference (Ref.) and ground-truth target (GT) cosine similarities from a
singing-fine-tuned ERes2NetV2 scorer alongside WavLM reference cosine and MIDI
RPA50. The 3~s setting truncates input prompts to their first 3~s while scoring
against the full original reference.

\begin{table}[!t]
  \centering
  \small
  \caption{Singer embeddings added to acoustic reference context under matched
    training budgets (best values per column in bold). Ref. and GT are cosine
    similarities to the original reference and target recording from the
    singing-fine-tuned scorer. Regular and strict cross-register sets contain
    955 and 57 cases, respectively. The trained singer set uses the WeSpeaker
    backbone.}
  \label{tab:multivocal-acoustic}
  \begin{tabular}{@{}llrrrr@{}}
    \toprule
    & & \multicolumn{2}{c}{\textbf{Regular}} &
      \multicolumn{2}{c}{\textbf{Cross-register}} \\
    \cmidrule(lr){3-4} \cmidrule(lr){5-6}
    \textbf{Singer condition} & \textbf{Input}
      & \textbf{Ref.} $\uparrow$ & \textbf{GT} $\uparrow$
      & \textbf{Ref.} $\uparrow$ & \textbf{GT} $\uparrow$ \\
    \midrule
    No singer embedding & Full & 0.702 & 0.736 & 0.221 & 0.468 \\
     & 3 s & 0.672 & 0.716 & 0.194 & 0.450 \\
    \addlinespace
    CAM++~\citep{wang2023campplus} & Full & \best{0.704} & 0.739 & 0.224 & 0.472 \\
     & 3 s & 0.676 & 0.719 & 0.199 & 0.459 \\
    \addlinespace
    ERes2NetV2~\citep{chen2024eres2netv2} & Full & 0.703 & 0.738 & \best{0.230} & 0.474 \\
     & 3 s & 0.674 & 0.718 & 0.203 & 0.460 \\
    \addlinespace
    WeSpeaker~\citep{wang2022wespeaker}, pretrained vector & Full & 0.703 & 0.739 & 0.227 & 0.476 \\
     & 3 s & 0.673 & 0.718 & 0.200 & 0.459 \\
    \addlinespace
    Trained singer set & Full & 0.703 & \best{0.741} & 0.220 & \best{0.489} \\
     & 3 s & 0.675 & 0.721 & 0.197 & 0.470 \\
    \bottomrule
  \end{tabular}
\end{table}

\begin{table}[!t]
  \centering
  \small
  \setlength{\tabcolsep}{4.5pt}
  \caption{Separate SVS comparisons with and without acoustic reference
    context under matched training budgets (best values per panel and column in
    bold). The first panel has 1{,}012 regular and cross-register cases
    combined, and the external reference panel has 955 cases. Ref. and GT are
    fine-tuned scorer cosine similarities. WavLM Ref. is cosine similarity to
    the scoring reference. RPA is MIDI raw pitch accuracy within 50 cents.}
  \label{tab:multivocal-conditions}
  \begin{tabular}{@{}llrrrr@{}}
    \toprule
    \textbf{Reference condition} & \textbf{Input}
      & \textbf{Ref.} $\uparrow$ & \textbf{GT} $\uparrow$
      & \textbf{WavLM Ref.} $\uparrow$ & \textbf{RPA (\%)} $\uparrow$ \\
    \midrule
    \multicolumn{6}{@{}l}{\textbf{Reference and target score and lyrics}} \\
    Acoustic context & Full & \best{0.675} & \best{0.721} & \best{0.851} & 69.89 \\
     & 3 s & 0.645 & 0.701 & 0.844 & 70.26 \\
    \addlinespace
    WeSpeaker vector~\citep{wang2022wespeaker} only & Full & 0.538 & 0.628 & 0.821 & \best{70.74} \\
     & 3 s & 0.516 & 0.611 & 0.815 & 70.57 \\
    \addlinespace
    Trained singer set only & Full & 0.553 & 0.650 & 0.823 & 70.51 \\
     & 3 s & 0.537 & 0.637 & 0.820 & 70.41 \\
    \midrule
    \multicolumn{6}{@{}l}{\textbf{Target score and lyrics with external reference audio}} \\
    Acoustic context & 20 s & \best{0.440} & \na & \best{0.789} & 63.84 \\
     & 5 s & 0.325 & \na & 0.760 & 67.14 \\
    \addlinespace
    Acoustic context + trained singer set & 20 s & 0.424 & \na & 0.780 & 64.78 \\
     & 5 s & 0.308 & \na & 0.751 & \best{67.50} \\
    \bottomrule
  \end{tabular}
\end{table}

When paired with the acoustic reference prefix (\cref{tab:multivocal-acoustic}),
adding SingerDINO slots yields the highest target-recording similarity on both
regular clips (0.741 vs.\ 0.736 without singer embeddings) and strict
cross-register transfers (0.489 vs.\ 0.468 on full prompts and 0.470 vs.\ 0.450
on 3~s prompts, ahead of single-vector CAM++, ERes2NetV2, and pretrained
WeSpeaker embeddings). Without an acoustic reference prefix
(\cref{tab:multivocal-conditions}, top panel), SingerDINO slots improve over the
single-vector WeSpeaker baseline across both prompt durations (0.650 vs.\ 0.628
GT similarity on full prompts and 0.637 vs.\ 0.611 at 3~s), while remaining
below full acoustic-prefix conditioning (0.721), confirming that global slots
and frame-level prefixes capture complementary vocal structure. On external
references without reference-score transcripts (\cref{tab:multivocal-conditions},
bottom panel), adding $K=8$ slots raises MIDI RPA50 at both durations (63.84\%
to 64.78\% at 20~s and 67.14\% to 67.50\% at 5~s) while slightly lowering
surface prompt cosine (0.440 to 0.424). All SVS rows are single-run point
estimates, and single-vector versus trained-set conditions reflect both encoder
training and slot representation.

\subsection{Prompt-Length Invariance of \texorpdfstring{$K=4$}{K=4} SingerDINO Conditioning}
\label{app:multivocal-loop}

Because SingerDINO ($K=4$) embeddings are extracted during training with a
120~s crop cap, \cref{tab:multivocal-loop} tests whether looping native short
evaluation references (137 prompts spanning 3.58--11.65~s, median 7.72~s, mean
7.86~s) to 120~s before slot extraction alters cloning fidelity across 6,664
reannotated SoulX-Singer-Eval pairs (Stage~1 pretrained, rescaled
guidance~\citep{lin2024common} at $g=3.0, r=0.75$).
Looping shifts WavLM similarity by less than 0.0012 overall (and $+0.0010$ on
the 1,667-pair subset sharing exact VAE prompt hashes: 776 MIDI and 891 F0),
while ASR and FFE remain virtually unchanged or slightly worse (F0 En WER
4.83\% to 5.10\%).

\begin{table}[!t]
  \centering
  \caption{Short native $K=4$ SingerDINO prompt (3.58--11.65~s) vs.\ 120~s looped prompt across 6,664 reannotated SoulX-Singer-Eval pairs (1,667 pairs share exact VAE prompt hashes).}
  \label{tab:multivocal-loop}
  \small
  \setlength{\tabcolsep}{4pt}
  \begin{tabular*}{\textwidth}{@{\extracolsep{\fill}}llccccc@{}}
    \toprule
    \textbf{Mode} & \textbf{Reference $K=4$} & \textbf{WavLM $\uparrow$} & \textbf{Hash-Matched WavLM $\uparrow$} & \textbf{Zh CER (\%) $\downarrow$} & \textbf{En WER (\%) $\downarrow$} & \textbf{FFE (\%) $\downarrow$} \\
    \midrule
    \multirow{2}{*}{MIDI ($3,098$)}
    & Short prompt & 0.9126 & 0.9152 & \best{6.43} & 3.46 & 6.38 \\
    & Looped 120~s prompt & \best{0.9133} & \best{0.9162} & 6.45 & \best{3.44} & \best{6.31} \\
    \midrule
    \multirow{2}{*}{F0 ($3,566$)}
    & Short prompt & 0.8961 & 0.8951 & 6.63 & \best{4.83} & \best{3.02} \\
    & Looped 120~s prompt & \best{0.8972} & \best{0.8961} & \best{6.61} & 5.10 & \best{3.02} \\
    \bottomrule
  \end{tabular*}
\end{table}

\FloatBarrier
\section{Joint Latent Fine-Tuning (JLFT) Details and Validation Ablations}
\label{app:genfirst}

This appendix specifies the per-frame objective scaling, multi-scale spectral
supervision, and distributed frame reduction of Stage~2 JLFT (\cref{sec:latent}),
followed by the frozen-VAE curated SFT comparison, validation checkpoint ranking,
Phase~1 and Phase~2 ($\gamma=0.3$ vs.\ $\gamma=0.03$) trajectories, and the
92-song independent-noise two-pass control.

\subsection{Per-Frame Objective, Spectral Losses, and Distributed Reduction}
\label{app:genfirst-prod}

Stage~2 JLFT initializes from the converged Stage~1 DiT exponential moving
average (EMA) weights ($1{,}060{,}256{,}897$ trainable parameters), the paired
Stage~0 complex-STFT VAE EMA ($23{,}662{,}146$ parameters: $6{,}818{,}816$
encoder and $16{,}843{,}330$ decoder parameters), and its five-scale
complex-STFT discriminator on the curated proprietary post-training mixture
(\cref{app:data}), matching the initialization and post-training dataset of the
frozen-VAE curated SFT baseline. For target waveform $\mathbf{x}$ and valid target frame index
$f\in\mathcal{T}_{\mathrm{tgt}}$, let $\mu_{\boldsymbol{\phi},c}(f)$ and
$\sigma_{\boldsymbol{\phi},c}(f)=\operatorname{softplus}(s_{\boldsymbol{\phi},c}(f))+10^{-4}$
denote the scalar posterior mean and standard deviation of acoustic channel
$c\in\{1,\ldots,64\}$ emitted by encoder $E_{\boldsymbol{\phi}}$. Under the
straight-through latent
$\tilde{\mathbf{z}}_\gamma=\gamma\mathbf{z}+(1-\gamma)\operatorname{sg}(\mathbf{z})$
(\cref{eq:jlft-st}) with $\mathbf{z}=\boldsymbol{\mu}_{\boldsymbol{\phi}}(\mathbf{x})+\boldsymbol{\sigma}_{\boldsymbol{\phi}}(\mathbf{x})\odot\boldsymbol{\eta}$
and $\boldsymbol{\eta}\sim\mathcal{N}(\mathbf{0},\mathbf{I})$, each valid target
frame $f\in\mathcal{T}_{\mathrm{tgt}}$ contributes prior objective
\begin{equation}
  \ell_{\mathrm{prior}}(f) =
  \frac{\ell_z(f)+\rho\,\ell_{F_0}(f)-\gamma\,\bar{h}_{\boldsymbol{\phi}}(f)}{1+\rho}
  +\beta_{\mathrm{KL}}\,\bar{d}_{\mathrm{KL}}(f),
  \qquad
  \rho=\begin{cases}
    0.5, & \text{MIDI score conditioning},\\
    0, & \text{continuous-F0 conditioning},
  \end{cases}
  \label{eq:audio-genfirst}
\end{equation}
where $\ell_z(f)$ and $\ell_{F_0}(f)$ are the 64-channel mean squared velocity
errors defined in \cref{sec:latent}, and the per-channel Gaussian differential
entropy and isotropic Kullback-Leibler terms are
\[
  \bar{h}_{\boldsymbol{\phi}}(f)
    =\frac{1}{128}\sum_{c=1}^{64}\log\bigl(2\pi e\,\sigma_{\boldsymbol{\phi},c}^2(f)\bigr),
  \qquad
  \bar{d}_{\mathrm{KL}}(f)
    =\frac{1}{128}\sum_{c=1}^{64}
      \Bigl(\mu_{\boldsymbol{\phi},c}^2(f)+\sigma_{\boldsymbol{\phi},c}^2(f)-1-\log\sigma_{\boldsymbol{\phi},c}^2(f)\Bigr).
\]
Here $\beta_{\mathrm{KL}}=4.096\times 10^{-3}$ corresponds to $10^{-6}$ per
scalar over a 64-frame by 64-channel reference window, with $\gamma=0.3$ in
Phase~1 and $\gamma=0.03$ in the Phase~2 refinement ablation. Dividing
$\ell_z(f)+\rho\,\ell_{F_0}(f)-\gamma\,\bar{h}_{\boldsymbol{\phi}}(f)$ by
$1+\rho$ gives equal explicit scalar weight $\frac{\gamma}{1+\rho}$ to the
acoustic flow-matching and negative posterior entropy gradient terms in
$\nabla_{\boldsymbol{\phi}}\ell_{\mathrm{prior}}(f)$ across both MIDI and
continuous-F0 modes, while keeping the instantaneous direct DiT gradient
$\nabla_{\boldsymbol{\theta}}\ell_{\mathrm{prior}}(f)$ unscaled by $\gamma$ at
fixed $(\boldsymbol{\theta},\boldsymbol{\phi})$ (\cref{prop:jlft}). Across $W$
distributed workers with rank-local valid target frame count $N_{\mathrm{local},w}$
and global total $N_{\mathrm{global}}=\sum_{w=1}^W N_{\mathrm{local},w}$, each
rank multiplies its local frame mean by
$W\,N_{\mathrm{local},w}/N_{\mathrm{global}}$ before all-reduce averaging so
every valid target frame in the global batch carries identical weight
$1/N_{\mathrm{global}}$.

On generator steps, decoder $D_{\boldsymbol{\psi}}$ reconstructs aligned
65,536-sample (1.49~s) waveform crops from the shared reparameterized latent
$\mathbf{z}$ while retaining surrounding latent frames to preserve exact
convolutional receptive-field context. Waveform losses combine a seven-scale
perceptually A-weighted multi-resolution STFT loss over FFT window sizes
$N_{\mathrm{FFT}}\in\{2048,1024,512,256,128,64,32\}$ at hop $N_{\mathrm{FFT}}/4$
($\lambda_{\mathrm{STFT}}=5.0$), a five-scale complex-STFT least-squares GAN
loss over $N_{\mathrm{FFT}}\in\{2048,1024,512,256,128\}$
($\lambda_{\mathrm{adv}}=0.5$), and normalized $L_1$ discriminator feature
matching ($\lambda_{\mathrm{fm}}=0.2$), with no raw time-domain $L_1$ penalty.
Discriminator steps update the five-scale critic on detached waveform crops, and
joint EMA smoothing (decay $0.999$) updates both $\boldsymbol{\theta}$ and
$(\boldsymbol{\phi},\boldsymbol{\psi})$ after each generator step.

\subsection{Validation Selection, Phase~1/2 Trajectories, and Two-Pass Noise Control}
\label{app:genfirst-ablations}

\Cref{tab:curriculum} compares Stage~1 pretraining against the ablated
frozen-VAE curated SFT branch (trained on the identical curated post-training
mixture as JLFT while holding the Stage~0 VAE fixed) on a 199-clip curated human
singing evaluation slice (Panel~A), and reports the JLFT validation composite
score across the five primary Phase~1 ($\gamma=0.3$) and Phase~2 ($\gamma=0.03$)
candidate snapshots at CFG scales 2.5 and 3.0 (Panel~B). Even on this studio
singing evaluation slice, tuning only the DiT over the frozen VAE lowers Mel MAE
(1.0852 to 1.0630 MIDI and 0.9331 to 0.9044 F0) at the expense of higher
waveform F0 error (55.90 to 56.25~cents MIDI and 7.87 to 8.61~cents F0),
consistent with the broader pitch, lyric, and instrumental degradation relative
to co-adapted JLFT on the six-route benchmark (\cref{sec:analysis-jlft}). Across JLFT snapshots, the validation-selected Phase~1
checkpoint (\method) ranks first at both guidance scales (71.08 at CFG~3.0 and
65.74 at CFG~2.5).

\begin{table}[!t]
  \centering
  \caption{Frozen-VAE curated SFT human-subset dynamics ($n=199$ per route,
    Panel~A) and JLFT validation composite ranking across Phase~1 ($\gamma=0.3$)
    and Phase~2 ($\gamma=0.03$) snapshots at CFG~3.0 and CFG~2.5 (Panel~B, best
    values per panel and mode in bold).}
  \label{tab:curriculum}
  \small
  \setlength{\tabcolsep}{4pt}
  \begin{tabular*}{\textwidth}{@{\extracolsep{\fill}}llccccc@{}}
    \toprule
    \multicolumn{7}{c}{\textbf{Panel A: Curated Human Singing Subset ($n=199$ per route)}} \\
    \midrule
    \textbf{Route} & \textbf{Stage / Variant} & \textbf{RPA50 (\%) $\uparrow$} & \textbf{Wave F0 (c) $\downarrow$} & \textbf{Mel MAE $\downarrow$} & \textbf{WavLM $\uparrow$} & \textbf{ERes2 $\uparrow$} \\
    \midrule
    \multirow{2}{*}{Human MIDI}
    & Stage~1 Pretrained & 68.33 & \best{55.90} & 1.0852 & \best{0.8732} & \best{0.7023} \\
    & Frozen-VAE Curated SFT & \best{68.58} & 56.25 & \best{1.0630} & \best{0.8732} & 0.7007 \\
    \midrule
    \multirow{2}{*}{Human F0}
    & Stage~1 Pretrained & 62.86 & \best{7.87} & 0.9331 & \best{0.8700} & \best{0.6809} \\
    & Frozen-VAE Curated SFT & \best{62.90} & 8.61 & \best{0.9044} & 0.8698 & 0.6807 \\
    \bottomrule
  \end{tabular*}

  \medskip
  \begin{tabular*}{\textwidth}{@{\extracolsep{\fill}}llccc@{}}
    \toprule
    \multicolumn{5}{c}{\textbf{Panel B: JLFT Validation Composite Score across Candidate Snapshots}} \\
    \midrule
    \textbf{Rank} & \textbf{Phase / Snapshot} & \textbf{CFG 3.0 $\uparrow$} & \textbf{CFG 2.5 $\uparrow$} & \textbf{Mean $\uparrow$} \\
    \midrule
    \#1 & Phase~1 ($\gamma=0.3$): Selected (\method) & \best{71.08} & \best{65.74} & \best{68.41} \\
    \#2 & Phase~1 ($\gamma=0.3$): Extended & 64.73 & 59.88 & 62.31 \\
    \#3 & Phase~2 ($\gamma=0.03$): Early & 57.30 & 54.13 & 55.72 \\
    \#4 & Phase~2 ($\gamma=0.03$): Mid & 56.92 & 54.06 & 55.49 \\
    \#5 & Phase~2 ($\gamma=0.03$): Late & 52.56 & 51.49 & 52.03 \\
    \bottomrule
  \end{tabular*}
\end{table}

\Cref{tab:genfirst-stage3-ablation} evaluates the same five JLFT snapshots
against the Stage~1 initialization parent on the 2,860-item unified suite under
matched CFG~3.0 decoding (matching the Stage~3 teacher guidance scale). Relative
to the Stage~1 parent, validation-selected Phase~1 JLFT (\method) simultaneously
improves vocal MIDI RPA50 (69.48\% to 69.83\%), waveform F0 error (66.62 to
63.93~cents), ERes2NetV2 similarity (0.7039 to 0.7044), English WER (8.75\% to
8.10\% MIDI and 10.50\% to 8.29\% F0), and instrumental MIDI RPA50 (89.49\% to
89.91\%). Continuing Phase~1 lowers MIDI waveform F0 error to 62.86~cents and
Japanese MIDI kana error to 17.19\% while softening ERes2NetV2 similarity to
0.6985. Decaying $\gamma$ tenfold to $0.03$ in Phase~2 reduces instrumental Mel
MAE from 0.9163 to 0.8863, yet consistently degrades vocal MIDI RPA50 (down to
69.19\%), WavLM similarity (0.8603), and ERes2NetV2 similarity (0.6982),
confirming $\gamma=0.3$ as the superior cross-domain operating point.

\begin{table}[!t]
  \centering
  \caption{Unified 2,860-item evaluation (CFG~3.0, 20 Euler steps) across the
    Stage~1 parent, JLFT Phase~1 ($\gamma=0.3$), and JLFT Phase~2 ($\gamma=0.03$,
    branched from Selected) on regular vocal MIDI ($n=955$), vocal F0 ($n=996$),
    and instrumental MIDI ($n=361$). Lyric error rates use corpus-micro
    aggregation and other columns report clip means.}
  \label{tab:genfirst-stage3-ablation}
  \small
  \setlength{\tabcolsep}{3.5pt}
  \resizebox{\textwidth}{!}{%
  \begin{tabular}{@{}lccccccccc@{}}
    \toprule
    & \multicolumn{6}{c}{\textbf{Vocal MIDI Regular ($n=955$)}} & \textbf{Vocal F0 ($n=996$)} & \multicolumn{2}{c}{\textbf{Inst.\ MIDI ($n=361$)}} \\
    \cmidrule(lr){2-7} \cmidrule(lr){8-8} \cmidrule(lr){9-10}
    \textbf{Phase / Snapshot} & \textbf{RPA50 $\uparrow$} & \textbf{Wave F0 $\downarrow$} & \textbf{Mel $\downarrow$} & \textbf{WavLM $\uparrow$} & \textbf{ERes2 $\uparrow$} & \textbf{Zh / En / Ja ER $\downarrow$} & \textbf{En / Ja ER $\downarrow$} & \textbf{RPA50 $\uparrow$} & \textbf{Mel $\downarrow$} \\
    \midrule
    Stage~1 Parent & 69.48 & 66.62 & \best{1.2514} & \best{0.8629} & 0.7039 & 3.79 / 8.75 / 20.55 & 10.50 / \best{15.38} & 89.49 & 0.9066 \\
    \midrule
    \textbf{Phase~1 ($\gamma=0.3$): Selected (\method)} & \best{69.83} & 63.93 & 1.2550 & 0.8622 & \best{0.7044} & 3.88 / 8.10 / 21.71 & \best{8.29} / 19.99 & 89.91 & 0.9163 \\
    Phase~1 ($\gamma=0.3$): Extended & 69.77 & \best{62.86} & 1.2626 & 0.8612 & 0.6985 & 3.98 / 8.21 / 17.19 & 9.03 / 16.42 & \best{89.96} & 0.9236 \\
    \midrule
    Phase~2 ($\gamma=0.03$): Early & 69.43 & 63.94 & 1.2594 & 0.8611 & 0.7012 & 3.92 / 8.07 / 18.72 & 8.66 / 21.49 & 89.50 & 0.8937 \\
    Phase~2 ($\gamma=0.03$): Mid & 69.20 & 64.46 & 1.2600 & 0.8608 & 0.6986 & \best{3.75} / \best{7.91} / \best{15.32} & 10.56 / 18.99 & 89.48 & 0.8950 \\
    Phase~2 ($\gamma=0.03$): Late & 69.19 & 64.82 & 1.2616 & 0.8603 & 0.6982 & 3.98 / 9.67 / 16.72 & 9.34 / 16.16 & 89.45 & \best{0.8863} \\
    \bottomrule
  \end{tabular}}
\end{table}

Finally, \cref{tab:genfirst-zs92-solvers} isolates why two-pass performance
transfer in \cref{sec:dual-mode} reuses Pass~1's initial Gaussian noise tensor
during Pass~2. When Pass~2 instead draws an independent Gaussian noise sample to
render Pass~1's predicted $\hat{\mathbf{f}}_0$ on the 92-song bilingual
benchmark, note-center error rises by roughly 5~cents (25.35 to 30.55~cents on
\method at CFG~2.5 and 25.68 to 30.49~cents at CFG~3.0) while ERes2NetV2
similarity and bilingual ASR accuracy drop across both Stage~1 and JLFT
checkpoints.

\begin{table}[!t]
  \centering
  \caption{Paired 92-song bilingual SVS comparison between single-pass MIDI
    synthesis and two-pass self-F0 rendering with independent Pass-2 Gaussian
    noise (20 Euler steps, best values in bold).}
  \label{tab:genfirst-zs92-solvers}
  \small
  \setlength{\tabcolsep}{2pt}
  \begin{tabular*}{\textwidth}{@{\extracolsep{\fill}}llcccccc@{}}
    \toprule
    \textbf{Decoding Pipeline} & \textbf{Model / Guidance} & \textbf{WavLM $\uparrow$} & \textbf{ERes2 $\uparrow$} & \begin{tabular}[b]{@{}c@{}}\textbf{RPA50}\\\textbf{(\%) $\uparrow$}\end{tabular} & \begin{tabular}[b]{@{}c@{}}\textbf{Note MAE}\\\textbf{(c) $\downarrow$}\end{tabular} & \begin{tabular}[b]{@{}c@{}}\textbf{Zh SER}\\\textbf{(\%) $\downarrow$}\end{tabular} & \begin{tabular}[b]{@{}c@{}}\textbf{En WER}\\\textbf{(\%) $\downarrow$}\end{tabular} \\
    \midrule
    \multirow{3}{*}{Single-pass MIDI}
    & Pretrained (CFG 2.5) & 0.9332 & 0.8079 & 65.88 & 26.26 & 1.68 & 5.98 \\
    & \textbf{\method} (CFG 2.5) & 0.9332 & \best{0.8118} & 65.93 & \best{25.35} & 1.74 & 5.51 \\
    & \textbf{\method} (CFG 3.0) & \best{0.9334} & 0.8114 & \best{66.10} & 25.68 & \best{1.43} & \best{5.06} \\
    \midrule
    \multirow{3}{*}{\begin{tabular}[c]{@{}l@{}}Self-F0 two-pass\\ (indep.\ Pass-2 noise)\end{tabular}}
    & Pretrained (CFG 2.5) & 0.9324 & 0.7913 & 65.61 & 30.58 & 2.23 & 6.65 \\
    & \method (CFG 2.5) & 0.9315 & 0.7941 & 65.70 & 30.55 & 2.29 & 6.93 \\
    & \method (CFG 3.0) & 0.9312 & 0.7912 & 65.84 & 30.49 & 1.89 & 6.39 \\
    \bottomrule
  \end{tabular*}
\end{table}

\FloatBarrier

\FloatBarrier
\section{Few-Step Distillation Experiments}
\label{app:distillation}

All Stage~3 distillation runs compress the 20-step \method teacher (the
validation-selected Stage~2 JLFT checkpoint: 32-layer DiT, hidden dimension
1,280, 16 heads) and share its matched frozen Stage~2 complex-STFT VAE
(44.1~kHz mono, hop size 1,024 at 43.07~Hz latent frame rate) on the
proprietary multi-domain training corpus from Stage~1 (\cref{app:data}). Let
$\mathbf{a}\in\mathbb{R}^{T_{\mathrm{tgt}}\times 128}$ denote a target-region
latent tensor whose columns partition into 64 acoustic channels
$c\in\{1,\ldots,64\}$ and 64 auxiliary pitch-residual channels
$c\in\{65,\ldots,128\}$, and let $\mathcal{T}_{\mathrm{gen}}\subseteq\{1,\ldots,T_{\mathrm{tgt}}\}$
index the active generated target frames (excluding reference-prefix frames and
any revealed target edges). Writing the acoustic and pitch channel means as
\[
  \langle \mathbf{a}\rangle_z
    =\frac{1}{64|\mathcal{T}_{\mathrm{gen}}|}\sum_{f\in\mathcal{T}_{\mathrm{gen}}}\sum_{c=1}^{64} a_{f,c},
  \qquad
  \langle \mathbf{a}\rangle_f
    =\frac{1}{64|\mathcal{T}_{\mathrm{gen}}|}\sum_{f\in\mathcal{T}_{\mathrm{gen}}}\sum_{c=65}^{128} a_{f,c},
\]
the mode-weighted mean, squared seminorm, and generated-frame inner product for
mode $m\in\{\mathrm{MIDI},\mathrm{F0}\}$ with
$\rho_m=0.5\,\mathbf{1}_{\{m=\mathrm{MIDI}\}}$ (where $\mathbf{1}_{\{m=\mathrm{MIDI}\}}$
equals $1$ in MIDI mode and $0$ in F0 mode) are
\begin{equation}
  \langle \mathbf{a}\rangle_m
    =\frac{\langle \mathbf{a}\rangle_z+\rho_m\langle \mathbf{a}\rangle_f}{1+\rho_m},
  \qquad \|\mathbf{a}\|_m^2=\langle \mathbf{a}\odot\mathbf{a}\rangle_m,
  \qquad \langle \mathbf{u},\mathbf{w}\rangle_m
    =64(1+\rho_m)|\mathcal{T}_{\mathrm{gen}}|\langle \mathbf{u}\odot \mathbf{w}\rangle_m.
\end{equation}
In F0 mode, the 64 auxiliary pitch channels are masked identically to zero.

\paragraph{Projected DMD and dual-domain GAN recipe.}
The student $G_{\boldsymbol{\vartheta}}$ and auxiliary velocity critic
$\mathbf{v}_F$ both initialize from the Stage~2 DiT exponential moving average
(EMA). During rollout under conditioning tuple $\boldsymbol{\chi}$, the student
integrates two Euler steps on $(1,0.5,0)$ at conditional guidance scale $1.0$,
with both transitions differentiated (\cref{eq:distill-trajectory}). With
probability $0.5$, target-edge conditioning reveals contiguous left and right
target frames totaling $\lfloor u T_{\mathrm{tgt}}\rfloor$
($u\sim\mathcal{U}[0.2,0.8]$, retaining at least one unrevealed frame) so the
clamping operator $\Pi_{\boldsymbol{\chi}}$ holds both the reference prefix and
revealed edges fixed while binary mask
$\mathbf{M}_{\mathrm{gen}}\in\{0,1\}^{T_{\mathrm{tgt}}\times 128}$ selects active
unrevealed coordinates. On interpolated training latents
$\mathbf{y}_t=(1-t)\mathbf{y}+t\boldsymbol{\epsilon}$ with
$t\sim\mathcal{U}[0,1]$ and $\boldsymbol{\epsilon}\sim\mathcal{N}(\mathbf{0},\mathbf{I})$,
the online guidance bridge targets
$\mathbf{v}_g=\boldsymbol{\epsilon}-\mathbf{y}+(g-1)(\mathbf{v}_T^{\mathrm{c}}(\mathbf{y}_t,t;\boldsymbol{\chi})-\mathbf{v}_T^{\varnothing}(\mathbf{y}_t,t;\boldsymbol{\chi}))$
at teacher CFG scale $g=3.0$, where $\mathbf{v}_T^{\varnothing}$ drops the
reference prefix and zeros content features. At student update $n$, bridge
weight $\lambda_{\mathrm{b}}(n)$ decays piecewise linearly from $0.05$ to
$0.0125$ and then to $0$ (or from $0.5$ to $0.125$ to $0$ in a $10\times$-weight
ablation).

For projected distribution matching (\cref{eq:distill-pdmd}), we sample
$t\sim\mathcal{U}[0.05,0.8]$ and re-noise the detached rollout endpoint
$\bar{\mathbf{y}}=\operatorname{sg}(\tilde{\mathbf{y}})$ into
$\tilde{\mathbf{y}}_t=\Pi_{\boldsymbol{\chi}}[(1-t)\bar{\mathbf{y}}+t\boldsymbol{\eta}]$,
drawing independent fresh Gaussian query noise
$\boldsymbol{\eta}\sim\mathcal{N}(\mathbf{0},\mathbf{I})$ by default and setting
$\boldsymbol{\eta}=\boldsymbol{\epsilon}$ in the reused-noise ablation. From
the affine CFG surrogate teacher endpoint
$\widehat{\mathbf{y}}_T=\Pi_{\boldsymbol{\chi}}[\tilde{\mathbf{y}}_t-t\mathbf{v}_T^g(\tilde{\mathbf{y}}_t,t;\boldsymbol{\chi})]$
and online critic endpoint
$\widehat{\mathbf{y}}_F=\Pi_{\boldsymbol{\chi}}[\tilde{\mathbf{y}}_t-t\mathbf{v}_F(\tilde{\mathbf{y}}_t,t;\boldsymbol{\chi})]$,
defining the endpoint discrepancy
$\mathbf{d}=(\widehat{\mathbf{y}}_F-\widehat{\mathbf{y}}_T)\odot \mathbf{M}_{\mathrm{gen}}$
and sample-wise prediction residual
$\mathbf{r}=(\bar{\mathbf{y}}-\widehat{\mathbf{y}}_F)\odot \mathbf{M}_{\mathrm{gen}}$
gives the damped residual-projected discrepancy
$\mathbf{d}_\perp=\mathbf{d}-\frac{\langle \mathbf{d},\mathbf{r}\rangle_m}{\langle \mathbf{r},\mathbf{r}\rangle_m+10^{-8}}\mathbf{r}$
and loss
$\mathcal{L}_{\mathrm{PDMD}}=\mathbb{E}\bigl[\min\bigl(\frac12\|\tilde{\mathbf{y}}-\operatorname{sg}(\tilde{\mathbf{y}}-\mathbf{d}_\perp/a_t)\|_m^2,5.0\bigr)\bigr]$
with scale factor
$a_t=\max(\langle|\bar{\mathbf{y}}-\widehat{\mathbf{y}}_T|\rangle_m,10^{-5})$.
As shown in \cref{rem:pdmd}, writing $\widehat{\mathbf{y}}_F=\mathbf{y}_F^\star+\mathbf{e}$
around the ideal student posterior mean
$\mathbf{y}_F^\star=\mathbb{E}_{q_{\boldsymbol{\vartheta}}}[\bar{\mathbf{y}}\mid\tilde{\mathbf{y}}_t,\boldsymbol{\chi}]$
yields
$\mathbf{r}=\bigl((\bar{\mathbf{y}}-\mathbf{y}_F^\star)-\mathbf{e}\bigr)\odot\mathbf{M}_{\mathrm{gen}}$,
so $\mathbf{r}$ mixes intrinsic posterior denoising residual with critic
estimation error and $\mathbf{d}_\perp$ acts as an empirical variance and drift
regularizer. An unprojected DMD control sets $\mathbf{d}_\perp=\mathbf{d}$ while
retaining $a_t$ and the $5.0$ cap to test this projection directly.

Two softplus-logistic discriminators ($2{,}031{,}307$ total critic parameters,
without feature matching) operate alongside $\mathbf{v}_F$. First, the
conditional latent critic $D_{\boldsymbol{\omega}}$ ($164{,}737$ parameters,
randomly initialized) applies a 1D convolution of kernel width~3 mapping 128
input channels to 128 hidden channels, adds a linear projection mapping 513 to
128 channels from the generated-region mean teacher conditioning vector
concatenated with scalar $t'$ plus a learned binary mode embedding ($2\times 128$),
and passes through two SiLU-activated 1D convolutions (128 to 128 channels with
kernel width~3, followed by 128 to 1 channel with kernel width~1) averaged over
$\mathcal{T}_{\mathrm{gen}}$, evaluating re-noised target and student latents
$\mathbf{y}_{t'}=\Pi_{\boldsymbol{\chi}}[(1-t')\mathbf{y}+t'\boldsymbol{\xi}_{\mathrm{real}}]$
and
$\tilde{\mathbf{y}}_{t'}=\Pi_{\boldsymbol{\chi}}[(1-t')\tilde{\mathbf{y}}+t'\boldsymbol{\xi}]$
at $t'\sim\mathcal{U}[0,1]$ with independent Gaussian noises
$\boldsymbol{\xi},\boldsymbol{\xi}_{\mathrm{real}}\sim\mathcal{N}(\mathbf{0},\mathbf{I})$.
Second, the five-scale complex-STFT
EnCodec waveform critic $D_{\boldsymbol{\psi}}$ ($1{,}866{,}570$ parameters,
initialized from the Stage~0 discriminator) processes real and imaginary STFT
components across FFT window sizes $\{2048,1024,512,256,128\}$ and hop lengths
$\{512,256,128,64,32\}$ using 64 weight-normalized 2D convolutional filters with
time dilations $\{1,2,4\}$. Real and student waveform crops $\mathbf{x}$ and
$\tilde{\mathbf{x}}$ decode 64 target latent frames (1.49~s) with up to 16
context frames per side through the frozen Stage~2 VAE decoder. Writing the
softplus logistic loss $\ell(a)=\operatorname{softplus}(a)=\log(1+e^a)$ for
scalar logit $a\in\mathbb{R}$ and sampling
$\bar{\mathbf{y}}_t=(1-t_F)\bar{\mathbf{y}}+t_F\boldsymbol{\eta}_F$
with $t_F\sim\mathcal{U}[0.02,0.98]$ and
$\boldsymbol{\eta}_F\sim\mathcal{N}(\mathbf{0},\mathbf{I})$, the combined
auxiliary objective on detached student outputs is
\begin{equation}
  \begin{aligned}
    \mathcal{L}_F
      &=\mathbb{E}\|\mathbf{v}_F(\bar{\mathbf{y}}_t,t_F;\boldsymbol{\chi})-(\boldsymbol{\eta}_F-\bar{\mathbf{y}})\|_m^2,\\
    \mathcal{L}_{D,\mathrm{lat}}
      &=\mathbb{E}\!\left[\ell(-D_{\boldsymbol{\omega}}(\mathbf{y}_{t'},t';\boldsymbol{\chi}))
                        +\ell(D_{\boldsymbol{\omega}}(\operatorname{sg}(\tilde{\mathbf{y}}_{t'}),t';\boldsymbol{\chi}))\right],\\
    \mathcal{L}_{D,\mathrm{aud}}
      &=\frac{1}{5}\sum_{s=1}^{5}\mathbb{E}\!\left[
          \ell(-D_{\boldsymbol{\psi},s}(\mathbf{x}))+\ell(D_{\boldsymbol{\psi},s}(\operatorname{sg}(\tilde{\mathbf{x}})))\right],\\
    \mathcal{L}_{\mathrm{aux}}
      &=\mathcal{L}_F+\lambda_{D,\mathrm{lat}}\mathcal{L}_{D,\mathrm{lat}}
        +\lambda_{D,\mathrm{aud}}\mathcal{L}_{D,\mathrm{aud}},
  \end{aligned}
\end{equation}
with critic weights $\lambda_{D,\mathrm{lat}}=\lambda_{D,\mathrm{aud}}=0.002$
($0.02$ in the $10\times$-weight ablation). Holding critic weights fixed during
the student update, the differentiable student adversarial terms in
\cref{eq:distill-dmd2} are
$\mathcal{L}_{G,\mathrm{lat}}(\boldsymbol{\vartheta})=\mathbb{E}[\ell(-D_{\boldsymbol{\omega}}(\tilde{\mathbf{y}}_{t'},t';\boldsymbol{\chi}))]$
and
$\mathcal{L}_{G,\mathrm{aud}}(\boldsymbol{\vartheta})=\frac{1}{5}\sum_{s=1}^{5}\mathbb{E}[\ell(-D_{\boldsymbol{\psi},s}(\tilde{\mathbf{x}}))]$,
weighted by $\lambda_{\mathrm{d}}=0.2$ and
$\lambda_{\mathrm{g,lat}}=\lambda_{\mathrm{g,aud}}=0.0006$ ($0.006$ in the
$10\times$-weight ablation). Linear warmup ramps $\alpha_{\mathrm{d}}(m_{\mathrm{aux}})$
and $\alpha_{\mathrm{g}}(m_{\mathrm{aux}})$ advance over auxiliary updates
$m_{\mathrm{aux}}=3n$ at a $3:1$ auxiliary-to-student update ratio using AdamW
($(\beta_1,\beta_2)=(0.9,0.999)$, zero weight decay, gradient clipping at 1.0,
EMA 0.999). We report key
normalized progress milestones ($12.5\%$, $50.0\%$, validation-selected $75.0\%$
yielding \distilled, and $100.0\%$ extended) alongside matched lower-scale
component ablations isolating fresh query noise, orthogonal projection, and
bridge/GAN weights.

\paragraph{Clipped DMD2 with latent critic.}
The clipped DMD2 baseline uses AdamW with EMA 0.999, omits target-edge
conditioning and the waveform critic ($\lambda_{D,\mathrm{lat}}=0.02$,
$\lambda_{\mathrm{g,lat}}=0.006$, $\lambda_{\mathrm{g,aud}}=0$), updates
auxiliary modules at a $5:1$ ratio, decays $\lambda_{\mathrm{b}}(n)$ linearly
from $0.5$ to $0$, and replaces $\mathcal{L}_{\mathrm{PDMD}}$ with elementwise
clipped score matching
$\boldsymbol{\delta}_t=\operatorname{clip}_{[-1,1]}(t(\mathbf{v}_T^g-\mathbf{v}_F)/\max(\langle|\bar{\mathbf{y}}-\widehat{\mathbf{y}}_T|\rangle_m,10^{-4}))$.

\paragraph{AnyFlow and hybrid flow-map distillation.}
AnyFlow~\citep{gu2026anyflow} learns direct transitions across time intervals
$[r,t]$ ($0\le r\le t\le 1$) via the average-velocity identity of
MeanFlow~\citep{geng2025meanflow}. Along a differentiable flow trajectory
$\mathrm{d}\mathbf{y}_\tau/\mathrm{d}\tau=\mathbf{v}(\mathbf{y}_\tau,\tau;\boldsymbol{\chi})$, the
interval-averaged velocity $\bar{\mathbf{u}}$ satisfies
\begin{equation}
  \bar{\mathbf{u}}(\mathbf{y}_t,t,r;\boldsymbol{\chi})=\frac{1}{t-r}\int_r^t \mathbf{v}(\mathbf{y}_\tau,\tau;\boldsymbol{\chi})\,\mathrm{d}\tau,
  \qquad
  \bar{\mathbf{u}}=\mathbf{v}-(t-r)(\partial_t+\mathbf{v}\cdot\nabla_{\mathbf{y}})\bar{\mathbf{u}}.
  \label{eq:distill-meanflow}
\end{equation}
An interval velocity network $\mathbf{u}_{\boldsymbol{\vartheta}}$ conditioned on
blended time embeddings $0.25\,\mathbf{E}(t)+0.75\,\mathbf{E}(r)$ (where
$\mathbf{E}(\cdot)$ is the sinusoidal timestep embedder) approximates
$\bar{\mathbf{u}}$, defining interval map
$\Phi_{\boldsymbol{\vartheta}}^{t\to r}(\mathbf{y}_t;\boldsymbol{\chi})=\Pi_{\boldsymbol{\chi}}[\mathbf{y}_t-(t-r)\mathbf{u}_{\boldsymbol{\vartheta}}(\mathbf{y}_t,t,r;\boldsymbol{\chi})]$.
Writing $\mathrm{D}_{(\mathbf{y},t,r)}\mathbf{u}_{\boldsymbol{\vartheta}}(\mathbf{y}_t,t,r;\boldsymbol{\chi})[\mathbf{v}_{\mathrm{jvp}},1,0] = (\mathbf{v}_{\mathrm{jvp}}\cdot\nabla_{\mathbf{y}}+\partial_t)\mathbf{u}_{\boldsymbol{\vartheta}}(\mathbf{y}_t,t,r;\boldsymbol{\chi})$
for the directional derivative (Jacobian-vector product) along tangent vector
$\mathbf{v}_{\mathrm{jvp}}$, the two-stage AnyFlow objectives at step $n$ are
\begin{equation}
  \begin{aligned}
    \widehat{\mathbf{u}}
      &=\operatorname{sg}\!\left[\mathbf{v}_g-(t-r)
           \mathrm{D}_{(\mathbf{y},t,r)}\mathbf{u}_{\boldsymbol{\vartheta}}(\mathbf{y}_t,t,r;\boldsymbol{\chi})[\mathbf{v}_{\mathrm{jvp}},1,0]\right],\\
    \mathcal{L}_{\mathrm{map}}
      &=\mathbb{E}\!\left[\omega_{t,r}
           \|\mathbf{u}_{\boldsymbol{\vartheta}}(\mathbf{y}_t,t,r;\boldsymbol{\chi})-\widehat{\mathbf{u}}\|_m^2\right],
    \qquad
    \mathcal{L}_{\mathrm{AnyFlow}}^{(1)}=\mathcal{L}_{\mathrm{map}},
    \qquad
    \mathcal{L}_{\mathrm{AnyFlow}}^{(2)}
      =\mathcal{L}_{\mathrm{map}}+\lambda_{\mathrm{d}}(n)\mathcal{L}_{\mathrm{DM}}^{\mathrm{on}}.
  \end{aligned}
  \label{eq:distill-anyflow}
\end{equation}
Time pairs cycle deterministically across $50\%$ boundary pairs ($r=t$), $25\%$
endpoint pairs ($r=0$), and $25\%$ ordered uniform pairs ($0\le r<t\le 1$). With
base weight $w_0(t)\propto t\sqrt{1-t}$ normalized to unit mean on the
1,000-point uniform grid $\{1,0.999,\ldots,0.001\}$, per-sample error
$\ell_{t,r}=\|\mathbf{u}_{\boldsymbol{\vartheta}}-\widehat{\mathbf{u}}\|_m^2$,
and boundary-batch mean $B=\operatorname{mean}_{r=t}(w_0(t)\ell_{t,t})$, the
adaptive weight in \cref{eq:distill-anyflow} is
\begin{equation}
  \omega_{t,r}=w_0(t)
    \begin{cases}
      1,&r=t,\\
      \displaystyle\frac{\operatorname{sg}(B)}
        {\operatorname{sg}(w_0(t)\ell_{t,r})+10^{-5}},&r<t.
    \end{cases}
\end{equation}
Stage~1 trains with AdamW ($(\beta_1,\beta_2)=(0.9,0.95)$, EMA 0.999), setting
$\mathbf{v}_{\mathrm{jvp}}=\mathbf{v}_g$ initially before switching to
self-tangent $\operatorname{sg}(\mathbf{u}_{\boldsymbol{\vartheta}}(\mathbf{y}_t,t,t;\boldsymbol{\chi}))$.
Stage~2 initializes from the pre-switch Stage~1 EMA and trains with AdamW
($(\beta_1,\beta_2)=(0,0.999)$, EMA 0.99) over the fixed two-step schedule
$(1,0.5,0)$ at CFG~$1.0$, applying $4:1$ auxiliary-to-student updates with
unprojected distribution matching
\begin{equation}
  \boldsymbol{\delta}_t^{\mathrm{on}}
    =\frac{\widehat{\mathbf{y}}_F-\widehat{\mathbf{y}}_T}{\bar{a}_t},
  \qquad
  \mathcal{L}_{\mathrm{DM}}^{\mathrm{on}}
    =\mathbb{E}\|\tilde{\mathbf{y}}-\operatorname{sg}(\tilde{\mathbf{y}}-\boldsymbol{\delta}_t^{\mathrm{on}})\|_m^2,
\end{equation}
where $\bar{a}_t=\langle|\bar{\mathbf{y}}-\widehat{\mathbf{y}}_T|\rangle_m$ and
$\lambda_{\mathrm{d}}(n)\in[0,1]$ ramps linearly without GAN critics. Finally,
the Hybrid Flow-Map + PDMD variant initializes from the same Stage~1 EMA and
optimizes \cref{eq:distill-dmd2} with $\mathcal{L}_{\mathrm{bridge}}$ replaced by
a linearly decaying flow-map regularizer $0.1\,\alpha_{\mathrm{map}}(n)\mathcal{L}_{\mathrm{map}}$.

\begin{table}[!t]
  \centering
  \small
  \caption{Paired MIDI vocal evaluation across all 2,065 clips (1,012 MIDI and
    1,053 F0) and the 955 regular MIDI singing subset (best two-step student
    values per column in bold, separated from the 20-step teacher by a rule).
    Note MAE averages note-center absolute error across 1,012 MIDI clips, Wave
    F0 MAE compares decoded and target F0 on jointly voiced frames, and Cosine
    measures WavLM reference similarity.}
  \label{tab:distill-score}
  \setlength{\tabcolsep}{3.5pt}
  \resizebox{\textwidth}{!}{%
  \begin{tabular}{@{}lcrrrrrrrrr@{}}
    \toprule
    & & \multicolumn{3}{c}{\textbf{All ($n=2,065$ / $1,012$ MIDI)}} & \multicolumn{6}{c}{\textbf{Regular MIDI Subset ($n=955$)}} \\
    \cmidrule(lr){3-5} \cmidrule(l){6-11}
    \textbf{Model / Ablation} & \textbf{Steps} & \textbf{SingMOS} $\uparrow$ & \textbf{CalMOS} $\uparrow$ & \shortstack{\textbf{Note MAE}\\(cents) $\downarrow$} & \textbf{Cosine} $\uparrow$ & \textbf{SingMOS} $\uparrow$ & \textbf{CalMOS} $\uparrow$ & \shortstack{\textbf{RPA50}\\(\%) $\uparrow$} & \shortstack{\textbf{Wave F0}\\(cents) $\downarrow$} & \textbf{Mel} $\downarrow$ \\
    \midrule
    \method (Teacher, CFG 3.0) & 20 & 4.2431 & 4.4623 & 31.38 & 0.8622 & 4.2408 & 4.5018 & 69.83 & 63.93 & 1.2550 \\
    \midrule
    \multicolumn{11}{@{}l@{}}{PDMD~\citep{wang2026pdmd} + Dual GAN (main run, normalized progress milestones)} \\
    \quad Progress 12.5\% & 2 & 3.7053 & 3.8989 & \best{25.40} & 0.8529 & 3.5975 & 3.7925 & \best{73.51} & \best{56.41} & \best{1.0595} \\
    \quad Progress 50.0\% & 2 & 4.2731 & 4.4234 & 27.42 & 0.8610 & 4.2313 & 4.4479 & 71.62 & 60.23 & 1.1263 \\
    \quad \textbf{\distilled} (75.0\%, selected) & 2 & \best{4.3152} & 4.4648 & 28.42 & 0.8609 & 4.2999 & 4.5108 & 70.72 & 61.21 & 1.1625 \\
    \quad Progress 100.0\% (extended) & 2 & 4.3016 & 4.4836 & 29.08 & 0.8618 & 4.2832 & 4.5286 & 70.17 & 62.00 & 1.1810 \\
    \addlinespace[2pt]
    \multicolumn{11}{@{}l@{}}{Matched PDMD + Dual GAN component ablations} \\
    \quad Matched baseline & 2 & 4.2826 & 4.4626 & 28.54 & 0.8621 & 4.2476 & 4.4867 & 70.83 & 61.43 & 1.1552 \\
    \quad w/o fresh query noise (reused rollout) & 2 & 4.2625 & 4.3753 & 30.22 & 0.8579 & 4.2069 & 4.3552 & 68.90 & 63.56 & 1.3128 \\
    \quad $10\times$ bridge \& GAN weights & 2 & 4.2297 & 4.3949 & 27.95 & 0.8597 & 4.1951 & 4.4047 & 71.39 & 60.48 & 1.1713 \\
    \quad w/o orthogonal projection (unprojected) & 2 & 4.2875 & 4.4765 & 29.26 & 0.8627 & 4.2597 & 4.5025 & 70.01 & 61.87 & 1.1735 \\
    \addlinespace[2pt]
    \quad Clipped DMD2~\citep{yin2024dmd2} + Latent GAN & 2 & 4.1505 & 4.3631 & 27.25 & \best{0.8634} & 4.0523 & 4.3158 & 71.14 & 60.51 & 1.1151 \\
    \addlinespace[2pt]
    \multicolumn{11}{@{}l@{}}{AnyFlow~\citep{gu2026anyflow} flow map and hybrid variants} \\
    \quad Stage~1 flow map & 2 & 4.1415 & 4.4240 & 30.00 & 0.8609 & 4.1315 & 4.4556 & 70.55 & 65.66 & 1.3321 \\
    \quad Stage~2 fixed 2-step & 2 & 4.3036 & \best{4.4861} & 29.19 & 0.8596 & \best{4.3017} & \best{4.5424} & 71.46 & 63.98 & 1.3104 \\
    \quad Hybrid Flow-Map + PDMD & 2 & 4.2522 & 4.4488 & 29.23 & 0.8602 & 4.2699 & 4.5286 & 71.66 & 64.90 & 1.2685 \\
    \bottomrule
  \end{tabular}}
\end{table}

\paragraph{Paired multi-method vocal evaluation.}
The 20-step teacher and all two-step students are evaluated with identical
prompts and per-case random seeds across 2,065 vocal clips (1,012 MIDI and 1,053
F0, comprising 955 regular MIDI singing clips, 996 regular F0 clips of 955
singing and 41 speech items, and 57 cross-register corner clips per mode) plus
836 monophonic instrument clips. Because the main PDMD run increases both batch
size and learning rate relative to the matched component-ablation group,
comparisons across those two groups reflect their combined optimization scale,
whereas comparisons within the matched component-ablation group isolate each
individual mechanism.

\Cref{tab:distill-score,tab:distill-f0} and the lyric recognition breakdown
below establish four findings. First, early in training ($12.5\%$ progress),
the online velocity bridge dominates before critic warmup completes, producing
low Mel and pitch MAE but oversmoothed perceptual quality (3.7053 SingMOS vs.\
4.2431 teacher). As the dual critics engage ($50.0\%$ to $75.0\%$ progress),
harmonic detail recovers and 2,065-clip SingMOS peaks at 4.3152 at the
validation-selected $75.0\%$ checkpoint (\distilled: regular MIDI SingMOS 4.2999
vs.\ 4.2408 teacher, regular F0 SingMOS 4.3172 vs.\ 4.2292 teacher), while
regular MIDI Japanese kana CER drops from 21.71\% to 13.65\%
(\cref{tab:distill-lyrics}) and continuous-F0 control MAE drops from 29.28 to
23.86~cents (reaching 22.86~cents at $100.0\%$ progress as kana CER drifts to
18.92\%). Second, within the matched component ablations, reusing rollout noise
($\boldsymbol{\eta}=\boldsymbol{\epsilon}$) degrades SingMOS (4.2826 to 4.2625),
regular MIDI CalMOS (4.4867 to 4.3552), Mel MAE (1.1552 to 1.3128), English WER
(8.42\% to 10.58\%), and continuous-F0 control MAE (22.70 to 25.31~cents).
Omitting sample-residual projection ($\mathbf{d}_\perp=\mathbf{d}$) raises
regular MIDI kana CER from 15.31\% to 19.44\% and MIDI note MAE from 28.54 to
29.26~cents while lowering regular F0 kana CER (25.21\% to 20.94\%) and English
WER (11.31\% to 9.59\%), consistent with \cref{rem:pdmd}'s characterization of
$\mathbf{d}_\perp$ as an empirical drift regularizer. Scaling bridge and GAN weights by $10\times$ lowers SingMOS to 4.2297
and raises continuous-F0 error to 27.68~cents. Third, clipped DMD2 with a
latent-only critic attains the highest speaker cosine (0.8634 MIDI, 0.8640 F0)
and lowest post-warmup continuous-F0 error (20.67~cents) but drops sharply on
SingMOS (4.1505 overall, 4.0523 regular MIDI). Fourth, AnyFlow Stage~2 achieves
strong regular MIDI SingMOS (4.3017), CalMOS (4.4861), and Mandarin SER
(4.08\%), at the cost of higher continuous-F0 control MAE (29.95~cents) and
regular F0 English WER (12.18\% vs.\ 8.29\% teacher).

\begin{table}[!tp]
  \centering
  \small
  \caption{Paired continuous-F0 evaluation across all 2,065 clips (1,053 F0
    clips for input-contour Ctrl F0 MAE) and the 996 regular F0 subset (955
    singing, 41 speech, best two-step student values per column in bold).}
  \label{tab:distill-f0}
  \setlength{\tabcolsep}{4pt}
  \resizebox{\textwidth}{!}{%
  \begin{tabular}{@{}lcrrrrrrrr@{}}
    \toprule
    & & \multicolumn{2}{c}{\textbf{All ($n=2,065$ / $1,053$ F0)}} & \multicolumn{6}{c}{\textbf{Regular F0 Subset ($n=996$)}} \\
    \cmidrule(lr){3-4} \cmidrule(l){5-10}
    \textbf{Model / Ablation} & \textbf{Steps} & \textbf{Cosine} $\uparrow$ & \shortstack{\textbf{Ctrl F0}\\(cents) $\downarrow$} & \textbf{Cosine} $\uparrow$ & \textbf{SingMOS} $\uparrow$ & \textbf{CalMOS} $\uparrow$ & \shortstack{\textbf{Ctrl F0}\\(cents) $\downarrow$} & \shortstack{\textbf{Wave F0}\\(cents) $\downarrow$} & \textbf{Mel} $\downarrow$ \\
    \midrule
    \method (Teacher, CFG 3.0) & 20 & 0.8510 & 29.28 & 0.8619 & 4.2292 & 4.4285 & 29.26 & 16.10 & 1.0828 \\
    \midrule
    \multicolumn{10}{@{}l@{}}{PDMD~\citep{wang2026pdmd} + Dual GAN (main run, normalized progress milestones)} \\
    \quad Progress 12.5\% & 2 & 0.8448 & \best{18.39} & 0.8586 & 3.8063 & 4.0107 & \best{18.69} & 16.83 & \best{0.8759} \\
    \quad Progress 50.0\% & 2 & 0.8489 & 23.07 & 0.8592 & 4.3044 & 4.4079 & 23.37 & 15.74 & 0.9629 \\
    \quad \textbf{\distilled} (75.0\%, selected) & 2 & 0.8491 & 23.86 & 0.8592 & \best{4.3172} & 4.4265 & 24.08 & 15.78 & 0.9882 \\
    \quad Progress 100.0\% (extended) & 2 & 0.8502 & 22.86 & 0.8605 & 4.3075 & 4.4419 & 23.01 & 15.80 & 0.9973 \\
    \addlinespace[2pt]
    \multicolumn{10}{@{}l@{}}{Matched PDMD + Dual GAN component ablations} \\
    \quad Matched baseline & 2 & 0.8506 & 22.70 & 0.8612 & 4.3079 & 4.4449 & 22.93 & 15.78 & 0.9701 \\
    \quad w/o fresh query noise (reused rollout) & 2 & 0.8471 & 25.31 & 0.8580 & 4.3125 & 4.3979 & 25.38 & 15.80 & 1.1026 \\
    \quad $10\times$ bridge \& GAN weights & 2 & 0.8484 & 27.68 & 0.8592 & 4.2592 & 4.3924 & 27.76 & 16.77 & 1.0048 \\
    \quad w/o orthogonal projection (unprojected) & 2 & 0.8513 & 22.72 & 0.8617 & 4.3045 & \best{4.4563} & 22.94 & 15.79 & 0.9835 \\
    \addlinespace[2pt]
    \quad Clipped DMD2~\citep{yin2024dmd2} + Latent GAN & 2 & \best{0.8528} & 20.67 & \best{0.8640} & 4.2384 & 4.4172 & 20.87 & \best{15.62} & 0.9330 \\
    \addlinespace[2pt]
    \multicolumn{10}{@{}l@{}}{AnyFlow~\citep{gu2026anyflow} flow map and hybrid variants} \\
    \quad Stage~1 flow map & 2 & 0.8503 & 30.22 & 0.8617 & 4.1370 & 4.3986 & 30.20 & 16.78 & 1.1331 \\
    \quad Stage~2 fixed 2-step & 2 & 0.8484 & 29.95 & 0.8586 & 4.2898 & 4.4367 & 30.07 & 16.46 & 1.1317 \\
    \quad Hybrid Flow-Map + PDMD & 2 & 0.8498 & 30.09 & 0.8608 & 4.2233 & 4.3710 & 30.14 & 16.32 & 1.0699 \\
    \bottomrule
  \end{tabular}}
\end{table}

\begin{table}[!tp]
  \centering
  \small
  \caption{Corpus-micro lyric recognition error rates (\%, $\downarrow$) on the
    regular subsets of the paired 2,065-clip suite (best two-step student values
    per column in bold). Mandarin counts reflect 341 eligible of 350 regular
    MIDI clips (7,789 syllables) and 359 eligible of 371 regular F0 clips (8,896
    syllables).}
  \label{tab:distill-lyrics}
  \setlength{\tabcolsep}{4pt}
  \begin{tabular*}{\textwidth}{@{\extracolsep{\fill}}lrrrrrr@{}}
    \toprule
    & \multicolumn{3}{c}{\textbf{Regular MIDI ($n=955$)}} & \multicolumn{3}{c}{\textbf{Regular F0 ($n=996$)}} \\
    \cmidrule(lr){2-4} \cmidrule(l){5-7}
    \textbf{Model / Ablation} & \textbf{Zh SER $\downarrow$} & \textbf{Ja CER $\downarrow$} & \textbf{En WER $\downarrow$} & \textbf{Zh SER $\downarrow$} & \textbf{Ja CER $\downarrow$} & \textbf{En WER $\downarrow$} \\
    \midrule
    \method (Teacher, CFG 3.0) & 3.88 & 21.71 & 8.10 & 3.65 & 19.99 & 8.29 \\
    \midrule
    \multicolumn{7}{@{}l@{}}{PDMD~\citep{wang2026pdmd} + Dual GAN (main run, normalized progress milestones)} \\
    \quad Progress 12.5\% & 4.81 & 13.66 & 8.85 & 4.80 & 18.54 & 11.00 \\
    \quad Progress 50.0\% & 4.42 & 14.20 & \best{8.29} & 4.18 & 19.71 & 10.97 \\
    \quad \textbf{\distilled} (75.0\%, selected) & 4.35 & 13.65 & 8.47 & 4.17 & 17.02 & 10.98 \\
    \quad Progress 100.0\% (extended) & 4.39 & 18.92 & 8.77 & \best{4.14} & 20.00 & 10.80 \\
    \addlinespace[2pt]
    \multicolumn{7}{@{}l@{}}{Matched PDMD + Dual GAN component ablations} \\
    \quad Matched baseline & 4.34 & 15.31 & 8.42 & 4.22 & 25.21 & 11.31 \\
    \quad w/o fresh query noise (reused rollout) & 4.26 & 18.55 & 10.58 & 4.24 & 19.16 & 10.90 \\
    \quad $10\times$ bridge \& GAN weights & 4.11 & \best{13.61} & 9.15 & 4.40 & \best{16.22} & 10.57 \\
    \quad w/o orthogonal projection (unprojected) & 4.39 & 19.44 & 8.58 & 4.16 & 20.94 & 9.59 \\
    \addlinespace[2pt]
    \quad Clipped DMD2~\citep{yin2024dmd2} + Latent GAN & 4.30 & 13.75 & \best{8.29} & 4.43 & 20.18 & 11.00 \\
    \addlinespace[2pt]
    \multicolumn{7}{@{}l@{}}{AnyFlow~\citep{gu2026anyflow} flow map and hybrid variants} \\
    \quad Stage~1 flow map & 4.61 & 21.79 & 9.29 & 4.49 & 23.31 & 9.72 \\
    \quad Stage~2 fixed 2-step & \best{4.08} & 15.46 & 8.59 & 4.35 & 21.04 & 12.18 \\
    \quad Hybrid Flow-Map + PDMD & 4.29 & 21.80 & 9.59 & 4.34 & 22.05 & \best{9.48} \\
    \midrule
    Language cases (eligible) & 350 (341) & 312 & 293 & 371 (359) & 312 & 313 \\
    Reference units & 7,789 & 11,349 & 6,306 & 8,896 & 11,349 & 7,046 \\
    \bottomrule
  \end{tabular*}
\end{table}

\FloatBarrier
\paragraph{Paired instrumental benchmarks.}
Across unseen monophonic instruments
(\cref{tab:distill-instruments,tab:distill-guitarset}), \distilled preserves
NSynth CLAP similarity near the 20-step teacher (0.8513 vs.\ 0.8559) while
improving NSynth AES-PQ (7.2470 vs.\ 7.1084), NSynth onset F1 (0.5718 vs.\
0.5469), and Slakh2100 MERT/MSS/onset F1 (0.6876 / 8.0249 / 0.7713 vs.\ 0.6676 /
8.4329 / 0.7665 teacher). On GuitarSet solo guitar, \distilled improves MERT
(0.5633 vs.\ 0.5444) and MSS (9.0325 vs.\ 9.8871) while trailing the teacher on
CLAP (0.8515 vs.\ 0.8832) and onset F1 (0.6860 vs.\ 0.7733), where two-stage
AnyFlow reaches 0.8367 onset F1 and the hybrid flow-map plus PDMD student
attains the highest Slakh2100 CLAP (0.8389) and GuitarSet PANNs (0.9498).

\begin{table}[!t]
  \centering
  \small
  \caption{Paired zero-shot MIDI instrument evaluation on NSynth ($n=481$
    melodies) and Slakh2100 ($n=265$ stems, clip means, best two-step student
    values per column in bold).}
  \label{tab:distill-instruments}
  \setlength{\tabcolsep}{3.5pt}
  \resizebox{\textwidth}{!}{%
  \begin{tabular}{@{}lrrrrrrrrrrrr@{}}
    \toprule
    & \multicolumn{6}{c}{\textbf{NSynth Melodies ($n=481$)}} & \multicolumn{6}{c}{\textbf{Slakh2100 Stems ($n=265$)}} \\
    \cmidrule(lr){2-7} \cmidrule(l){8-13}
    \textbf{Model / Ablation} & \textbf{MSS} $\downarrow$ & \textbf{PANNs} $\uparrow$ & \textbf{MERT} $\uparrow$ & \textbf{CLAP} $\uparrow$ & \textbf{AES-PQ} $\uparrow$ & \textbf{Onset F1} $\uparrow$ & \textbf{MSS} $\downarrow$ & \textbf{PANNs} $\uparrow$ & \textbf{MERT} $\uparrow$ & \textbf{CLAP} $\uparrow$ & \textbf{AES-PQ} $\uparrow$ & \textbf{Onset F1} $\uparrow$ \\
    \midrule
    \method (Teacher, CFG 3.0) & 9.2201 & 0.8468 & 0.7361 & 0.8559 & 7.1084 & 0.5469 & 8.4329 & 0.8844 & 0.6676 & 0.8386 & 7.5737 & 0.7665 \\
    \midrule
    \multicolumn{13}{@{}l@{}}{PDMD~\citep{wang2026pdmd} + Dual GAN (main run, normalized progress milestones)} \\
    \quad Progress 12.5\% & \best{8.6072} & 0.8368 & 0.7293 & 0.8254 & 7.1110 & 0.5665 & \best{7.5642} & 0.8540 & 0.6723 & 0.7671 & 7.4339 & 0.6604 \\
    \quad Progress 50.0\% & 8.8978 & 0.8416 & 0.7398 & 0.8498 & 7.2514 & 0.5685 & 7.8303 & 0.8802 & \best{0.6915} & 0.8273 & 7.6110 & 0.7596 \\
    \quad \textbf{\distilled} (75.0\%, selected) & 9.1171 & 0.8420 & 0.7326 & 0.8513 & 7.2470 & 0.5718 & 8.0249 & 0.8838 & 0.6876 & 0.8345 & 7.5914 & 0.7713 \\
    \quad Progress 100.0\% (extended) & 9.3750 & 0.8398 & 0.7219 & 0.8476 & 7.2403 & 0.5760 & 8.1800 & 0.8881 & 0.6789 & 0.8357 & 7.5635 & 0.7768 \\
    \addlinespace[2pt]
    \multicolumn{13}{@{}l@{}}{Matched PDMD + Dual GAN component ablations} \\
    \quad Matched baseline & 9.0511 & 0.8419 & 0.7337 & \best{0.8517} & 7.2569 & 0.5655 & 8.2405 & 0.8866 & 0.6817 & 0.8353 & 7.5849 & 0.7680 \\
    \quad w/o fresh query noise (reused rollout) & 9.7465 & 0.8363 & 0.7155 & 0.8364 & 7.2519 & 0.5605 & 8.9467 & 0.8833 & 0.6489 & 0.8156 & 7.5054 & 0.7685 \\
    \quad $10\times$ bridge \& GAN weights & 9.1513 & 0.8389 & 0.7330 & 0.8429 & 7.2499 & 0.5613 & 7.9340 & 0.8801 & 0.6787 & 0.8341 & \best{7.6370} & 0.7680 \\
    \quad w/o orthogonal projection (unprojected) & 9.2494 & 0.8418 & 0.7282 & 0.8510 & \best{7.2577} & \best{0.5791} & 8.4410 & 0.8877 & 0.6760 & 0.8345 & 7.5641 & 0.7711 \\
    \addlinespace[2pt]
    \quad Clipped DMD2~\citep{yin2024dmd2} + Latent GAN & 8.7637 & \best{0.8439} & \best{0.7406} & 0.8510 & 7.2199 & 0.5699 & 8.1303 & 0.8807 & 0.6841 & 0.8272 & 7.5252 & 0.7642 \\
    \addlinespace[2pt]
    \multicolumn{13}{@{}l@{}}{AnyFlow~\citep{gu2026anyflow} flow map and hybrid variants} \\
    \quad Stage~1 flow map & 9.4022 & 0.8395 & 0.7277 & 0.8454 & 7.1531 & 0.5515 & 8.6854 & 0.8795 & 0.6567 & 0.8305 & 7.5215 & 0.7684 \\
    \quad Stage~2 fixed 2-step & 9.5653 & 0.8411 & 0.7350 & 0.8503 & 7.1574 & 0.5354 & 8.6621 & 0.8829 & 0.6698 & 0.8310 & 7.5323 & \best{0.7941} \\
    \quad Hybrid Flow-Map + PDMD & 10.2793 & 0.8389 & 0.7037 & 0.8343 & 7.1180 & 0.5452 & 8.2475 & \best{0.8901} & 0.6522 & \best{0.8389} & 7.4781 & 0.7715 \\
    \bottomrule
  \end{tabular}}
\end{table}

\begin{table}[!t]
  \centering
  \small
  \caption{Paired zero-shot MIDI instrument evaluation on GuitarSet solo guitar
    ($n=90$ clips, clip means, best two-step student values per column in bold).}
  \label{tab:distill-guitarset}
  \setlength{\tabcolsep}{4pt}
  \begin{tabular*}{\textwidth}{@{\extracolsep{\fill}}lrrrrrr@{}}
    \toprule
    \textbf{Model / Ablation} & \textbf{MSS} $\downarrow$ & \textbf{PANNs} $\uparrow$ & \textbf{MERT} $\uparrow$ & \textbf{CLAP} $\uparrow$ & \textbf{AES-PQ} $\uparrow$ & \textbf{Onset F1} $\uparrow$ \\
    \midrule
    \method (Teacher, CFG 3.0) & 9.8871 & 0.9432 & 0.5444 & 0.8832 & 8.0870 & 0.7733 \\
    \midrule
    \multicolumn{7}{@{}l@{}}{PDMD~\citep{wang2026pdmd} + Dual GAN (main run, normalized progress milestones)} \\
    \quad Progress 12.5\% & \best{8.7056} & 0.8810 & 0.5634 & 0.7189 & 7.7191 & 0.3706 \\
    \quad Progress 50.0\% & 8.9578 & 0.9176 & \best{0.5684} & 0.8307 & 7.9839 & 0.6370 \\
    \quad \textbf{\distilled} (75.0\%, selected) & 9.0325 & 0.9319 & 0.5633 & 0.8515 & 7.9908 & 0.6860 \\
    \quad Progress 100.0\% (extended) & 9.1194 & 0.9408 & 0.5570 & 0.8683 & 7.9727 & 0.6948 \\
    \addlinespace[2pt]
    \multicolumn{7}{@{}l@{}}{Matched PDMD + Dual GAN component ablations} \\
    \quad Matched baseline & 9.0984 & 0.9329 & 0.5584 & 0.8616 & 7.9859 & 0.7120 \\
    \quad w/o fresh query noise (reused rollout) & 9.2721 & 0.9314 & 0.5431 & 0.8623 & 7.9239 & 0.6798 \\
    \quad $10\times$ bridge \& GAN weights & 8.9269 & 0.9153 & 0.5630 & 0.8406 & 7.8819 & 0.6539 \\
    \quad w/o orthogonal projection (unprojected) & 9.1365 & 0.9378 & 0.5540 & 0.8701 & 7.9710 & 0.7270 \\
    \addlinespace[2pt]
    \quad Clipped DMD2~\citep{yin2024dmd2} + Latent GAN & 9.0790 & 0.9283 & 0.5596 & 0.8526 & 7.9646 & 0.6454 \\
    \addlinespace[2pt]
    \multicolumn{7}{@{}l@{}}{AnyFlow~\citep{gu2026anyflow} flow map and hybrid variants} \\
    \quad Stage~1 flow map & 9.9713 & 0.9403 & 0.5430 & 0.8663 & 8.0312 & 0.8335 \\
    \quad Stage~2 fixed 2-step & 9.9920 & 0.9395 & 0.5487 & 0.8675 & \best{8.0810} & \best{0.8367} \\
    \quad Hybrid Flow-Map + PDMD & 9.4598 & \best{0.9498} & 0.5383 & \best{0.8767} & 7.9959 & 0.7659 \\
    \bottomrule
  \end{tabular*}
\end{table}

\FloatBarrier
\paragraph{Single-GPU latency and end-to-end throughput.}
\Cref{tab:distill-runtime} characterizes single-GPU inference efficiency at
batch size~1. Panel~A reports paired end-to-end wall-clock real-time factor
($\mathrm{RTF} = T_{\mathrm{gen}}/T_{\mathrm{audio}}$) across all 1,012 MIDI
clips (14.16~s mean duration) and 1,053 F0 clips (14.18~s mean duration).
Two-step distillation reduces pooled end-to-end RTF from 0.3344 (MIDI) and
0.3339 (F0) on the 20-step teacher (40 DiT calls) to 0.0282 (MIDI) and 0.0275
(F0) for \distilled (an $11.9\times$--$12.1\times$ pooled speedup, and
$13.3\times$--$13.4\times$ by clip mean RTF from 0.4434/0.4402 to
0.0334/0.0329), with peak GPU memory of 8.35~GiB versus 7.75~GiB. On regular
clips ($n=955$ MIDI / $n=996$ F0), pooled RTF drops from 0.3315/0.3310 to
0.0281/0.0274. Panel~B reports isolated module-level forward latency timed on an
earlier frozen-VAE two-step student sharing identical 1B DiT and STFT-VAE
dimensions over five examples per duration (ten timed repeats after three
warmups, excluding model loading and file I/O), reaching 0.0245 RTF at 8~s and
0.0097 RTF at 30~s in MIDI mode (0.0239 and 0.0098 in F0 mode).

\begin{table}[!t]
  \centering
  \small
  \caption{Single-GPU runtime on the paired 2,065-clip benchmark (Panel~A, batch
    size~1, formatted as MIDI / F0, best two-step student values in bold) and
    isolated module latency on 8~s and 30~s clips (Panel~B, matching two-step
    1B DiT + STFT-VAE architecture timed in milliseconds on an earlier
    frozen-VAE student, with average target durations 8.00 and 29.76~s and
    reference durations 5.21 and 4.54~s).}
  \label{tab:distill-runtime}
  \setlength{\tabcolsep}{4pt}
  \resizebox{\textwidth}{!}{%
  \begin{tabular}{@{}lcrrrrr@{}}
    \toprule
    \multicolumn{7}{c}{\textbf{Panel A: Paired End-to-End 2,065-Clip Wall-Clock RTF}} \\
    \midrule
    \textbf{Model} & \multicolumn{2}{c}{\textbf{Steps (Calls)}} & \textbf{Mean RTF (M/F0) $\downarrow$} & \textbf{Pooled RTF (M/F0) $\downarrow$} & \textbf{Reg.\ Pooled (M/F0) $\downarrow$} & \textbf{Peak GiB} \\
    \midrule
    \method (Teacher, CFG 3.0) & \multicolumn{2}{c}{20 (40)} & 0.4434 / 0.4402 & 0.3344 / 0.3339 & 0.3315 / 0.3310 & 7.75 \\
    \midrule
    \textbf{\distilled} (PDMD~\citep{wang2026pdmd} + Dual GAN) & \multicolumn{2}{c}{2 (2)} & 0.0334 / 0.0329 & 0.0282 / \best{0.0275} & 0.0281 / 0.0274 & 8.35 \\
    PDMD + Dual GAN (extended) & \multicolumn{2}{c}{2 (2)} & 0.0335 / \best{0.0328} & 0.0285 / \best{0.0275} & 0.0284 / \best{0.0273} & 8.35 \\
    Clipped DMD2~\citep{yin2024dmd2} + Latent GAN & \multicolumn{2}{c}{2 (2)} & 0.0338 / 0.0331 & 0.0285 / 0.0276 & 0.0284 / 0.0275 & 8.35 \\
    AnyFlow~\citep{gu2026anyflow} Stage~2 & \multicolumn{2}{c}{2 (2)} & 0.0336 / \best{0.0328} & 0.0285 / \best{0.0275} & 0.0284 / 0.0274 & 8.35 \\
    Hybrid Flow-Map + PDMD & \multicolumn{2}{c}{2 (2)} & \best{0.0333} / \best{0.0328} & \best{0.0281} / \best{0.0275} & \best{0.0280} / \best{0.0273} & 8.35 \\
    \midrule
    \multicolumn{7}{c}{\textbf{Panel B: Isolated Module Latency on Matching Two-Step 1B Architecture (ms)}} \\
    \midrule
    \textbf{Control} & \textbf{Target (s)} & \textbf{Ref.\ VAE} & \textbf{Cond.} & \textbf{DiT} & \textbf{Decode} & \textbf{Total (RTF $\downarrow$)} \\
    \midrule
    MIDI & 8 & 21.1 & 4.9 & 131.1 & 36.7 & 195.8 (0.0245) \\
    MIDI & 30 & 18.6 & 4.6 & 130.1 & 134.8 & 290.1 (\best{0.0097}) \\
    F0 & 8 & 21.1 & 5.2 & 126.6 & 36.6 & 191.3 (0.0239) \\
    F0 & 30 & 18.6 & 5.1 & 130.0 & 134.8 & 290.3 (0.0098) \\
    \bottomrule
  \end{tabular}}
\end{table}

\FloatBarrier

\section{Additional Samples and Demo Page Catalog}
\label{app:samples}

Curated audio demonstrations for \method are hosted at
\url{https://mureka-synth.github.io}. All 194 samples across 14 tasks are generated
by the single unified \method model,
covering score-driven singing synthesis, F0-driven performance and voice
control, monophonic instrument rendering, and bidirectional vocal-instrument
and speech conversion workflows (\cref{tab:demo-catalog}).

\begin{table}[!t]
  \centering
  \caption{Catalog of curated demonstrations hosted on the \method demo page,
    grouped by conditioning mode and task
    family (14 tasks, 194 samples total, generated by the unified \method
    model).}
  \label{tab:demo-catalog}
  \small
  \setlength{\tabcolsep}{5pt}
  \begin{tabular}{@{}L{4.6cm}L{8.8cm}r@{}}
    \toprule
    \textbf{Task} & \textbf{Conditioning Interface and Description} & \textbf{Clips} \\
    \midrule
    \multicolumn{3}{@{}l}{\textbf{Group 1: Singing Synthesis (MIDI Mode)}} \\
    \midrule
    Same-language singing & MIDI score, lyrics, and same-language vocal reference & 34 \\
    Cross-language singing & MIDI score, lyrics, and cross-language vocal reference & 40 \\
    Trilingual singing & Mandarin, English, and Japanese lyrics within one song & 8 \\
    Speech-to-singing (MIDI) & MIDI score and lyrics conditioned on a spoken voice reference & 8 \\
    Singing voice conversion (MIDI) & Voice conversion guided by MIDI notes, timing, and target voice & 9 \\
    \midrule
    \multicolumn{3}{@{}l}{\textbf{Group 2: Performance and Voice Control (Continuous F0 Mode)}} \\
    \midrule
    Dual-reference control & Two-pass decoupling of performance phrasing and vocal timbre & 9 \\
    Speech-to-singing (F0) & Continuous F0 singing contour with a spoken voice reference & 11 \\
    Singing voice conversion (F0) & Source singing F0 contour rendered in target singer timbre & 13 \\
    Speech voice conversion & Source speech F0 shifted to target speaker pitch range & 9 \\
    Singing-to-speech & Spoken audio rendered from a singing-voice reference & 14 \\
    \midrule
    \multicolumn{3}{@{}l}{\textbf{Group 3: Instrument Synthesis and Cross-Domain Conversion}} \\
    \midrule
    MIDI instrument synthesis & MIDI score with instrument reference (phonemes and vocal slots masked) & 10 \\
    Instrument timbre conversion & Source instrumental F0 rendered in a different instrument timbre & 10 \\
    Singing-to-instrument & Sung or hummed vocal F0 rendered directly as a solo instrument track & 9 \\
    Instrument-to-singing & Played instrumental F0 paired with lyrics and a vocal reference & 10 \\
    \midrule
    \textbf{Total} & \textbf{14 all-in-one tasks under one unified model} & \textbf{194} \\
    \bottomrule
  \end{tabular}
\end{table}

\FloatBarrier
\section{Contributors}
\label{app:contributors}

\textbf{Core Contributors}\\
Yijin Xing, Jianyi Chen, Changhao Jiang, Heyang Xue

\textbf{Contributors}\\
Fuqiang Jiang, Hangyu Liu, Yi Peng, Bo Zhu, Jiuxin Lin, Weiya You, Tianfan Xu, Yixiao Zhang, Haolin Chen, Dehu Li, Yu Han, Weilin Zhou, Jing Dai, Yu-Hua Chen, Hanyu Chen, Tong Feng, Xi Cheng, Qi Cui, Yinliang Qiu, Jianyu Chen, Jiahao Liu, Chao Yang, Zhenyuan Guo, Liuwei Wei, Shuai Yuan

\textbf{Corresponding Author}\\
Max W. Y. Lam

\textbf{Project Leaders}\\
Chien-Hung Liu, Max W. Y. Lam, Guibin Chen, Yahui Zhou

\end{document}